\documentclass[final,5p,times,twocolumn]{elsarticle}

\usepackage[utf8]{inputenc}

\usepackage{amsmath,amssymb,amsfonts}
\usepackage{bm}

\usepackage{graphicx}
\usepackage[table,xcdraw]{xcolor}
\usepackage{float}
\usepackage{subcaption}

\usepackage[shortlabels,inline]{enumitem}
\usepackage{makecell}
\usepackage{longtable}
\usepackage{multirow}
\usepackage{booktabs}
\usepackage{tabularray}
\UseTblrLibrary{diagbox}
\usepackage{arydshln}
\usepackage{colortbl}
\usepackage{hhline}

\usepackage{url}
\usepackage{textcomp}
\usepackage{pifont}
\usepackage{ragged2e}
\usepackage[normalem]{ulem}
\usepackage{orcidlink}

\usepackage[linesnumbered,ruled,vlined]{algorithm2e}

\usepackage{pgfplots}
\pgfplotsset{compat=1.16}

\usepackage{siunitx}
\usepackage{tikz}
\usepackage{etoolbox}

\usepackage[
  font=footnotesize,
  justification=justified,
  format=plain,
  skip=0pt,
  belowskip=0pt,
  aboveskip=0pt
]{caption}

\usepackage{hyperref}
\usepackage[capitalise,nameinlink]{cleveref}

\biboptions{sort&compress}

\journal{Journal of Network and Computer Applications}

\definecolor{heat1}{RGB}{247,252,245}
\definecolor{heat2}{RGB}{229,245,224}
\definecolor{heat3}{RGB}{199,233,192}
\definecolor{heat4}{RGB}{161,217,155}
\definecolor{heat5}{RGB}{116,196,118}
\definecolor{heat6}{RGB}{49,163,84}

\makeatletter

\newcommand{\hc@color}[1]{%
  \ifdim#1pt<0.74pt\cellcolor{heat1}\else%
  \ifdim#1pt<0.80pt\cellcolor{heat2}\else%
  \ifdim#1pt<0.86pt\cellcolor{heat3}\else%
  \ifdim#1pt<0.91pt\cellcolor{heat4}\else%
  \ifdim#1pt<0.96pt\cellcolor{heat5}\else%
  \cellcolor{heat6}\fi\fi\fi\fi\fi%
}

\def\hc#1{\hc@parse#1\relax\relax}

\def\hc@parse#1#2\relax{%
  \ifx#1\textbf%
    \textbf{\hc{#2}}%
  \else
    \ifx#1\uline%
      \uline{\hc{#2}}%
    \else
      \hc@color{#1#2}#1#2%
    \fi
  \fi
}

\newcommand{\cmark}{\textcolor{green!50!black}{\ding{51}}}
\newcommand{\xmark}{\textcolor{red}{\ding{55}}}
\newcommand{\SYS}{QUEST\xspace}

\makeatother

\begin{document}

\begin{frontmatter}

\title{QUEST: \underline{Qu}antum-inspired \underline{E}nergy- and AoI-Aware Task \underline{S}cheduling in Edge-Cloud Con\underline{t}inuum}

\author[inst1]{Abolfazl Younesi}
\ead{Abolfazl.Younesi@ieee.org}

\author[inst1]{Mehrab Toghani}
\ead{mehrab.toghani@gmail.com}

\author[inst4]{Alberto Marchisio}
\ead{chisio@sdu.dk}

\author[inst2,inst3]{Nouhaila Innan\textsuperscript{*}}
\ead{nouhaila.innan@nyu.edu}

\author[inst2,inst3]{Muhammad Shafique}
\ead{muhammad.shafique@nyu.edu}

\affiliation[inst1]{
  organization={Independent Researcher}
}

\affiliation[inst2]{
  organization={eBRAIN Lab, Division of Engineering, New York University Abu Dhabi},
  city={Abu Dhabi},
  country={United Arab Emirates}
}

\affiliation[inst3]{
  organization={Center for Quantum and Topological Systems, NYUAD Research Institute, New York University Abu Dhabi},
  city={Abu Dhabi},
  country={United Arab Emirates}
}

\affiliation[inst4]{
  organization={SDU Microelectronics, Institute of Mechanical and Electrical Engineering, University of Southern Denmark},
  city={Odense},
  country={Denmark}
}
\cortext[corresponding]{Corresponding author}
\begin{abstract}
The edge–cloud continuum has become the de facto substrate for data-intensive IoT applications, yet current schedulers struggle to balance energy efficiency, resource heterogeneity, and data freshness. We introduce QUEST, a quantum-inspired NSGA-III framework implemented on classical hardware {(no quantum speedup is claimed)} that incorporates superposition and entanglement into a decentralized search procedure and includes a Task-Oriented Dynamic Voltage and Frequency Scaling (TODVFS) module. QUEST jointly optimizes energy consumption by selecting the best CPU frequency that still meets each task’s deadline, Age of Information (AoI), {and resource utilization, and additionally reduces makespan as a secondary performance metric}, while seamlessly handling heterogeneous edge and cloud resources.
A {distributed implementation with bounded per-round coordination (compact node-state reports and the final schedule) and a per-generation search cost that grows quasi-linearly with the number of tasks} lets each node make local scheduling decisions. Extensive experiments covering up to 50 edge devices and realistic scientific as well as Alibaba-trace workloads show that QUEST (i) reduces energy consumption by 20{--}40\%, (ii) reduces average AoI by up to 2\texttimes, (iii) lowers deadline-violation rates by 4 percentage points, and (iv) shortens makespan by as much as 1.5\texttimes~compared with six state-of-the-art baselines. {An ablation and a controlled comparison with classical NSGA-III isolate the contribution of the quantum-inspired operators, whereas the gains over the external baselines reflect the joint effect of the search operators, TODVFS, and distributed execution.}
\end{abstract}

\end{frontmatter}


\section{Introduction}
\label{sec:introduction}
One of the paradigmatic shifts in the ubiquitous computing era is the emergence of the edge-cloud continuum, which bridges the gaps between resource-constrained edge devices and powerful cloud infrastructure \cite{nagarajan2026qos,al2024computing,11404156,GHOSH2026108095,nguyen2024qfaas,10820033, 10504774}. This distributed computing paradigm has become increasingly vital in the current era of the ``age of information (AoI)'' \cite{10286022}, a metric that quantifies information freshness by measuring the time elapsed since the generation of the most recently received update, which plays a crucial role in system performance \cite{9739124,10304273,10620407}. In this context, massive volumes of data are continuously generated, collected, and analyzed to enable intelligent decision-making. Such a hybrid model is essential for meeting the demands of ever-increasing data-intensive applications related to smart cities, industrial IoT (IIoT), autonomous vehicles, and beyond \cite{milojicic2020Edge, al2024computing, 10820033, 10504774}. In these scenarios, timely and accurate data delivery is crucial, as even slight delays or staleness can significantly impact the usefulness of the information, particularly in safety-critical and real-time analytics tasks.

However, task scheduling faces unique challenges in this heterogeneous environment, particularly regarding energy efficiency and data freshness.
Data freshness, defined as the temporal validity of information relative to its generation time \cite{10286022}, is often encapsulated by the concept of AoI.
These considerations remain critical factors in modern distributed systems \cite{dankolo2024enhanced, milojicic2020Edge, al2024computing, 10210423}.
The AoI metric specifically captures this freshness by measuring the time difference between the current time and the timestamp of the most recent data update received by the destination, providing a quantitative measure of information staleness \cite{10286022,10438833, 10620407}. Task scheduling in distributed systems has been extensively investigated yet \cite{GHOSH2026108095,younesi2026efaasquantumclassicalserverlessentangled, 9739124, 9796654, 10449431, 10438833, 10106033, 9403379, younesi2024novel, 8737497, 10735360}; the edge-cloud continuum introduces new dimensions of complexity. Unlike the traditional cloud-centric model, this paradigm must address resource heterogeneity, network dynamism, energy constraints, and heightened sensitivity to data age \cite{10449431,10438833,9796654,10106033,10210423}. These factors are especially pronounced in real-time, latency-sensitive applications, where the value of information decays rapidly as it becomes outdated. Similar challenges in heterogeneous fog-edge systems, especially regarding real-time constraints and workload variability, have been analyzed in prior work \cite{DehnaviFahringer2019}.

\begin{figure}[!t]
    \centering
    \begin{subfigure}[t]{0.8\columnwidth}
        \centering
        \includegraphics[width=\linewidth]{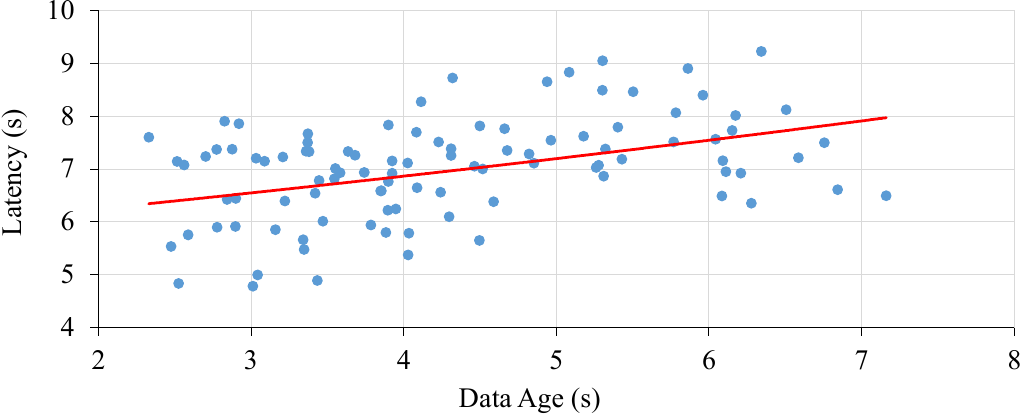}
        \vspace{-0.6cm}
        \caption{Correlation between Latency and Age of Information}
        \label{fig:motive-trade}
    \end{subfigure}
    \begin{subfigure}[t]{0.40\columnwidth}
        \centering
        \includegraphics[width=\linewidth]{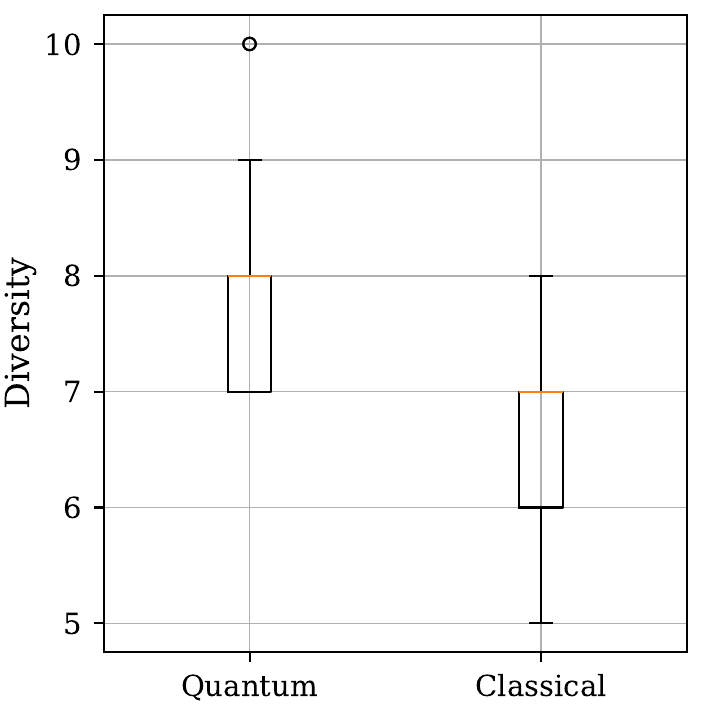}
        \vspace{-0.6cm}
        \caption{Diversity of Solutions}
        \label{fig:dv-convergence}
    \end{subfigure}
    \begin{subfigure}[t]{0.42\columnwidth}
        \centering
        \includegraphics[width=\linewidth]{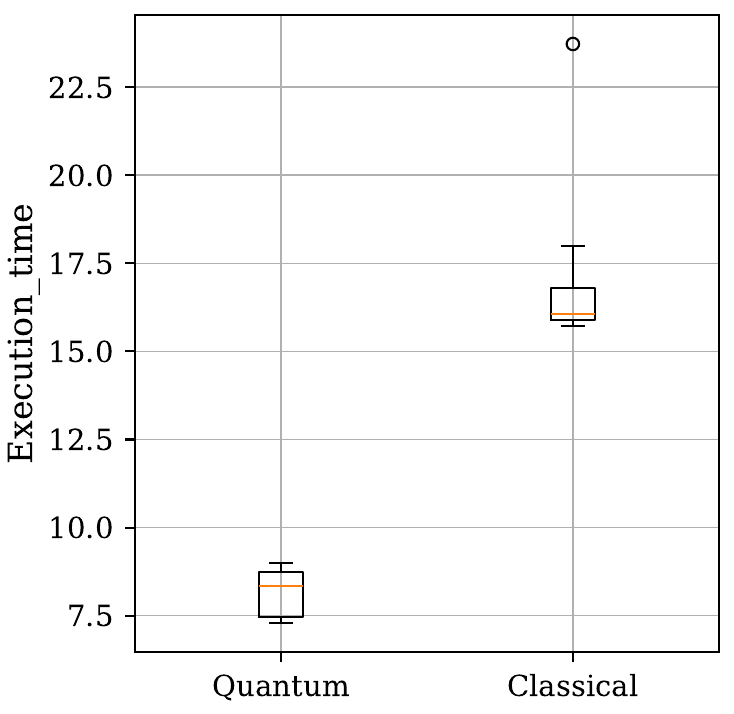}
        \vspace{-0.6cm}
        \caption{Execution time of the algorithm}
        \label{fig:ec-convergence}
    \end{subfigure}

    \caption{{Performance comparison between quantum and classical NSGA-III using the Alibaba cluster trace with a workload of 2000 tasks mapped to large-scale heterogeneous edge-cloud nodes as shown in Section \ref{sec:Performance Evaluation}.}}
    \label{fig:Motivaion}
\end{figure}

Figure~\ref{fig:Motivaion} compares quantum and classical multi-objective optimization approaches, highlighting key challenges and limitations of existing methods.

\textbf{Observation 1:} Figure~(\ref{fig:motive-trade}) shows that data freshness degrades under high end-to-end latency network conditions which is also confirmed by \cite{9707479}. Such delays directly impact the performance of real-time applications, emphasizing the urgent need to develop optimization techniques that reduce end-to-end latency while maintaining energy efficiency.  

\textbf{Observation 2:} In terms of the diversity of solutions in Figure~(\ref{fig:dv-convergence}), where diversity is measured as the spread of non-dominated solutions across the obtained Pareto front, the Quantum-inspired NSGA-III approach consistently achieves a minimum \texttimes 1.4 higher diversity of solutions than classical NSGA-III, as indicated by the median and interquartile range, suggesting it produces a more diverse and better-distributed Pareto front. On the other hand, the classical NSGA-III approach~\cite{6600851} exhibits lower diversity, with greater variability and more outliers. Regarding the algorithm execution times in Figure~(\ref{fig:ec-convergence}), convergence speed is measured as the time the optimizer takes to reach a stable Pareto front under the same stopping criteria and computational budget. The quantum algorithm significantly outperforms the classical version, achieving faster execution times and lower deviation. From the results in Figures~(\ref{fig:dv-convergence}) and (\ref{fig:ec-convergence}), we observe that both search diversity and convergence efficiency improve by a factor of \texttimes 2.33 to \texttimes 3.57 in the quantum implementation. It is important to note that this speedup refers to the scheduler's ability to find high-quality Pareto-optimal solutions more quickly while maintaining broader exploration of the search space. This improvement translates to a 20--40\% improvement in energy consumption and Age of Information (AoI), as detailed in Section~\ref{sec:Performance Evaluation}.

These observations suggest that the limitation is not the inability of classical metaheuristics to solve scheduling problems, but rather their reduced effectiveness when the search space becomes highly heterogeneous, strongly constrained, and dominated by long-range task dependencies. Standard evolutionary operators typically rely on local perturbations that fail to preserve the delicate predecessor-successor timing chains essential for optimizing AoI in complex DAGs \cite{9739124,10106033}. Specifically, classical crossover and mutation operators treat task assignments as independent variables. However, minimizing AoI requires maintaining strict temporal proximity between dependent tasks. Random gene swapping frequently ruptures these temporal links, causing cascading staleness penalties that localized heuristics cannot easily repair. Consequently, as the solution space expands, these local operators struggle to capture global dependencies, leading to slow convergence and entrapment in local optima. This specific limitation highlights an urgent need for optimization paradigms capable of modeling global structure and non-local correlations inherent to quantum computing.

{\textbf{Motivation: The AoI-DVFS Coupling Trap.} Why do classical schedulers struggle in this environment? Consider a simple chain: \textit{Task A $\rightarrow$ Task B}. A classical energy-aware scheduler might aggressively scale down the CPU frequency for \textit{Task A} to save power, provided it still finishes before the deadline. However, AoI measures the time elapsed since data generation. Slowing down \textit{Task A} increases the data packet's generation time. Consequently, when \textit{Task B} eventually receives this input, the data is already ``stale'' (high AoI), potentially rendering the computation useless for real-time analytics. Classical heuristics typically treat Energy and Latency as competing objectives but fail to model the functional dependency whereby upstream energy savings directly penalize downstream information freshness. \SYS{} addresses this by utilizing quantum-inspired global search (see~\cref{sssub:QFT}) {to expose non-local dependencies across the DAG through a transform that couples task-node choices over the whole topological order.} {For a fixed placement, lowering the CPU frequency saves energy but delays completion, so the two objectives pull in opposite directions along the frequency axis. \SYS{} treats this as a genuine trade-off, while the choice of placement offers additional room to improve freshness (Section~\ref{sec:SystemModel}).}

To address these challenges, we incorporate quantum computing principles into the NSGA-III framework \cite{6600851}. We utilize quantum superposition to represent multiple scheduling configurations simultaneously, thereby addressing the entanglement of the search space volume and preserving beneficial task-node correlations. Building on this foundation, we develop a Quantum-inspired NSGA-III algorithm (\SYS) that navigates the intricate solution space more efficiently while balancing trade-offs among energy efficiency, resource utilization, and AoI. {We stress that \SYS{} runs entirely on classical hardware and claims no quantum speedup. The benefit of its operators relative to classical ones is assessed empirically through ablations and a controlled comparison with classical NSGA-III.}

To the best of our knowledge, {\SYS represents a novel integration of} quantum computing principles with NSGA-III, offering a distinct approach to multi-objective task scheduling. This fusion aims to improve performance across the edge-cloud continuum, ensuring energy savings and the timely delivery of high-quality information, ultimately reducing AoI and enhancing decision-making capabilities.

\SYS addresses the immediate challenges of task scheduling in the edge-cloud continuum and demonstrates the potential of quantum-inspired algorithms.

\textbf{In a nutshell, the salient contributions of \SYS{} are}:
\begin{itemize}[wide]
    \item[\textbf{C1)}] We introduce a holistic framework for task scheduling in the edge-cloud continuum, addressing the interplay of energy efficiency, task heterogeneity, and data freshness through an AoI metric.
    \item[\textbf{C2)}] We introduce the first integrated Quantum-inspired NSGA-III algorithm, {exploiting quantum-inspired operators that are designed to accelerate convergence in multi-objective optimization.} \SYS{} concentrates the search effort on high-quality solution regions, achieving empirically observed speedups of 2\texttimes–3\texttimes~{compared with classical NSGA-III in our controlled comparison (Table~3, \cref{fig:Motivaion})}, a critical factor in time-sensitive optimization tasks.
    \item[\textbf{C3)}] We propose a Task-Oriented Dynamic Voltage and Frequency Scaling (TODVFS) algorithm that dynamically adjusts the operating frequency and supply voltage of computing nodes to minimize energy consumption while meeting task deadlines. 
    The TODVFS algorithm uses a novel frequency-scaling mechanism to balance active and idle energy consumption, significantly reducing overall energy usage without compromising performance.
    \item[\textbf{C4)}] We design a distributed implementation that enables decentralized decision-making across heterogeneous, geographically dispersed edge-cloud resources, {and remains stable from 10 to 50 edge nodes in our experiments.} {Coordination is limited to one report-disseminate exchange per scheduling round, and the per-generation search cost grows quasi-linearly with the number of tasks (Section~\ref{sec:NSGA-III Algorithm}).}
\end{itemize}
{Experiments on Alibaba traces and four scientific DAG workloads \cite{montage2024,4723958,10323098,10820029,10858411} show that, compared with the baselines, \SYS{} (i) lowers total energy by 20--40\%, (ii) reduces average AoI by up to 2\texttimes, (iii) reduces deadline violations by 4 percentage points, and (iv) shortens makespan by up to 1.5\texttimes~(\cref{sec:Experiment results}, \cref{fig:Data-comparison,fig:ms-comparison}, \cref{tab:success_1,tab:success_2}).}
{These gains reflect the joint effect of the quantum-inspired search operators, TODVFS, and distributed execution. The contribution of the search operators alone is isolated through the ablation and controlled comparison with classical NSGA-III (Table~3, \cref{fig:Motivaion}).}

The remainder of this paper is structured as follows: Section \ref{sec:Background} reviews related work. Section \ref{sec:SystemModel} defines the system model and formally defines the problem. Section \ref{sec:NSGA-III Algorithm} elucidates the quantum-inspired NSGA-III algorithm. Section \ref{sec:Performance Evaluation} presents a comprehensive performance evaluation and analysis of results. Finally, Section \ref{sec:Conclusion} concludes the paper. 

\section{Related Work}
\label{sec:Background}
\subsection{Classical Scheduling and AoI Minimization in Edge-Cloud}
Several studies have specifically focused on minimizing the AoI and optimizing resource allocation in edge computing and IIoT systems. In 2022, Zhu and Gong \cite{9798088} proposed three online scheduling policies to enhance information freshness, combining status updates with mobile edge computing by modeling packet dynamics. In 2024, Xie et al. \cite{10106033} developed scheduling strategies using deep reinforcement learning, specifically the GE-DQN and GE-BDQN algorithms, to reduce AoI in multisensor multiserver IIoT environments. Similarly, Saurav and Vaze, in 2023 \cite{10304273}, focused on minimizing energy consumption while maintaining AoI under peak constraints by modeling packet transmission over a fixed horizon.

To address workflow scheduling in these heterogeneous environments, researchers have also employed standard evolutionary and hybrid approaches. Dankolo  et al. in 2024 \cite{dankolo2024enhanced} introduced a Modified Flower Pollination algorithm (MFPA) to improve task scheduling and resource allocation in the edge-cloud continuum by enhancing its exploration and exploitation capabilities. Peng et al. in 2023 \cite{9730016} addressed computation offloading in IIoT employing a classical NSGA-III and advanced weighting methods to improve scheduling for complex workloads. Furthermore, evolutionary multi-objective workflow scheduling is effective in heterogeneous and volatile distributed environments \cite{11404156}. {Karami et al.~\cite{karami2024bi} combine NSGA-II with a semi-greedy population initialization for bi-objective workflow scheduling in virtualized fog--cloud environments. Their seeding strategy improves the initial population, whereas \SYS{} changes the variation and selection operators; the two are orthogonal, and a semi-greedy seed could be plugged into \texttt{Init\_Q\_Pop} (Algorithm~\ref{alg:qensga}, Line~\ref{alg:qensga:line1}) in future work. The evolutionary family is covered in our evaluation by NSGA-III~\cite{9730016} and by the controlled comparison with classical NSGA-III (Table~3, \cref{fig:Motivaion}).}
Regarding hybrid strategies, Zhao et al. \cite{zhao2024adaptive} developed ACOL-ECW in 2024, an adaptive computation offloading method integrating fuzzy inference systems with multi-objective optimization. Moreover, Fang et al. proposed the L2I algorithm in \cite{10701344}, which integrates reinforcement learning with heuristic methods to optimize task scheduling and data placement in edge-based AIoT systems.
However, as system scale and heterogeneity increase, these classical approaches often suffer from slow convergence and local optima. Their reliance on local perturbations or incremental reward-based updates limits their ability to capture global task--node dependencies induced by AoI constraints, heterogeneous communication delays, and DVFS coupling. This limitation motivates the need for optimization paradigms that can model global structure and non-local correlations in large-scale, latency-sensitive edge-cloud workflows.

{Research on deterministic task offloading in the IoT--edge--cloud continuum prioritizes deadline satisfaction. Aghababaiyan et al.~\cite{aghababaiyan2025deterministic} make deadline completion, rather than minimal per-task latency, the primary objective of offloading, and their follow-up~\cite{aghababiyan2026timing} adds execution timing control, planning when tasks start to avoid transient congestion when tasks coincide. \SYS decides where each task runs and at which frequency, but not when it starts. Future work could extend the decision vector to incorporate task start-time offsets within the available slack $\Delta_k$. \SYS is also a heuristic search: its deadline satisfaction rate (0.84-0.98, Tables~6 and~7) is empirical and best-effort, with no worst-case bound, so it is not suitable on its own for safety-critical workloads, where deterministic guarantees (e.g., worst-case estimates, admission control) would be needed.}

\vspace{-0.7cm}
\textcolor{black}{
\subsection{Quantum-Inspired Optimization for Scheduling}
To address the limitations of classical schedulers in high-dimensional and tightly coupled search spaces, recent work has explored quantum-inspired optimization. By emulating principles such as superposition, interference, and amplitude amplification, these methods enable global exploration and improved convergence compared to classical heuristics.}

\textcolor{black}{
\subsubsection{Quantum Particle Swarm and Gravitational Search}
Bey et al. \cite{bey2024quantum} introduced a quantum-inspired particle swarm optimization (PSO) for service placement in edge computing, addressing resource constraints by integrating quantum principles, including a quantum particle representation and double hashing. Wang et al. \cite{wang2023application} (2023) utilized QPSO for task scheduling in device-edge-cloud cooperative computing, modeling the problem as a maximization of user satisfaction under deadline constraints using quantum dynamics. Brahmi et al. in \cite{brahmi2024eqgsa} presented EQGSA-DPW, a quantum-inspired gravitational search algorithm for optimizing data placement in multi-cloud environments.}

\textcolor{black}{
\subsubsection{Quantum Genetic and Hybrid Algorithms}
In the domain of genetic algorithms, Hussain et al. (2022, 2024) developed MQGA \cite{hussain2022multi} and CQGA \cite{hussain2024cost}, which use quantum-inspired genetic algorithms (QGA) to optimize healthcare workflows in hybrid cloud systems, with a focus on reducing makespan and balancing execution time with cost.
In 2023, Jain et al. \cite{jain2023quantum} proposed two quantum-inspired algorithms, IQSSA and QSSGWA, for SLA-based task scheduling in cloud computing, enhancing convergence speed and achieving global optimization. However, none of the above quantum-inspired methods have been applied to the real edge–cloud continuum, nor do they address AoI-aware, DVFS-constrained, or latency-sensitive scheduling on real distributed testbeds. Existing QI approaches operate exclusively in cloud-only or simulated environments. This gap highlights a vital opportunity: employing quantum-inspired operators that can {expose non-local structure} in complex scheduling landscapes, thereby addressing scalability and heterogeneity challenges where classical methods fall short.}

\textcolor{black}{
\textbf{Gap Analysis.}
Compared with existing approaches, \SYS enables decentralized decision-making across heterogeneous nodes under dynamic workloads, bridging theoretical advancements with practical applications, a feature rarely addressed by competing algorithms. Additionally, unlike existing methods focused on simulations (as detailed in Table \ref{table:config1}), to our knowledge, {\SYS is the first to integrate QFT-, QPE-, and QAA-inspired operators} into a multi-objective scheduler for real Edge–Cloud infrastructures. {These operators are classical computations inspired by quantum primitives and provide capabilities that standard crossover and mutation lack in a single step, such as non-local coupling of task-node choices across the topological order (via QFT), a deterministic scalar quality signal (via QPE), and quantile-based selection pressure (via QAA). Their benefit is assessed empirically (Table~3, \cref{fig:Motivaion}).}}

\definecolor{Silver}{rgb}{0.752,0.752,0.752}
\definecolor{BerylGreen}{rgb}{0.819,0.89,0.76}
\begin{table}
\small
\centering
\caption{Summary of related work (EC: Energy Consumption, MS: Makespan, LB: Load Balancing). {$^{\dagger}$For \SYS, makespan is a secondary evaluation metric rather than an explicit optimization objective; its explicit objectives are energy consumption, data age (AoI), and resource utilization (Section~\ref{sec:SystemModel}).}}
\label{table:config1}
\resizebox{\linewidth}{!}{%
\begin{tblr}{
  cells = {c},
  row{1} = {Silver,font=\bfseries},
  row{2} = {Silver,font=\bfseries},
  row{13} = {BerylGreen},
  cell{1}{1} = {r=2}{},
  cell{1}{2} = {r=2}{},
  cell{1}{3} = {r=2}{},
  cell{1}{4} = {c=4}{},
  vlines,
  hline{1,14} = {-}{},
  hline{2-3} = {4-7}{},
}
Refs. & Infrastructure & Method & Objectives &  &  & \\
 &  &  & AoI & EC & MS & LB\\
\cite{bey2024quantum} & Edge & QPSO & \xmark & \cmark & \xmark & \cmark\\
\cite{brahmi2024eqgsa} & Cloud & QGSA & \xmark & \cmark & \xmark & \xmark\\
\cite{wang2023application} & Edge-Cloud & QPSO & \xmark & \xmark & \cmark & \xmark\\
\cite{jain2023quantum}, \cite{hussain2024cost} & Cloud & QSSGWA, CQGA & \xmark & \xmark & \cmark & \xmark\\
\cite{hussain2022multi} & Cloud & MQGA & \xmark & \cmark & \cmark & \xmark\\
\cite{dankolo2024enhanced} & Edge-Cloud & MFPA & \xmark & \xmark & \cmark & \xmark\\
\cite{10701344} & Edge-AIoT & RL & \xmark & \cmark & \cmark & \xmark\\
\cite{zhao2024adaptive},\cite{9730016} & Edge-Cloud & MOEA-II, NSGA-III & \xmark & \cmark & \cmark & \cmark\\
\cite{10106033},\cite{9798088} & Edge & RL, Heuristic & \cmark & \xmark & \xmark & \xmark\\
\cite{10304273} & N/A & Greedy & \cmark & \cmark & \xmark & \xmark\\
QUEST & Edge-Cloud & QNSGA-III & \cmark & \cmark & \cmark{$^{\dagger}$} & {\ding{55}}
\end{tblr}
}
\end{table} 

\section{System Model and Problem Formulation}
\label{sec:SystemModel}

\subsection{Edge-Cloud Continuum Architecture}

We model the edge-cloud continuum as a directed acyclic graph (DAG) $G = (V, E)$ \cite{10177411}, where $V = \{v_1, v_2, \dots, v_n\}$ represents the set of computing nodes (including both edge devices and cloud servers), and $E$ represents the set of communication links between nodes. Each node $v_i \in V$ is characterized by a tuple with three elements ({$PC_i^{\max}$, $M_i$, $P_i^{\mathrm{idle}}$}) where {$PC_i^{\max}$ is the processing capacity at the maximum frequency} (in instructions per second), $M_i$ is equivalent to available memory (in bytes), and {$P_i^{\mathrm{idle}}$ is the idle power consumption (in watts)}. Additionally, each link $(v_i, v_j) \in E$ is shown by a tuple with two elements ($B_{ij}$, $L_{ij}$) which $B_{ij}$ means bandwidth (in bits per second) and $L_{ij}$ is latency (in seconds){, which enters the communication delay $T_k^{\text{comm}}$ of Eq.~\eqref{eq:comm_time}}.

\definecolor{Silver}{rgb}{0.752,0.752,0.752}

\begin{table}[b]
\centering
\caption{Table of Notation}
\label{tab:notations}
\resizebox{\linewidth}{!}{%
\begin{tabular}{|c|l||c|l|}
\hline
\rowcolor{Silver} \textbf{Symbol} & \textbf{Description} & \textbf{Symbol} & \textbf{Description} \\ \hline
$V$ & Set of computing nodes & $Pr_k$ & {Criticality weight (priority) of task $u_k$, used in $\beta(u_k)$} \\ \hline
$E$ & Set of communication links & $C_{ik}$ & Compatibility of task $u_k$ with node $v_i$ \\ \hline
$PC_i$ & Processing capacity of node $v_i$ & $S_{ij}$ & Similarity between tasks {$u_i$ and $u_j$} \\ \hline
$M_i$ & Available memory of node $v_i$ & $EC$ & Energy consumed by $u_k$ on $v_i$ \\ \hline
$B_{ij}$ & Bandwidth between nodes $v_i, v_j$ & $A(u_k, t)$ & {Freshness penalty} of task $u_k$ at time $t$ \\ \hline
$L_{ij}$ & Latency between nodes $v_i, v_j$ & $\alpha(u_k)$ & Linear aging factor for task $u_k$ \\ \hline
$I_k$ & Number of instructions for $u_k$ & $\beta(u_k)$ & Exponential aging factor for task $u_k$ \\ \hline
$D_k$ & Data size of task $u_k$ (bytes) & $\gamma(u_k)$ & Exponential aging rate for task $u_k$ \\ \hline
$\Delta_k$ & {Relative deadline (time budget) of task $u_k$} & $\theta_k$ & Data age threshold for task $u_k$ \\ \hline
$R_k$ & Resource requirements of $u_k$ & {$\tau(u_k,t)$} & {Raw data age of $u_k$ at time $t$} \\ \hline
{$P_i^{\text{idle}}$} & {Idle power of node $v_i$} & {$PC_i^{\max}$} & {Processing capacity of $v_i$ at maximum frequency} \\ \hline
{$\Lambda_j$} & {Deadline of application $A_j$} & {$\Pi_k$} & {Longest nominal path cost through $u_k$} \\ \hline
\end{tabular}%
}
\end{table}

\subsection{Task Model and Heterogeneity}
Let {$\mathcal{A} = \{A_1, A_2, \dots, A_q\}$} denote the set of applications to be scheduled. Each application {$A_j \in \mathcal{A}$} is structured as a DAG {$G_j = (\mathcal{U}_j, \mathcal{F}_j)$}, where {$\mathcal{U}_j$} represents the set of tasks within application {$A_j$} \cite{10994299}. {$\mathcal{F}_j \subseteq \mathcal{U}_j \times \mathcal{U}_j$} captures the dependencies between these tasks, ensuring the graph remains acyclic. 

{We define the set of tasks to be scheduled as $\mathcal{U} = \bigcup_{A_j \in \mathcal{A}} \mathcal{U}_j = \{u_1, u_2, \dots, u_m\}$, where $m$ is the total number of tasks.} Each task \mbox{$u_{k}= \left(I_{k}, D_{k}, \Delta_{k}, R_{k}, Pr_{k}\right)$} is defined by the number of instructions $I_{k}$, data size (in bytes) $D_{k}$, deadline $\Delta_{k}$, resource requirements $R_{k}$, and priority $Pr_{k}$. {$Pr_k\ge 0$ is a dimensionless criticality weight. It is used only in Eq.~\eqref{eq:data_age}, through the weight $\beta(u_k)$ of the exponential urgency term of safety-critical or real-time tasks. $Pr_k$ imposes no hard precedence or dispatch order; its influence on prioritization and resource allocation is indirect, through the data-age objective of Section~\ref{sec:objectivefun}: schedules that leave high-$Pr_k$ critical tasks with stale data receive a larger penalty and are penalized more heavily during selection.}

To capture task heterogeneity, we introduce a compatibility matrix $C$, where $C_{ik} = 1$ if task $u_k$ can be executed on node $v_i$, and $0$ otherwise. {$C_{ik}$ is derived from a detailed hardware-software capability check. Specifically, node $v_i$ must satisfy all requirements in the task descriptor $R_k$. Formally, we define:
\[\scriptsize
C_{ik} = \mathbb{1}\!\left[\, R_k \subseteq \mathrm{Capabilities}(v_i)\,\right],
\]
where $\mathrm{Capabilities}(v_i)$ is a hardware-software feature vector synchronized across the cluster. This ensures that $C$ reflects real execution feasibility in heterogeneous edge-cloud environments \cite{7919155}.} 
The compatibility matrix $C$ and the task similarity matrix $S$ are defined as:
\begin{equation}
\resizebox{0.89\linewidth}{!}{$
\begin{aligned}
C &=
\begin{bmatrix}
C_{11} & C_{12} & \dots & C_{1m} \\
C_{21} & C_{22} & \dots & C_{2m} \\
\vdots & \vdots & \ddots & \vdots \\
C_{n1} & C_{n2} & \dots & C_{nm}
\end{bmatrix}
\qquad
S =
\begin{bmatrix}
S_{11} & S_{12} & \dots & S_{1m} \\
S_{21} & S_{22} & \dots & S_{2m} \\
\vdots & \vdots & \ddots & \vdots \\
S_{m1} & S_{m2} & \dots & S_{mm}
\end{bmatrix},
\end{aligned}
$}
\end{equation}
where $n$ is the number of nodes, $m$ is the number of tasks, and $S_{xy} \in [0,1]$ represents the similarity between tasks $u_x$ and $u_y$.
{Similarity is derived exclusively from the dependency structure of the workflow DAG. Two tasks are considered similar if they {share substantial overlap in their locality-bounded ancestor sets}, reflecting equivalent data-precedence roles. To quantify this, we compute:
\[\scriptsize
{S_{xy} =
\begin{cases}
1, & x=y,\\[2pt]
\dfrac{\left|\mathrm{Anc}_b(u_x) \cap \mathrm{Anc}_b(u_y)\right|}{\left|\mathrm{Anc}_b(u_x) \cup \mathrm{Anc}_b(u_y)\right|}, & x\neq y,\ \mathrm{Anc}_b(u_x)\cup\mathrm{Anc}_b(u_y)\neq\emptyset,\\[8pt]
0, & \text{otherwise (both ancestor sets empty)},
\end{cases}}
\]
where $\mathrm{Anc}(u)$ denotes the set of ancestor tasks of $u$ in the DAG{, and $\mathrm{Anc}_b(u)$ its restriction to ancestors within the locality radius $b$ defined below. Two distinct entry tasks share no precedence evidence and therefore have $S_{xy}=0$, which avoids an undefined $0/0$ ratio, tasks of different applications have disjoint ancestor sets and hence $S_{xy}=0$}. For large workloads, ancestor sets are evaluated using blockwise DAG traversal, and only local neighborhoods ($b$) are considered for similarity computation~\cite{whang2016overlapping,yu2022workflow}. This reduces computational complexity from $O(m^2)$ to $O(m\,b)$, where $b \ll m$ is the DAG locality radius \cite{whang2016overlapping}, resulting in a sparse and scalable similarity matrix suitable for real-time scheduling.}



{\textbf{Deadline model.} The deadline $\Delta_k$ is a relative deadline: the time budget of task $u_k$, measured from the instant all of its predecessors have finished and covering input transfer and execution (Eqs.~\eqref{eq:pc_req}--\eqref{eq:f_i_req}). Task-level budgets are used because TODVFS needs per-task slack to select a frequency, deadline satisfaction is evaluated per task, and per-task budgets allow nodes to decide locally without global application state. Task budgets are derived from the deadline $\Lambda_j$ of application $A_j$ by path-proportional slack distribution. Let $w_k=I_k/PC^{\mathrm{ref}}$ be the nominal cost of $u_k$ at a reference capacity $PC^{\mathrm{ref}}$, and let $\Pi_k$ be the largest total nominal cost over all source-to-sink paths of $G_j$ through $u_k$. Then
\begin{equation} \label{eq:deadline_split}
\Delta_k = \Lambda_j\,\frac{w_k}{\Pi_k}.
\end{equation}
For every source-to-sink path $P$ of $G_j$ and every $u\in P$ we have $\Pi_u\ge w(P)=\sum_{v\in P}w_v$, hence $\sum_{u\in P}\Delta_u\le\Lambda_j$. Consequently, if every task completes within its budget after its ready time, every path, and therefore the application, completes within $\Lambda_j$: meeting all task deadlines is sufficient for meeting the application deadline.}

\subsection{Energy Consumption Model}
The energy consumption for executing task $u_k$ on node $v_i$ is modeled as \cite{10820033}:
\begin{equation} \label{eq:ec_baseline}
\resizebox{0.85\linewidth}{!}{$
\mbox{EC}(u_k, v_i) = 
\underbrace{P_{ik}^{\text{dyn}}(f_i) \cdot \frac{I_k}{PC_i(f_i)}}_{\text{Active energy}} 
+ 
\underbrace{P_i^{\text{idle}} \cdot \left(\Delta_k - \frac{I_k}{PC_i(f_i)}\right)}_{\text{Idle energy}}
$}
\end{equation}
{Eq.~\eqref{eq:ec_baseline} charges active energy for execution at frequency $f_i$ and idle energy for the remaining slack $\Delta_k - I_k/PC_i(f_i)$ of the task’s deadline window, during which the node is powered but not executing $u_k$. It rests on two assumptions: (a) the idle power $P_i^{\text{idle}}$ is constant and independent of $f_i$, because idle draw is dominated by static and platform components rather than the clock \cite{10820033}; and (b) the node remains powered throughout the deadline window, i.e., nodes are not consolidated or switched off. The scheduler uses Eq.~\eqref{eq:ec_baseline} to compare candidate schedules, whereas the energy reported in Section~\ref{sec:Experiment results} is measured with PowerAPI.}
We propose a Task-Oriented Dynamic Voltage and Frequency Scaling (TODVFS) algorithm (cf. \cref{alg:TODVFS}) that dynamically adjusts the operating frequency ($f_i$) and supply voltage ($SV_i$) of computing nodes to minimize energy consumption without exploding the search space dimensionality. This approach reduces energy consumption while ensuring that task deadlines are met. TODVFS acts as an inner-loop heuristic: for every candidate schedule generated by the quantum crossover, TODVFS calculates the minimum feasible frequency $f_i^{\text{req}}$ required to meet the deadline $\Delta_k$ (Eq. \ref{eq:f_i_req}). In the proposed model, the dynamic power consumption at operating frequency \(f_i\) is given by \cref{eq:p_ik}:
\begin{equation} \label{eq:p_ik}
P_{ik}^{\text{dyn}}(f_i) = C_{\text{eff}} \cdot SV_i^2(f_i) \cdot f_i,
\end{equation}
where \(C_{\text{eff}}\) is the processor’s effective capacitance, and \(SV_i(f_i)\) is the supply voltage {approximately linear in $f_i$ over the DVFS operating range, $SV_i(f_i)\approx SV_i^{\max}f_i/f_i^{\max}$, so that $P_{ik}^{\text{dyn}}\propto f_i^{3}$}. The processing capacity at frequency \(f_i\), denoted by \cref{eq:pc_i}:
\begin{equation} \label{eq:pc_i}
PC_i(f_i) = PC_i^{\max} \cdot \frac{f_i}{f_i^{\max}},
\end{equation}
is proportional to the fraction \(\tfrac{f_i}{f_i^{\max}}\), with \(PC_i^{\max}\) and \(f_i^{\max}\) being the maximum processing capacity and maximum frequency of node \(v_i\), respectively. Additionally, each node \(v_i\) has an idle power consumption \(P_i^{\text{idle}}\), which remains constant regardless of the operating frequency. The term \(\tfrac{I_k}{PC_i(f_i)}\) represents the execution time of task \(u_k\) on node \(v_i\) at frequency \(f_i\), and it must not exceed the task’s deadline \(\Delta_k\).

Frequency scaling directly affects energy consumption and task execution time \cite{10820033,younesi2024novel}. Reducing the operating frequency $f_i$ decreases the dynamic power consumption $P_{ik}^{\text{dyn}}(f_i)$ due to {the quadratic dependence of dynamic power on voltage and the approximately linear voltage-frequency relation} \cite{10820033}. However, lower frequencies increase the execution time $\tfrac{I_k}{PC_i(f_i)}$, which may lead to higher idle power consumption $P_i^{\text{idle}}$. {To meet the deadline $\Delta_k$, node $v_i$ must provide a processing capacity of at least}
\begin{equation} \label{eq:pc_req}
{
PC_i^{\text{req}}(u_k) = \frac{I_k}{\Delta_k - T_k^{\text{comm}}},
}
\end{equation}
{where $T_k^{\text{comm}}$ is the time spent receiving the input data required by $u_k$ before computation can begin. If $u_k$ receives data from a single predecessor task over the link $(v_j, v_i)$ with bandwidth $B_{ji}$ and data size $D_k$, then {$T_k^{\text{comm}} = L_{ji} + {8}\,D_k / B_{ji}$}, recovering the single-input case. If $u_k$ has multiple predecessor tasks $\text{pred}(u_k)$, each predecessor $u_p \in \text{pred}(u_k)$ delivers a data chunk of size $D_{pk}$ over a link with bandwidth $B_{p i}$ {and latency $L_{pi}$}. Since these transfers can proceed in parallel but $u_k$ cannot start until \emph{all} of its inputs have arrived, we take the bottleneck (longest) transfer:}
\begin{equation} \label{eq:comm_time}
{
{ T_k^{\text{comm}} = \max_{u_p \in \text{pred}(u_k)} \left( L_{pi} + \frac{{8}\,D_{pk}}{B_{pi}} \right).}
}
\end{equation}
{The factor $8$ converts $D_{pk}$ from bytes to bits, since $B_{pi}$ is expressed in bits per second.} {Here $L_{pi}=0$ and $D_{pk}/B_{pi}=0$ if $u_p$ runs on the same node $v_i$. Because $L_{pi}$ is a constant independent of $f_i$, it reduces the compute budget $\Delta_k-T_k^{\text{comm}}$ in Eqs.~\eqref{eq:pc_req} and~\eqref{eq:f_i_req}, and it enters $t_k^{\mathrm{fin}}$ and the deadline constraint of Section~\ref{sec:objectivefun} through $T_k^{\text{comm}}$.}

{\textbf{Shared-link contention.} Eq.~\eqref{eq:comm_time} is the planner's estimate of the transfer delay. To account for concurrent transfers and background load on shared links, a contention-aware estimate uses the number $n_{pi}(k)\ge 1$ of flows that overlap on link $(v_p,v_i)$ in the decoded schedule and a load factor $\rho_{pi}\in(0,1]$ (fair sharing):}
\begin{equation} \label{eq:comm_time_cont}
{
\tilde T_k^{\text{comm}} = \max_{u_p \in \text{pred}(u_k)} \left( L_{pi} + \frac{{8}\,n_{pi}(k)\, D_{pk}}{\rho_{pi}\, B_{pi}} \right),
}
\end{equation}
{which reduces to Eq.~\eqref{eq:comm_time} for $n_{pi}=\rho_{pi}=1$. Since $f_i^{\text{req}}$ in Eq.~\eqref{eq:f_i_req} is increasing in $T_k^{\text{comm}}$, using $\tilde T_k^{\text{comm}}\ge T_k^{\text{comm}}$ yields $\tilde f_i^{\text{req}}\ge f_i^{\text{req}}$. Hence the deadline holds whenever the realized transfer time does not exceed $\tilde T_k^{\text{comm}}$, and by the sandwich bound below the energy never exceeds $EC(f_i^{\max})$. Schedules for which congestion makes $\tilde f_i^{\text{req}}>f_i^{\max}$ are infeasible and are penalized by constrained domination (Section~\ref{sec:NSGA-III Algorithm}), so the search steers away from overloaded links.}

{Using Eq.~\eqref{eq:pc_i}, the required processing capacity is converted into the corresponding required operating frequency $f_i^{\text{req}}$ as:}
\begin{equation} \label{eq:f_i_req}
{
f_i^{\text{req}} = f_i^{\max} \cdot \frac{PC_i^{\text{req}}(u_k)}{PC_i^{\max}}
= \frac{f_i^{\max}}{PC_i^{\max}} \cdot \frac{I_k}{\Delta_k - T_k^{\text{comm}}}.
}
\end{equation}
This condition ensures the task meets its deadline. { Additionally}, the TODVFS algorithm {discards a node as infeasible only if $\Delta_k-T_k^{\text{comm}}\le 0$ or $f_i^{\text{req}}>f_i^{\max}$, i.e., when the deadline cannot be met even at the maximum frequency. If $f_i^{\text{req}}<f_i^{\min}$, the task runs at the lowest P-state $f_i^{(1)}=f_i^{\min}$ and finishes before $\Delta_k$. Here} $f_i^{\min}$ and $f_i^{\max}$ are the minimum and maximum allowable frequencies for node $v_i$.
{Real processors expose a finite P-state set $\mathcal F_i=\{f_i^{(1)}<\dots<f_i^{(S_i)}=f_i^{\max}\}$ with voltages $SV_i^{(s)}$, read from the \texttt{cpufreq} table of each node. TODVFS therefore applies $\hat f_i=\min\{f\in\mathcal F_i:\, f\ge f_i^{\text{req}}\}$, and Eqs.~\eqref{eq:ec_baseline}--\eqref{eq:p_ik} are evaluated at $(SV_i^{(s)},\hat f_i)$. Since $\hat f_i\ge f_i^{\text{req}}$, task deadlines remain satisfied and completion is never later. Because $EC$ is increasing in $f$ under Eq.~\eqref{eq:ec_baseline} (constant idle power), $EC(f_i^{\text{req}})\le EC(\hat f_i)\le EC(f_i^{\max})$ and, for $P^{\text{dyn}}\propto f^{3}$, the expected dynamic-energy overhead of rounding is $r_i-1$, where $r_i$ is the ratio of adjacent P-states.}

\begin{algorithm}[ht]
\scriptsize
\SetAlgoNoLine
\SetAlgoNoEnd
\DontPrintSemicolon
\caption{TODVFS Algorithm}
\label{alg:TODVFS}
\KwIn{$f_i^{\max}$ for each node $v_i \in V$, baseline energy consumption $EC_{\text{baseline}}$, {set of tasks $\mathcal{U}$}}
\KwOut{Optimal frequency assignments $\{f_i^*\}$ for all nodes}
\SetKwComment{Comment}{$\triangleright$}{}

\textbf{Initialization:} Set $f_i = f_i^{\max}$ for all nodes $v_i$ and compute $EC_{\text{baseline}}$ using the original energy model in \eqref{eq:ec_baseline}.\;

\ForEach{{task $u_k \in \mathcal{U}$}}{ 
\Comment*[r]{Iterative Frequency Scaling}
    Identify compatible nodes $\{v_i \mid C_{ik} = 1\}$.\;
    \ForEach{compatible node $v_i$}{
        Calculate the minimum required frequency $f_i^{\text{req}}$ to meet the deadline $\Delta_k$ using \cref{eq:f_i_req}\;
        \If{{$\Delta_k - T_k^{\text{comm}} \le 0$ or $f_i^{\text{req}} > f_i^{\max}$}}{
            {Discard $v_i$ as infeasible and skip it.}\;
        }
        {Set $\hat f_i\leftarrow\min\{f\in\mathcal F_i:\, f\ge f_i^{\text{req}}\}$\;}
        Compute the energy consumption $EC(u_k, v_i)$ at {$\hat f_i$} with \cref{eq:ec_baseline}
    }
    Select the node $v_i^*$ with the lowest $EC(u_k, v_i)$ and assign $f_i^* = {\hat f_i}$.\;
}

\textbf{Post‑Optimization:}\\
Re‑evaluate the total energy consumption $EC_{\text{total}}$ after frequency scaling.\;
\If{$EC_{\text{total}} > EC_{\text{baseline}}$}{
    Revert to baseline frequencies ($f_i = f_i^{\max}$) for critical tasks.\;
}

\textbf{Return:} Optimal frequency assignments $\{f_i^*\}$ for all nodes.\;
\end{algorithm}

\subsection{Data Age Model}
We introduce a data age model to incorporate data freshness into the scheduling process. {We first define the raw data age $\tau(u_k, t)$ of task $u_k$ as the time elapsed (in seconds) since the data associated with the task was generated:}
\begin{equation} \label{eq:raw_age}
{
\tau(u_k, t) = t - t_{\text{generation}}(u_k).
}
\end{equation}
{The reference time $t_{\text{generation}}(u_k)$ is the timestamp at which the source data on which $u_k$ depends was generated (the oldest source if $u_k$ depends on several). During scheduling, age is evaluated at the estimated completion time $t_k^{\mathrm{fin}}=t_k^{\mathrm{ready}}+T_k^{\text{comm}}+I_k/PC_i(f_i)$, where $t_k^{\mathrm{ready}}$ is the instant all predecessors of $u_k$ have finished, so that $\tau(u_k,t_k^{\mathrm{fin}})=t_k^{\mathrm{fin}}-t_{\text{generation}}(u_k)$. This is the conventional Age of Information $\mathrm{AoI}(t)=t-u(t)$, with $u(t)$ the generation time of the latest received update, evaluated when the output of $u_k$ is delivered.}
{To capture how this raw age affects scheduling decisions, we define a dimensionless freshness penalty $A(u_k,t)$ that combines a linear opportunity-cost term with an exponential urgency term:}
\begin{equation}
\label{eq:data_age}
\begin{aligned}
{A(u_k, t)} &= \alpha(u_k)\,{\tau(u_k,t)} \\
          &\quad + \beta(u_k)\exp\!\left(\gamma(u_k)\,{\tau(u_k,t)}\right),
\end{aligned}
\end{equation}
{where $A(u_k,t)$ is a unitless penalty representing the cost of scheduling/using data of age $\tau(u_k,t)$, not the age itself.} {$A(u_k,t)$ is a monotone, unitless transformation of $\tau$ used as the optimization objective, whereas the AoI metric reported in Section~\ref{sec:Experiment results} is the mean raw age $\tau$.} We derive the aging coefficients $\alpha(u_k)$, $\beta(u_k)$, and $\gamma(u_k)$ directly from the task's Quality of Service (QoS) constraints ($\Delta_k$, $Pr_k$, $\theta_k$) rather than assigning them arbitrarily. Specifically, the linear factor $\alpha(u_k)$ represents the opportunity cost of stale data and is defined as $\alpha(u_k) = \frac{1}{\theta_k}$, where $\theta_k$ is the data age threshold, {so that $\alpha(u_k)\tau(u_k,t)$ equals $1$ exactly when the raw age $\tau(u_k,t)$ reaches the threshold $\theta_k$}, ensuring the linear penalty scales relative to the maximum useful lifetime of the data. The exponential rate $\gamma(u_k)$ determines the urgency of freshness relative to the deadline $\Delta_k$. We calibrate this rate such that the penalty scales exponentially as the age approaches the deadline, formulated as $\gamma(u_k) = \frac{\ln(P_{max})}{\Delta_k}$, where $P_{max}$ is a constant representing the maximum allowable penalty at the deadline {(so that $\exp(\gamma(u_k)\tau(u_k,t)) = P_{max}$ when $\tau(u_k,t) = \Delta_k$)}. Finally, the weighting factor $\beta(u_k)$ distinguishes between task criticalities. We set $\beta(u_k) = Pr_k \cdot \mathbb{I}(\text{Critical})$, where $Pr_k$ is the task priority {(a criticality weight that influences scheduling only through this term)} and $\mathbb{I}$ is an indicator function that activates the exponential penalty strictly for safety-critical or real-time tasks. We ensure that the AoI penalty $A(u_k, t)$ scales naturally with the application domain (e.g., tight deadlines $\Delta_k \to 0$ result in a steep $\gamma(u_k)$), removing the need for manual per-domain tuning.

While \cref{eq:data_age} provides a rigorous theoretical basis, practical deployment in the edge-cloud continuum must account for timestamp drift and ``stale-but-acceptable'' data. Unlike binary freshness models that are brittle in the face of violations, our non-linear penalty function creates a continuous validity window. The linear component $\alpha(u_k)$ incurs a cost for aging but still-valid data, allowing the scheduler to use slightly stale information when fresher updates are unavailable or too energy-expensive to fetch. The exponential component only dominates as the age approaches the critical threshold $\theta_k$, preventing catastrophic staleness. Furthermore, for synchronization across heterogeneous edge nodes, we assume alignment via the standard Network Time Protocol (NTP). {Moreover}, by optimizing relative cost gradients rather than requiring absolute millisecond precision, \SYS remains robust to the minor clock drifts ($<10$ms) observed in decentralized testbeds, assuming standard NTP synchronization \cite{mills-ntp-accuracy,211255,bolze2006grid}. {The data is considered stale and must be regenerated if the raw age exceeds its threshold, i.e., if $\tau(u_k, t) > \theta_k$. The penalty $A(u_k,t)$ remains finite and is instead used to bias scheduling decisions toward fresher data \emph{before} this hard limit is reached.}

{\textbf{Energy--freshness trade-off under TODVFS.} For a fixed placement of $u_k$ on $v_i$, $EC$ is increasing in $f$ (constant idle power, Eq.~\eqref{eq:ec_baseline}), whereas the completion age $\tau(u_k,t_k^{\mathrm{fin}})$, with $t_k^{\mathrm{fin}}=t_k^{\mathrm{ready}}+T_k^{\text{comm}}+I_kf_i^{\max}/(PC_i^{\max}f)$, is decreasing in $f$, and $A$ is increasing in $\tau$. The pair $(EC(f),A(f))$ is therefore strictly conflicting on $[f_i^{\text{req}},f_i^{\max}]$ and all its points are mutually non-dominated: TODVFS selects the energy-optimal end $\hat f_i$, and $f_i^{\max}$ is the freshness-optimal end. No scalarization is applied; NSGA-III returns the non-dominated set. At $f_i^{\text{req}}\in[f_i^{\min},f_i^{\max}]$ the completion offset equals $\Delta_k$, which is the latest completion the deadline constraint admits for that task, not an unbounded staleness. Freshness is recovered through placement, which the search controls: on nodes whose required frequency falls below $f_i^{\min}$ the task runs at $f_i^{\min}$ and finishes strictly before $\Delta_k$, so the energy-optimal frequency also improves freshness; the rounding $\hat f_i\ge f_i^{\text{req}}$ can only move completion earlier; and $T_k^{\text{comm}}$ and $t_k^{\mathrm{ready}}$ depend on where the task and its predecessors are placed. Empirically, \SYS{} with TODVFS attains the lowest AoI in every subplot of Figure~\ref{fig:Data-comparison}, while its deadline satisfaction rate is on average 2.1 percentage points below that of QUEST\_NDVFS (Section~\ref{sec:Experiment results}).}

{\textbf{Planning latency.} The search runs once per scheduling round, before dispatch, and adds a planning latency $T_{\text{sched}}$, followed by a coordination delay $T_{\text{sync}}$ (Section~\ref{sec:algoExp}), to the ready time of the entry tasks of the round. Both shift all tasks of the round by the same offset and therefore do not change how candidate schedules rank on $\tau$. A round is admissible when $T_{\text{sched}}+T_{\text{sync}}\le\min_k\big(\theta_k-\tau_k^{\text{plan}}\big)$, where $\tau_k^{\text{plan}}=\tau(u_k,t_k^{\mathrm{fin}})$ is the completion age of $u_k$ under the planned schedule, excluding the planning delay. This is enforced by choosing $G_{\max}$ such that $G_{\max}\,c_{\text{gen}}(n,m)+T_{\text{sync}}\le\min_k\big(\theta_k-\tau_k^{\text{plan}}\big)$, with $c_{\text{gen}}$ the per-generation cost of the search.}

\subsection{Multi-Objective Optimization Problem Formulation} \label{sec:objectivefun} Our goal is to derive a schedule $S$ for a given set of tasks $\mathcal{U}$ that assigns them to nodes in a way that optimizes multiple objectives. Let $x_{ik}$ be a binary variable where $x_{ik} = 1$ if task $u_k$ is assigned to node $v_i$, and $0$ otherwise. The objectives are defined as follows: The first objective is to minimize total energy consumption, expressed as {\( \min \sum_{i=1}^{n} \sum_{k=1}^{m} x_{ik} \times EC(u_k, v_i) \)}. The second objective is to minimize the average {freshness penalty}, expressed as {\( \min \frac{1}{m} \sum_{k=1}^{m} A(u_k{,t}) \)}. {The} third objective is to maximize resource utilization, represented by {\( \max \sum_{i=1}^{n} \left( \frac{\sum_{k=1}^{m} x_{ik} \times I_k}{PC_i(f_i)} \right) \)}. Intuitively, in a DVFS-enabled environment, this objective serves to minimize idle slack. By maximizing the proportion of time nodes spend actively processing tasks rather than idling, the scheduler is encouraged to scale down frequencies to match task deadlines. This complements the energy objective by leveraging the convex relationship between frequency and power consumption to reduce overall energy waste. {The third objective is not a rescaling of energy. From Eq.~\eqref{eq:ec_baseline}, $EC(u_k,v_i)=P_i^{\text{idle}}\Delta_k+\big(P^{\text{dyn}}_{ik}(f_i)-P_i^{\text{idle}}\big)t_k$ with $t_k=I_k/PC_i(f_i)$, whereas utilization is $\sum_k t_k$. Along the frequency axis the two objectives improve together ($\partial EC/\partial f>0$, $\partial t_k/\partial f<0$), whereas along the placement axis their relation depends on $P^{\text{dyn}}_i$, $P^{\text{idle}}_i$ and $PC_i$ of the heterogeneous nodes (Table~\ref{table:config}) and may take either sign. Hence neither is a monotone function of the other: energy quantifies the power cost, and utilization quantifies how much of the powered, deadline-bounded capacity is converted into useful work (cf.\ assumption~(b) above).} The problem is subject to the following constraints: The task assignment constraint, which forces each task to be assigned to precisely one resource as represented by \( \sum_i x_{ik} = 1 \) for task \( u_k \). The resource compatibility constraint, which enforces the association of a task with a compatible resource, given by \( x_{ik} \leq C_{ik} \) for nodes \( v_i \) and tasks \( u_k \). The deadline satisfaction constraint ensures that every task is finished within its deadline, expressed as \( \frac{I_k}{PC_i(f_i)} + {T_k^{\text{comm}}} \leq \Delta_k, \) {where $T_k^{\text{comm}}$ is the communication delay defined in Eq.~\eqref{eq:comm_time}, i.e., the time required to receive all of $u_k$'s input data from its predecessor tasks before execution can begin. For a task with a single predecessor and link bandwidth $B_{ij}$, $T_k^{\text{comm}}$ reduces to {$L_{ij}+{8}\,D_k/B_{ij}$}.} {The task deadline $\Delta_k$ is a relative deadline derived from the application deadline $\Lambda_j$ by Eq.~\eqref{eq:deadline_split}, so that satisfying all task deadlines implies satisfying $\Lambda_j$.} {The memory constraint ensures that, at each resource, the sum of memory required by tasks assigned to it does not exceed its available memory. This is expressed as \( \sum_{k=1}^{m} x_{ik} \times D_k \leq M_i \) for all \( i \).} Finally, to maintain data timeliness, {the raw age of the data} processed by each task $u_k$ must not exceed a threshold $\theta_k$. This is formally expressed as {$\tau(u_k, t) \leq \theta_k$}, where $t$ is the estimated {completion} time of task $u_k$. This formulation is a complex, NP-hard, multi-objective optimization problem. 

\section{Quantum-Inspired NSGA-III Algorithm}
\label{sec:NSGA-III Algorithm}
This section presents \SYS, our novel quantum-inspired NSGA-III employing key principles from quantum mechanics, superposition, entanglement, and interference to enhance classical evolutionary algorithms when applied to complex multi-objective optimization problems such as task scheduling in the edge-cloud continuum. Unlike quantum computing approaches that require specialized hardware, \SYS translates these concepts into efficient classical operations.

{We represent a schedule by a product state over the $m$ tasks. With $q=\lceil\log_2 n\rceil$ qubits per task, basis state $|j\rangle$ denotes node $v_j$ (of $n$ nodes):
\begin{equation}\label{eq:psi}\footnotesize
|\psi\rangle=\bigotimes_{k=1}^{m}\sum_{j}\alpha_{kj}|j\rangle_k,\qquad \sum_j|\alpha_{kj}|^2=1,\quad \alpha_{kj}=0\ \text{if } C_{jk}=0 \text{ or } j>n,
\end{equation}
where $C_{jk}=1$ iff node $v_j$ is compatible with task $u_k$. The state is initialized uniformly on the compatible nodes $S_k=\{j:C_{jk}=1\}$, $\alpha_{kj}=|S_k|^{-1/2}$ (a Hadamard state restricted to $S_k$). Measuring task $k$ returns node $j$ with probability $|\alpha_{kj}|^2$, so every measured schedule satisfies the assignment and compatibility constraints of Section~3.5 by construction. Deadline, memory and data-age constraints are handled by constrained domination in Non\_Dom\_Sort (a feasible schedule dominates an infeasible one; among infeasible ones the smaller total violation wins).}

\subsection{Quantum Gates and Operations}
We emulate three quantum operations on the amplitude representation of Eq.~\eqref{eq:psi} (\cref{alg:QFT,alg:QPE,alg:QAA}). {Each has a defined scheduling role, and none needs quantum hardware.} Their roles are: {exposing non-local structure} (\cref{sssub:QFT}), {providing a deterministic quality signal} (\cref{sssub:QPE}), and {applying selection pressure to promising schedules} (\cref{sssub:QAA}). {These operators are classical computations inspired by quantum primitives and do not claim a quantum speedup. QFT couples task--node choices across the entire topological order, which local operators cannot do in a single step; QPE supplies a deterministic scalar quality signal (the quantized worst normalized objective) in place of crowding-distance tie-breaking; and QAA applies quantile-based selection pressure that maintains non-zero probabilities for unmarked schedules. Their performance relative to classical operators is assessed empirically through the ablation in \cref{tab:ablation} and the comparison with classical NSGA-III in \cref{fig:Motivaion}.}


\subsubsection{Quantum Fourier Transform (QFT)} \label{sssub:QFT}
{\textbf{Encoding.} For individual $p$ and node $j$, the amplitudes along the topologically ordered task axis form a profile $(\alpha^{(p)}_{1j},\dots,\alpha^{(p)}_{mj})$, zero-padded to length $2^r\ge m$. The QFT is the unitary DFT
\begin{equation} \label{eq:qft_eq}
\widehat\alpha_{j}(\xi)=2^{-r/2}\sum_{k}\alpha_{kj}\,e^{2\pi i k\xi/2^{r}},
\end{equation}
computed by FFT in $O(m\log m)$ per profile. After the transform, {the output is truncated to its first $m$ bins and bin $\xi=k$ is re-read as the amplitude of task slot $k$ (the transform thus acts as a fixed linear mixing along the task axis);} amplitudes are re-masked by $C_{jk}$ {(mask $M=C^{\top}$)} and rows renormalized{ (a row of zero norm is reset to the uniform state on $S_k$)}, so states still encode compatible assignments only. {Eq.~\eqref{eq:qft_eq} uses the $e^{+2\pi i k\xi/2^{r}}$ convention; the opposite sign used by common FFT libraries leaves $|\widehat\alpha_j(\xi)|^2$ unchanged.}} Every transformed amplitude depends on all tasks, which couples task--node choices that local crossover cannot, and $|\widehat\alpha_j(\xi)|^2$ exposes regular use of a node along the task order (e.g., pipeline stages or repeated bottleneck links).

\begin{algorithm}[t]
\scriptsize

\caption{Quantum Fourier Transform (QFT)}
\label{alg:QFT}
\SetAlgoNoLine
\SetAlgoNoEnd
\KwIn{amplitude matrix $A\in\mathbb C^{m\times n}$, compatibility mask {$M=C^{\top}\in\{0,1\}^{m\times n}$}}
\KwOut{transformed matrix $A$}
\ForEach{node column $j=1,\dots,n$}{
  $a_j\leftarrow(\alpha_{1j},\dots,\alpha_{mj})$ zero-padded to length $2^r\ge m$\;
  $\widehat a_j\leftarrow \mathrm{FFT}(a_j)/\sqrt{2^r}$ \tcp*{Eq.~\eqref{eq:qft_eq}{; column $j$ of $\widehat A\in\mathbb C^{2^r\times n}$}}
}
{$\widehat A\leftarrow\widehat A[1{:}m,\,:]$} \tcp*{{keep first $m$ bins; bin $\xi{=}k$ is re-read as task slot $k$}}
$A\leftarrow \mathrm{Renorm}({M}\odot\widehat A)$ \tcp*{keep compatible nodes, unit-norm rows{. A zero-norm row is reset to uniform on $S_k$}}
\Return $A$\;
\end{algorithm}

\subsubsection{Quantum Phase Estimation (QPE)} \label{sssub:QPE}
{\textbf{Unitary and phase.} Let $\bar F_l(s)=(F_l(s)-z^{*}_l)/(z^{\mathrm{nad}}_l-z^{*}_l)$ be the normalized objectives of schedule $s$ (Section~3.5), $f(s)=\max_l\bar F_l(s)\in[0,1]$ (lower is better; $f=1$ if infeasible{; each $\bar F_l$ is clipped to $[0,1]$, maximization objectives such as utilization are sign-flipped before normalization, and $\bar F_l=0$ if $z^{\mathrm{nad}}_l=z^{*}_l$}), and $U=\sum_s e^{2\pi i {\varphi(s)}}|s\rangle\langle s|${ with $\varphi(s)=f(s)/2\in[0,\tfrac12]$, i.e., $U=\sum_s e^{i\pi f(s)}|s\rangle\langle s|$, so that $f=0$ and $f=1$ map to the distinct eigenphases $0$ and $\pi$}. Each $|s\rangle$ is an eigenvector of $U$ with eigenphase ${\varphi(s)}$. QPE with $t=b+\lceil{\log_2}(2+\tfrac{1}{2\epsilon})\rceil$ ancilla qubits returns an estimate $\hat\phi(s)$ with $|\hat\phi-{\varphi(s)}|\le 2^{-b}$ with probability at least $1-\epsilon$. Our emulation returns the quantization $\hat\phi(s)=2^{-t}\lfloor 2^{t}{\varphi(s)}\rfloor${, which cannot overflow the $t$-bit register since $\varphi\le\tfrac12<1$; the ranking signal is $\hat f=2\hat\phi$ (resolution $2^{1-t}$)}.}

\begin{algorithm}[t]
\scriptsize

\caption{Quantum Phase Estimation (QPE)}
\label{alg:QPE}
\SetAlgoNoLine
\SetAlgoNoEnd
\KwIn{schedule $s$, normalized objectives $\bar F_l$, precision $t$}
\KwOut{estimated phase $\hat\phi(s)$}
$f\leftarrow\max_l\bar F_l(s)$; \lIf{$s$ infeasible}{$f\leftarrow1$}
\tcp{ $U=\sum_s e^{2\pi i {f(s)/2}}|s\rangle\langle s|$, so $|s\rangle$ has eigenphase {$f(s)/2$}}
$\hat\phi\leftarrow 2^{-t}\lfloor 2^{t}{f/2}\rfloor$ \tcp*{$t$-bit estimate{, $\hat\phi\le\tfrac12$}}
\Return $\hat\phi$\;
\end{algorithm}

\noindent\textit{Role in scheduling.} Because $\hat\phi$ summarizes the worst normalized objective (energy via DVFS feasibility and active/idle splits, AoI via transfer/queueing latency, and, {indirectly, makespan, a secondary metric rather than an explicit objective, via critical-path length}), it ranks near-Pareto schedules and breaks ties. {It replaces noisy crowding-distance comparisons by one deterministic scalar.} {The signal is a Chebyshev-type scalar (the worst normalized objective) with resolution {$2^{1-t}$}; it is reproducible across runs but is not claimed to be more informative than a classical scalarization.}

\subsubsection{Quantum Amplitude Amplification (QAA)} \label{sssub:QAA}
{\textbf{Oracle.} Index the $N$ offspring by $p$. The oracle is $O|p\rangle=-|p\rangle$ if schedule $s^{(p)}$ is feasible and $\hat\phi(s^{(p)})\le\tau$, and $O|p\rangle=|p\rangle$ otherwise; $\tau$ is the $\rho$-quantile of the phase estimates. With $|\Psi_0\rangle=N^{-1/2}\sum_p|p\rangle$, marked fraction $a=\sin^2\theta$ and Grover operator $G=(2|\Psi_0\rangle\langle\Psi_0|-I)O$,
\begin{equation}\small
\Pr(\text{marked after } t \text{ iterations})=\sin^{2}\!\big((2t+1)\theta\big),\qquad t=\max\!\big(0,\lceil\tfrac{\pi}{4\theta}-\tfrac12\rceil-1\big),
\end{equation}
so that $(2t+1)\theta<\pi/2$ and unmarked schedules keep non-zero probability. The amplified probabilities $\pi_p=|\langle p|\Psi_t\rangle|^2$ are the sampling weights of the tournament pool in the next generation.} {If $|M|=0$ (e.g., no feasible offspring) or $|M|=N$, no amplification is applied and $\pi_p=1/N$ for all $p$. Otherwise, after $t$ iterations $\pi_p=\sin^2((2t+1)\theta)/|M|$ for $p\in M$ and $\pi_p=\cos^2((2t+1)\theta)/(N-|M|)$ for $p\notin M$, so no state-vector simulation is needed and the weights sum to one.} {The weights are stored with each offspring; individuals that survive into the next population keep their stored weight, and $\pi$ is these stored weights renormalized over the surviving population (uniform at generation 0). QAA therefore affects only mating probabilities and never survival.}

\begin{algorithm}[t]
\scriptsize

\caption{Quantum Amplitude Amplification (QAA)}
\label{alg:QAA}
\SetAlgoNoLine
\SetAlgoNoEnd
\KwIn{offspring $p=1,\dots,N$ with phases $\hat\phi_p$ and feasibility flags, quantile $\rho$}
\KwOut{amplified weights $\pi_p$}
$\tau\leftarrow\rho$-quantile of $\{\hat\phi_p\}$; $M\leftarrow\{p:\ p\text{ feasible},\ \hat\phi_p\le\tau\}$ \tcp*{oracle $O$ marks $M$}
\lIf{{$|M|=0$ \textbf{or} $|M|=N$}}{{\textbf{return} $\pi_p=1/N$ for all $p$}}
$a\leftarrow|M|/N$; $\theta\leftarrow\arcsin\sqrt a$\;
$t\leftarrow\max\big(0,\lceil\pi/(4\theta)-1/2\rceil-1\big)$\;
$|\Psi\rangle\leftarrow|\Psi_0\rangle=N^{-1/2}\sum_p|p\rangle$\;
\For{$i\leftarrow1$ \KwTo $t$}{
  apply $O$ (sign flip on $M$); apply $D=2|\Psi_0\rangle\langle\Psi_0|-I$\;
}
\Return $\pi_p=|\langle p|\Psi\rangle|^2$\;
\end{algorithm}

\noindent\textit{Role in scheduling.} QAA operationalizes \emph{selection pressure}: it boosts the measurement probability of high-quality schedules (low energy with deadlines met, low AoI{, and, as a secondary effect, short makespan}) and attenuates, but never excludes, inferior ones. This {is designed to} concentrate search effort on promising regions of the Pareto set and {to} reduce the number of generations needed {(measured in \cref{tab:ablation})}.

\subsection{Quantum Genetic Operators}
{Parents are chosen by tournament selection; offspring are produced by entanglement-based crossover $Q_c$ (keynote \textcircled{1} of Figure~\ref{fig:operators}) and Grover mutation $Q_m$ (keynote \textcircled{2}); see \cref{alg:qgen}. Both act on amplitude rows supported on compatible nodes, so offspring are valid assignments by construction.} Entanglement-based crossover recombines complementary sub-assignments, while Grover-style mutation targets underexplored task--node pairs (e.g., lightly loaded links or idle cores).

\textbf{Tournament selection.} {A binary tournament ($\kappa=2$) draws contestants from the pool with weights $\pi_p$. The winner has the lower non-domination rank; ties are broken by the smaller niche count of its associated reference point, then at random.}

\textbf{Quantum Crossover ($Q_c$).} {Tasks are grouped into communities $\mathcal C_1,\dots,\mathcal C_R$ (workflow levels or classes of high similarity $S_{xy}$). An ancilla register $c\in\{0,1\}^R$ is entangled with the parents $|p_1\rangle,|p_2\rangle$ within the `Entanglement Operation' block:
\begin{equation}\footnotesize
Q_c(|p_1\rangle\otimes|p_2\rangle)=\sum_{c}\beta_c\bigotimes_{r=1}^{R}|p_{c_r+1}\rangle_{\mathcal C_r}|c_r\rangle,\qquad \beta_c=\prod_r\beta_{c_r},\ |\beta_0|^2+|\beta_1|^2=1,
\end{equation}
which for $R=1$ is the two-parent superposition $\alpha|p_1\rangle|0\rangle+\beta|p_2\rangle|1\rangle$. Measuring $c$ (with $\Pr(c_r=1)=|\beta_1|^2$) selects, per community, the parent whose amplitudes the child inherits; interference with the other parent gives $\alpha^{\mathrm{ch}}_{kj}\propto C_{jk}\big(\alpha^{(c_r+1)}_{kj}+\varepsilon_g e^{i\varphi_k}\alpha^{(2-c_r)}_{kj}\big)$ for $k\in\mathcal C_r$, with $\varepsilon_g=1-g/g_{\max}$ and rows renormalized.} Tasks of a community therefore stay together, retaining co-locations and pipeline affinities that reduce data movement (thus AoI) and idle energy. {The child's support is the intersection of the parents' compatible sets, so it is a valid assignment.}

\textbf{Quantum Mutation ($Q_m$).} {Each task is mutated independently with probability $\mu$ (mutation rate; $\mu=0.05$ in our experiments). For a mutated task $k$ with current schedule $s$, the oracle $O_m$ marks $M_k=\{j\in S_k: s^{k\leftarrow j}\text{ is feasible and } f(s^{k\leftarrow j})<f(s)\}$, where $s^{k\leftarrow j}$ reassigns only $u_k$ to node $v_j$; these are single-task moves that reduce the worst normalized objective (shorter critical path, lower feasible DVFS frequency, shorter transfers). With $|\psi_k\rangle$ uniform on $S_k$ and $\theta_k=\arcsin\sqrt{|M_k|/|S_k|}$, we apply
\begin{equation}
Q_m=\big[(2|\psi_k\rangle\langle\psi_k|-I)\,O_m\big]^{t_k},\qquad t_k=\max\!\big(0,\lceil\pi/(4\theta_k)-1/2\rceil-1\big),
\end{equation}
and measure; if $M_k=\emptyset$, the task is resampled uniformly on $S_k$.} The rate $\mu$ controls how many tasks undergo the targeted move, and the oracle controls which nodes are favored; this is depicted by the `Oracle' and `Diffusion' blocks of keynote \textcircled{2}.

\begin{algorithm}[t]
\scriptsize

\caption{Genetic operators of QUEST}
\label{alg:qgen}
\SetAlgoNoLine
\SetAlgoNoEnd
\textbf{Tournament}$(P,\pi)$: draw $p,p'\sim\pi$; \Return the one with lower rank (tie: smaller niche count, then random)\;
\textbf{Cross}$(p_1,p_2,g)$:\;
\ForEach{community $\mathcal C_r$}{draw $c_r\sim\mathrm{Bern}(|\beta_1|^2)$\;
\ForEach{task $k\in\mathcal C_r$}{$\alpha^{\mathrm{ch}}_k\leftarrow\mathrm{Renorm}\big(C_{\cdot k}\odot(\alpha^{(c_r+1)}_k+\varepsilon_g e^{i\varphi_k}\alpha^{(2-c_r)}_k)\big)$\;}}
\textbf{Mutate}$(\mathrm{child},\mu)$:\;
\ForEach{task $k$ with $u\sim U(0,1)<\mu$}{
compute $M_k$ by single-task re-evaluation\;
\eIf{$M_k=\emptyset$}{resample $j\sim U(S_k)$\;}{apply $t_k$ Grover iterations; measure $j$\;}
$s_k\leftarrow j$\;}
\end{algorithm}

\subsection{Quantum Evolutionary Backbone (QBE)}
The QBE serves as the foundation for \SYS, leveraging quantum computing operators to enhance the performance of evolutionary algorithms. This is exemplified in \cref{alg:qensga}, Quantum-NSGA-III, which integrates classical and quantum processes. Let \( \Phi_t \) represent the quantum state of the population at generation \( t \). The evolution of the population follows:
\begin{equation}
   \Phi_{t+1} = U_{AA} U_{PE} U_{QFT} U_m U_c \Phi_t,
\end{equation}
where the operators \( U_{AA}, U_{PE}, U_{QFT}, U_m, U_c \) correspond to amplitude amplification, phase estimation, quantum Fourier transform, mutation, and crossover, respectively.

\noindent\textit{Scheduling pipeline.} In \SYS, the operator order implements a semantics: $U_{QFT}$ {exposes non-local regularities across the task order}. $U_{PE}$ {provides a deterministic ranking signal for schedule quality}. $U_{AA}$ {applies selection pressure to high-quality schedules}, and $(U_c,U_m)$ provides recombination and targeted exploration. These elements create a diverse and rapidly improving Pareto set. {Survival is not decided by these operators: the next population is selected from $R_t={P}_t\cup Q_t$ by constrained non-dominated sorting and reference-point niching (\cref{alg:qensga}), so $U_{QFT}$, $U_{PE}$ and $U_{AA}$ act only on the offspring and on the sampling weights.}%

After each evolutionary cycle, the quantum state \( |\psi\rangle \) is measured by a set of projection operators \( \{PO_i\} \), with the probability of output \( i \) given by: 
\begin{equation}
    Pr(i) = \langle\psi|PO_i|\psi\rangle.
\end{equation}
This measurement provides us with some classical information regarding the values of fitness and objectives within our population.
\begin{algorithm}[t]
\scriptsize
\caption{Quantum NSGA-III}
\KwIn{pop\_size, max\_gen, n\_vars, m\_qubits, conv\_threshold, window\_size}
\KwOut{pareto\_front}
\SetAlgoNoEnd
\BlankLine
\label{alg:qensga}
\mbox{q\_pop $\leftarrow$ Init\_Q\_Pop(pop\_size, n\_vars, m\_qubits) \tcp*{Initialization}}\label{alg:qensga:line1}
stability\_counter $\leftarrow$ 0\; \label{alg:qensga:line2a}
hypervolume\_history $\leftarrow$ empty list of size window\_size\; \label{alg:qensga:line2b}
{c\_pop, fit\_vals $\leftarrow$ Q\_Measure\_Eval(q\_pop); $\pi\leftarrow$ uniform weights\;} \label{alg:qensga:line2c}
\For{gen $\leftarrow$ 1 \KwTo max\_gen}{ \label{alg:qensga:line3}
    {q\_offspring $\leftarrow \emptyset$\;} \label{alg:qensga:line8}
    
    \While{{$|$q\_offspring$|<$ pop\_size}}{ \label{alg:qensga:line9}
        {p1, p2 $\leftarrow$ Select\_Parents(q\_pop, $\pi$)\;} \label{alg:qensga:line10}
        child $\leftarrow$ Interference\_Based\_Cross(p1, p2, gen, max\_gen)\; \label{alg:qensga:line11}
        child $\leftarrow$ Q\_Grover\_Mut(child, mut\_rate, oracle)\; \label{alg:qensga:line12}
        q\_offspring $\leftarrow$ q\_offspring $\cup$ \{child\}\;\label{alg:qensga:line13}
    } \label{alg:qensga:line14}
    
    {q\_offspring $\leftarrow$ Apply\_QFT(q\_offspring)\;} \label{alg:qensga:line15}
    {c\_off, fit\_off $\leftarrow$ Q\_Measure\_Eval(q\_offspring) \tcp*{decode; TODVFS + evaluation}} \label{alg:qensga:line15b}
    {phases $\leftarrow$ Apply\_QPE(c\_off, fit\_off)\;} \label{alg:qensga:line16}
    {c\_R, fit\_R $\leftarrow$ (c\_pop $\cup$ c\_off), (fit\_vals $\cup$ fit\_off) \tcp*{$R_t={P}_t\cup Q_t$}} \label{alg:qensga:line4}
    {fronts $\leftarrow$ Non\_Dom\_Sort(c\_R, fit\_R)\;} \label{alg:qensga:line5}
    {ref\_pts $\leftarrow$ Gen\_Ref\_Pts()\;} \label{alg:qensga:line6}
    {q\_pop, c\_pop, fit\_vals $\leftarrow$ Select\_Pop(fronts, ref\_pts, pop\_size) \tcp*{elitist survival}} \label{alg:qensga:line7}
    {$\pi\leftarrow$ Apply\_QAA(q\_offspring, phases) \tcp*{weights stored per individual; renormalized over q\_pop}} \label{alg:qensga:line17}
    
    \tcp{Early stopping criteria based on hypervolume stability}
    current\_hv $\leftarrow$ Calculate\_Hypervolume(fronts[0])\; \label{alg:qensga:line17a}
    hypervolume\_history.append(current\_hv)\; \label{alg:qensga:line17b}
    
    \If{length(hypervolume\_history) == window\_size}{ \label{alg:qensga:line17c}
        hv\_change $\leftarrow$ Calculate\_Relative\_Change(hypervolume\_history)\; \label{alg:qensga:line17d}
        \If{hv\_change \textless conv\_threshold}{ \label{alg:qensga:line17e}
            stability\_counter $\leftarrow$ stability\_counter + 1\; \label{alg:qensga:line17f}
            \If{stability\_counter \textgreater= 3}{ \label{alg:qensga:line17g}
                \textbf{break}\; \label{alg:qensga:line17h}
            }
        }
        \Else{ \label{alg:qensga:line17i}
            stability\_counter $\leftarrow$ 0\; \label{alg:qensga:line17j}
        }
        hypervolume\_history.remove\_oldest()\; \label{alg:qensga:line17k}
    }
} \label{alg:qensga:line18}
pareto\_front $\leftarrow$ Extract\_Pareto(c\_pop, fit\_vals)\; \label{alg:qensga:line19}
\Return pareto\_front\; \label{alg:qensga:line20}
\end{algorithm}
\begin{figure}[h]
    \centering
    \includegraphics[width=\linewidth]{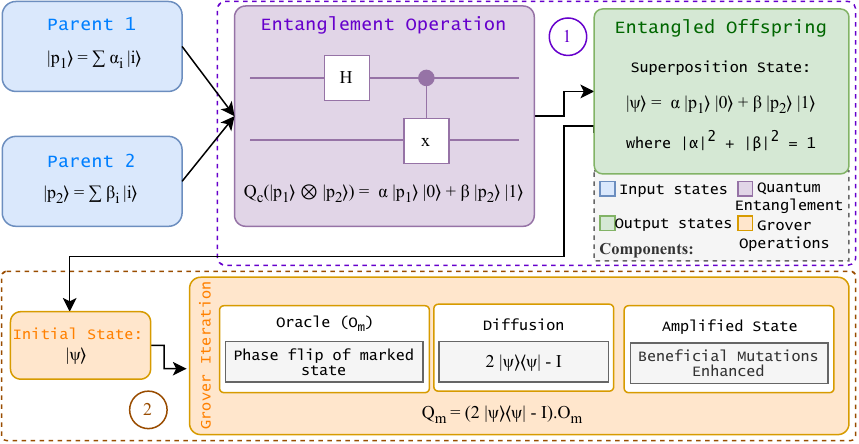}
    \caption{Illustration of quantum-inspired non-dominated sorting genetic algorithm III (QNSGA-III) operators demonstrating the interplay between classical genetic mechanisms and quantum computational principles. \textcolor{black}{The workflow proceeds from the `Entanglement Operation' (Keynote \textcircled{1}), which generates superposed offspring, to the `Grover Operations' (Keynote \textcircled{2}), which utilize Oracle and Diffusion steps to amplify beneficial mutations.}}
    \label{fig:operators}
\end{figure}
Next, we define a mapping function \( f: \mathcal{H} \to S \) between the Hilbert space of quantum states \(\mathcal{H}\) and the space of feasible schedules \(S\). For each quantum state \(|\psi\rangle\), we attain the corresponding schedule \(s\): 
\begin{equation}
    \begin{aligned}
s = f(|\psi\rangle) = \arg\max_{s'} |\langle s'|\psi\rangle|^2.
\end{aligned}
\end{equation}
This mapping ensures the optimal scheduling of task execution across edge-cloud resources.

\subsection{Quantum Information Metrics}
We quantify the information and entanglement generated by the quantum operations through metrics such as entanglement entropy and quantum Fisher information. The entanglement entropy is measured via the von Neumann entropy~\cite{longo2021neumann}:
\begin{equation}
    S(\rho_A) = - \mathrm{Tr}(\rho_A \log \rho_A),
\end{equation}
where \( \rho_A \) is the reduced density matrix of subsystem \( A \). Additionally, the quantum fisher information \( F_Q \) provides a bound on the precision of phase estimation:
\begin{equation}
    F_Q = 4(\langle \psi'(\theta) | \psi'(\theta) \rangle - |\langle \psi'(\theta) | \psi(\theta) \rangle|^2).
\end{equation}

This metric enables a precision scaling of \(\mathcal{O}\bigl(1/\sqrt{N}\bigr)\) with \(N\) parallel runs, thereby surpassing classical limits. {In this classical emulation the metric is reported as a diagnostic only and does not imply a performance advantage over classical operators.}

\begin{table}[b]
\centering

\setlength{\extrarowheight}{0pt}
\setlength{\aboverulesep}{0pt}
\setlength{\belowrulesep}{0pt}
\caption{Ablation study of QUEST components (aggregated over {Alibaba-2000 and 1000-task scientific DAGs, to match Sec.~5.1}). All metrics are normalized to the classical NSGA-III baseline (=1.00) unless otherwise noted. $\downarrow$ means lower is better. $\uparrow$ means higher is better. {All variants share the same objectives, constraint handling, reference-point selection, TODVFS evaluation, early-stopping rule, and evaluation budget; only the variation and selection operators differ.}}
\label{tab:ablation}
\resizebox{\linewidth}{!}{%
\begin{tabular}{lccc} 
\toprule
\rowcolor[rgb]{0.816,0.816,0.816} \begin{tabular}[c]{@{}>{\cellcolor[rgb]{0.816,0.816,0.816}}l@{}}\textbf{Method / }\\\textbf{Variant}\end{tabular} & \begin{tabular}[c]{@{}>{\cellcolor[rgb]{0.816,0.816,0.816}}c@{}}\textbf{Convergence }\\\textbf{(gens to HV $\tau$)$\downarrow$}\end{tabular} & \textbf{Hypervolume @G$\uparrow$} & \textbf{Pareto Diversity$\uparrow$} \\ 
\midrule
NSGA-III (baseline) & \textbf{1.00} & \textbf{1.00} & \textbf{1.00} \\ 
\midrule
QUEST w/o QFT & 0.84 & 1.06 & 1.18 \\
QUEST w/o QPE & 0.78 & 1.07 & 1.22 \\
QUEST w/o QAA & 0.72 & 1.08 & 1.29 \\
QUEST (no DVFS) & 0.52 & 1.13 & 1.47 \\ 
\midrule
\rowcolor[rgb]{0.827,0.945,0.875} \textbf{QUEST (full)} & \textbf{0.45} & \textbf{1.15} & \textbf{1.60} \\
\bottomrule
\end{tabular}
}
\footnotesize
Notes: (i) Convergence is measured as the number of generations to reach a target hypervolume threshold $\tau$, normalized by NSGA-III (lower is better). 
(ii) Hypervolume@G is the final hypervolume at a fixed generation budget $G$ (higher is better). 
(iii) Pareto Diversity is calculated via spread/spacing proxies (higher is better). 
Results represent the mean of 20 independent runs.
\end{table}
\subsection{Algorithm Workflow Explanation}
\label{sec:algoExp}
\cref{alg:qensga} outlines the core workflow of \SYS, integrating the quantum sub-routines of \cref{alg:QFT,alg:QPE,alg:QAA}. The process begins by initializing the quantum population via \texttt{Init\_Q\_Pop} (Line~\ref{alg:qensga:line1}) and generating a superposition of states in which \texttt{m\_qubits} encode potential task-resource mappings. Simultaneously, the early stopping mechanism is instantiated (Lines~\ref{alg:qensga:line2a}-\ref{alg:qensga:line2b}) to track hypervolume convergence.
The evolutionary loop (Lines~\ref{alg:qensga:line3}--\ref{alg:qensga:line18}) iterates until \texttt{max\_gen} or stabilization is reached. {In each generation, offspring are produced first, and \texttt{Q\_Measure\_Eval} (Line~\ref{alg:qensga:line15b}) then collapses the QFT-transformed offspring states into classical solutions for evaluation.} \textcolor{black}{Crucially, this step embeds \cref{alg:TODVFS} as an inner-loop optimization: for every decoded individual, TODVFS actively scales node voltages to the lowest level satisfying $\Delta_k$ before Non-Dominated Sorting. This ensures the Pareto front is constructed from solutions that are already locally optimized for energy efficiency.}

\begin{figure}
    \centering
    \includegraphics[width=\linewidth]{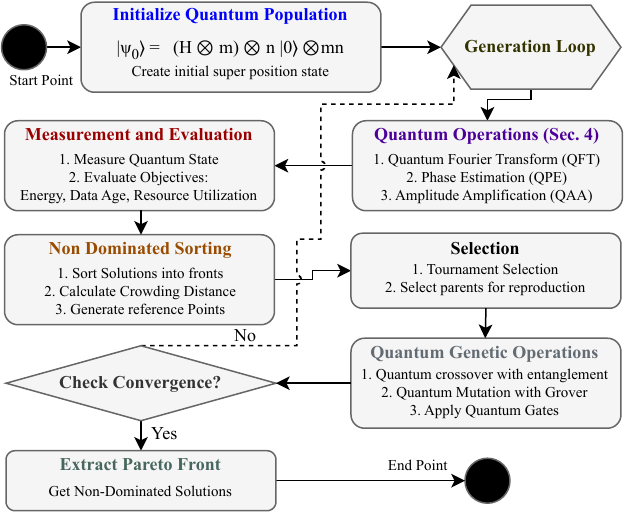}
    \caption{Workflow of the QNSGA-III Algorithm. This diagram outlines the core stages of the QNSGA-III, starting with the initialization of a quantum population in a superposition state. The workflow proceeds through iterative loops comprising quantum operations (QFT, QPE, and QAA), non-dominated sorting for solution ranking, reference-point generation, and a sophisticated convergence detection mechanism for early stopping.}
    \label{fig:flowchart}
\end{figure}
{Offspring are produced (Lines~\ref{alg:qensga:line8}--\ref{alg:qensga:line14}) by a loop that runs until exactly $N=$ pop\_size children exist, using tournament selection on the current population with the weights $\pi$ and two quantum-inspired operators (\cref{alg:qgen}):}
\begin{enumerate}[wide]
    \item \textbf{Interference-Based Crossover (Line~\ref{alg:qensga:line11}):} Combines parental quantum information using trigonometric functions to simulate interference, exploiting both amplitude and phase to explore the solution space effectively.
    \item \textbf{Grover Mutation (Line~\ref{alg:qensga:line12}):} Enhances exploration by amplifying desirable traits based on the oracle function and mutation rate.
\end{enumerate}

\hypertarget{qftline}{Subsequently, the algorithm applies a global optimization sequence to the offspring. The QFT (Line~\ref{alg:qensga:line15}) transitions states to the frequency domain, {exposing non-local regularities across the task order}. QPE (Line~\ref{alg:qensga:line16}) then {provides a deterministic ranking signal}, followed by QAA (Line~\ref{alg:qensga:line17}), which magnifies the probability of promising states {to increase selection pressure toward the Pareto front}.}
{Survival is decided only by elitist environmental selection. Parents and offspring are merged into $R_t={P}_t\cup Q_t$ (Line~\ref{alg:qensga:line4}) and sorted into fronts by constrained non-dominated sorting (Line~\ref{alg:qensga:line5}). Reference points are generated (Line~\ref{alg:qensga:line6}), and the next population is formed by admitting fronts in rank order and applying reference-point niching only within the last admitted front (Line~\ref{alg:qensga:line7}). The best non-domination rank present in $R_t$ is therefore always retained{: if $|F_1(R_t)|\le N$, every member of $F_1(R_t)$, whether parent or offspring, survives, so no parent that is non-dominated in $R_t$ is lost; a parent that is non-dominated within $P_t$ but dominated by an offspring in $R_t$ is replaced by that offspring. If $|F_1(R_t)|>N$, reference-point niching selects $N$ members of $F_1(R_t)$}. QFT, QPE and QAA do not take part in survival: QFT re-encodes the offspring, QPE supplies the phase used by QAA, and QAA only attaches sampling weights to offspring (survivors keep their stored weight and $\pi$ is renormalized over the surviving population), never assigning zero weight to any schedule.}
Finally, an early stopping mechanism (Lines~\ref{alg:qensga:line17a}-\ref{alg:qensga:line17k}) terminates the process if the hypervolume stability count exceeds the threshold. The algorithm concludes by extracting and returning the final set of non-dominated scheduling solutions (Line~\ref{alg:qensga:line20}).

{\textbf{Planning cost.} The QFT is emulated by an FFT of cost $O(m\log m)$ per node profile, i.e., $O(n\,m\log m)$ per {individual and $O(N\,n\,m\log m)$ per generation, with $N$ the population size,} while QPE and QAA are closed-form (Result Discussion, Section~\ref{sec:Performance Evaluation}). The search is therefore bounded by $G_{\max}\,c_{\text{gen}}(n,m)$, and the hypervolume-based early stopping (Lines~\ref{alg:qensga:line17a}--\ref{alg:qensga:line17k}) ends it as soon as the front stabilizes. The search instance is hosted on a node with sufficient capacity, and resource-constrained nodes act as task executors.} 

{\textbf{Coordination overhead.} The population $\Phi_t$, its fitness values and the reference points remain local to the scheduler instance that runs the search and are not broadcast. Per round, nodes report a compact state summary (load, queue length, measured link quality), and the instance disseminates the decoded schedule, i.e., one node index and one P-state index per task. Coordination is therefore incurred once per round and is independent of the number of generations. For the largest configuration ($n=55$ nodes including cloud servers, $m=2000$ tasks, at most 16 P-states), a schedule occupies $\lceil\log_2 55\rceil+4=10$ bits per task, about $2.5$~kB, which takes $\approx0.29$~ms on the slowest link of Table~\ref{table:config} (70~Mbps). The delay $T_{\text{sync}}$ of one report--disseminate exchange is thus bounded by $2\times34.5$~ms (maximum latency in Table~\ref{table:config}) plus the payload times, and it is added to the ready time of every task of the round (Section~\ref{sec:SystemModel}).}

{\textbf{Online operation.} \SYS{} schedules in rounds. Round $r$ takes the $m_r$ tasks pending at its trigger time, keeps running tasks fixed, and uses the estimated finish times of unfinished predecessors in $t_k^{\mathrm{ready}}$; each round is an instance of the problem of Section~\ref{sec:objectivefun}, so the DAG structure may evolve between rounds. Continuous arrivals with rate $\lambda$ are sustainable while $T_{\text{sched}}(m)+T_{\text{sync}}\le m/\lambda$, where $T_{\text{sched}}(m)\le G_{\max}\,c_{\text{gen}}(n,m)$ grows quasi-linearly in $m$. The experiments of Section~\ref{sec:Performance Evaluation} evaluate batch submissions; evaluation under time-varying arrival rates is left for future work.}

\noindent\textit{End-to-end Linkage:} As shown in \cref{fig:flowchart}, \SYS instantiates a \textit{discovery $\Rightarrow$ estimation $\Rightarrow$ reinforcement} loop: QFT exposes {non-local} regularities, QPE converts these into {a deterministic} quality signal, and QAA intensifies search in promising regions, ensuring a balance between diversity and targeted optimization. \color{black} 

\section{Performance Evaluation}
\label{sec:Performance Evaluation}
In this section, we evaluate the \SYS. \SYS is inspired by quantum algorithmic principles, including amplitude amplification (as seen in Grover's algorithm), phase estimation, and the QFT. Still, it does not directly implement these algorithms on a quantum device. Instead, we abstract and adapt their core ideas to design operators that can be efficiently evaluated on classical hardware, as in \cite{bey2024quantum,hussain2022multi,xu2025quantum,10919031,galavani2025qiga,hussain2024cost,10056387}.

\subsection{Experimental Setup}
\label{ssub:Experimental Setup}
\textbf{Infrastructure:} 
We evaluated \SYS{}\footnote{https://github.com/Anonymous0-0paper/\SYS{}} as detailed in \cref{table:config}. Results are averaged over {20 independent runs, each with a different random seed.} For scalability assessment, we configured three deployment scenarios: a small-scale environment with 10 edge nodes and a single cloud server, a medium-scale environment with 30 edge nodes and three cloud servers, and a large-scale environment with 50 edge nodes and five cloud servers. {Scalability conclusions are limited to this tested range of up to 50 edge nodes and five cloud servers.} {Workloads comprise up to 2000 tasks (Alibaba) and up to 1000 tasks (scientific workflows). Per generation cost of the added operators is analyzed in the Result Discussion.} \SYS{} sensitivity analysis is in the supplementary material Section 3.
Due to the high available bandwidth (cf. \cref{table:config}), we applied the Linux traffic control utility ($\mathtt{tc}$) to regulate bandwidth, following the configuration outlined in~\cite{10177411}. Specifically, the bandwidth between edge nodes ranged from 300 Mbps to 920 Mbps, whereas the bandwidth between edge nodes and cloud nodes was limited to 70–140 Mbps \cite{10177411}. {All inter-node transfers are real concurrent flows over these regulated links, so flow contention and TCP/IP overhead are present in the measured completion times and in the reported deadline satisfaction rates.}

\definecolor{Silver}{rgb}{0.752,0.752,0.752}
\begin{table}[htpb]
\centering
\caption{Configuration details for edge and cloud nodes (BW: Bandwidth, ALR: Average Latency between Regions), PP: Processing Power}
\label{table:config}
\resizebox{\linewidth}{!}{%
\begin{tblr}{
  cells = {c},
  row{1} = {Silver,font=\bfseries},
  cell{2}{1} = {r=2}{},
  vlines,
  hline{1-2,5} = {-}{},
  hline{3} = {2-6}{dashed},
  hline{4} = {2-6}{},
}
Parameter & Server Name (CPU) & PP & RAM & Network BW & ALR (ms)\\
Edge nodes & {Sun Fire V20z \\(AMD Opteron 250 (K8))} & {1-Core, \\2.4 GHz} & 2 GiB & 1 Gbps & 6.88 - 25.8\\
 & {HPE Proliant DL360 Gen10+\\~(Intel Xeon Silver 4314)} & {16-Cores, \\2.40 GHz} & 256 GiB & 10 Gbps & 9.63 - 34.4\\
Cloud nodes & {Dell PowerEdge M620 \\(Intel Xeon E5-2630L)} & {6-Cores, \\2.00 GHz} & 32 GiB & 10 Gbps & 25.9 - 34.5
\end{tblr}
}
\end{table}

\textbf{Case study applications:} We evaluated \SYS using four widely recognized scientific applications (Montage \cite{montage2024}, Inspiral \cite{4723958}, CyberShake \cite{4723958}, and Epigenomics \cite{4723958}) as in \cite{hussain2022multi,11278779}. These applications are illustrated in Figure \ref{fig:applications}, they represent diverse computational patterns (cf. \cref{table:workflow_characteristics}) and resource requirements \cite{hussain2022multi,4723958,10384718}. Furthermore, we evaluated \SYS using the real-world Alibaba cluster trace v2018\footnote{https://github.com/alibaba/clusterdata}, as explored in \cite{10323098,10820029,10858411}. We randomly select 1000 and 2000 workflow samples from the entire dataset \cite{10323098} according to a Poisson distribution, enabling us to evaluate the scalability and performance of \SYS under high-load conditions. {The workflow samples are drawn from the trace according to a Poisson distribution and submitted as batches. 
Future work will evaluate the performance of the round-based scheduling formulation described in Section~\ref{sec:algoExp} under continuous task arrivals with time-varying rates.} We ran each application {20 times with different random seeds to account for run-to-run variability}. {Application deadlines are set as $D_j=(1+\sigma)\,L_j$, where $L_j$ is the critical-path length of the application DAG $G_j$ evaluated at the reference capacity $PC^{\mathrm{ref}}$ (the highest-capacity compatible node at maximum frequency) and $\sigma$  is the slack factor. Task deadlines $\Delta_k$ follow from $D_j$ by the path-proportional rule of Section~\ref{sec:SystemModel}. The reported SR is task-level. An application meets its deadline whenever all of its tasks meet theirs.}

\begin{figure}[t]
    \centering
    \includegraphics[width=\linewidth]{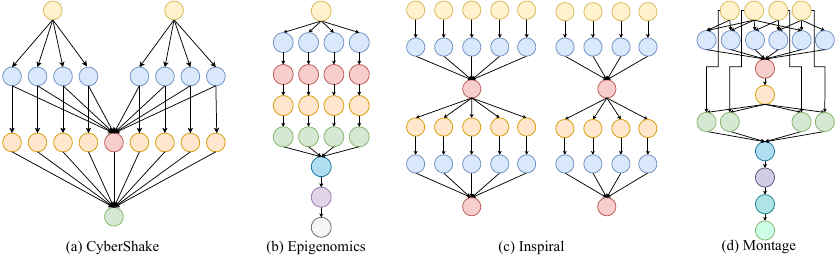}
    \caption{Illustration of representative scientific applications, including (a) CyberShake, (b) Epigenomics, (c) Inspiral, and (d) Montage, each showcasing distinct task dependencies and data processing patterns.}
    \label{fig:applications}
\end{figure}

\textbf{Evaluation metrics:} To evaluate \SYS, we consider {five} types of performance metrics, which are listed below.
\begin{enumerate}[wide]
    \item Average Data Age (ADA): is the average time since the last data update: {$ADA = \frac{1}{m}\sum_{k=1}^{m}\tau\big(u_k,t_k^{\mathrm{fin}}\big)$, the mean raw data age (in seconds) defined in Section~\ref{sec:SystemModel}, evaluated when each task completes}. Lower values indicate fresher data.
    \item Energy consumption: is the sum of the energy consumed by all nodes during execution: $EC_T = \sum_{i=1}^{N} EC(u_k, v_i)$.
    We used PowerAPI to measure energy consumption precisely \cite{bourdon2013powerapi}. 

    \item Makespan: is total workflow execution time from start to finish: $Makespan = T_{end}^{final} - T_{start}^{initial}$. {Makespan is a secondary evaluation metric: it is not an explicit optimization objective in Section~\ref{sec:SystemModel}, but it is reported to verify that energy- and AoI-aware scheduling does not degrade workflow completion time.}

    \item Deadline satisfaction rate ($SR$): is the percentage of completed tasks before their deadline relative to total tasks: \mbox{$SR = \frac{N_{successful\_tasks}}{N_{total\_tasks}} \times 100$}.
    \item {Resource utilization ($\bar U$): $\bar U=\sum_k t_k/\sum_k\Delta_k\in[0,1]$, with $t_k=I_k/PC_i(f_i)$ the execution time of $u_k$; it is the fraction of the deadline windows during which allocated nodes are active (higher is better).}
\end{enumerate}

\begin{table}[b]
\centering
\setlength{\extrarowheight}{0pt}

\setlength{\aboverulesep}{0pt}
\setlength{\belowrulesep}{0pt}
\caption{Structural and computational characteristics of four scientific applications: Montage, Inspiral, Cybershake, and Epigenomics}
\label{table:workflow_characteristics}
\resizebox{\linewidth}{!}{%
\begin{tabular}{cccc} 
\toprule
\rowcolor[rgb]{0.753,0.753,0.753} \textbf{Workflow} & \textbf{Tasks} & \textbf{Structure Characteristics} & \textbf{DAG Levels} \\ 
\toprule
\multirow{3}{*}{Montage} & \multirow{3}{*}{25/50/100/1000} & Pipeline structure & \multirow{3}{*}{8-10} \\
 &  & Image processing &  \\
 &  & I/O intensive &  \\ 
\hdashline
\multirow{3}{*}{Inspiral} & \multirow{3}{*}{20/40/100/1000} & Parallel pipelines & \multirow{3}{*}{4-8} \\
 &  & Signal processing &  \\
 &  & Memory intensive &  \\ 
\hdashline
\multirow{3}{*}{CyberShake} & \multirow{3}{*}{30/50/100/1000} & Hierarchical DAG & \multirow{3}{*}{5-7} \\
 &  & Seismic analysis &  \\
 &  & Compute intensive &  \\ 
\hdashline
\multirow{3}{*}{Epigenomics} & \multirow{3}{*}{24/46/100/997} & Sequential chains & \multirow{3}{*}{8-11} \\
 &  & DNA sequence analysis &  \\
 &  & Memory/CPU balanced &  \\
\bottomrule
\end{tabular}
}
\end{table}
\textbf{Related Work Comparison:} \SYS has been compared with {six state-of-the-art baselines}\footnote{For baselines with official code, we used the authors’ implementation with their recommended parameter settings. When no codebase was provided, we re-implemented the algorithms described to ensure correctness and fairness. All algorithms were executed under identical configurations, allowing us to measure power consumption and network effects.} {and with QUEST\_NDVFS, an ablated variant of \SYS with TODVFS disabled,}
to cover {comprehensive} state-of-the-art approaches across diverse optimization paradigms: MQGA \cite{hussain2022multi}, Greedy \cite{10304273}, MOPSO \cite{sun2020multiobjective}, NSGA-III \cite{9730016}, Fuzzy \cite{10411893}, ID3CO \cite{peng2023aoi}.
\begin{enumerate}[wide]
    \item[I)] QUEST\_{NDVFS} is a variant of \SYS without the DVFS {(an ablation, not an external baseline)}. 
    \item[II)] MQGA~\cite{hussain2022multi} uses a modified quantum genetic algorithm for scheduling scientific applications in hybrid cloud environments to minimize makespan and energy consumption under hard and soft deadline constraints.
    \item[III)] Greedy~\cite{10304273} utilizes a greedy policy approach to minimize energy consumption while maintaining peak AoI below a threshold using adaptive packet transmission speeds. 
    \item[IV)] MOPSO~\cite{sun2020multiobjective} employed a multi-objective task scheduling algorithm to optimize makespan and energy consumption while processing hyperspectral image data.
    \color{black}\item[V)] NSGA-III~\cite{9730016} is a multi-objective optimization approach for computation offloading and resource allocation in IIoT systems, employing end-edge-cloud collaboration to reduce energy and execution time while improving resource utilization and load balancing.
    \item[VI)] Fuzzy~\cite{10411893} utilizes a weight-enhanced metaheuristic combined with fuzzy logic for task scheduling and load balancing in the fog-cloud continuum, optimizing energy consumption, latency, and resource utilization via task clustering.
    \item[VII)] ID3CO~\cite{peng2023aoi} is a deep reinforcement learning method for partial computation offloading in IIoT. It models task dependencies as a DAG and optimizes offloading across devices, edge, and cloud to minimize latency, energy, and AoI.
    \color{black}
\end{enumerate}

{\textbf{Fairness protocol:} Two types of comparison are reported. (i) The controlled comparison (Table~3, Fig.~1) contrasts QUEST with classical NSGA-III under the same objectives, constraints, reference-point selection, TODVFS evaluation, early-stopping rule, and evaluation budget; only the variation and selection operators differ. (ii) The end-to-end comparison with the six external schedulers uses identical infrastructure, workloads, and energy measurement, although these schedulers were designed for different formulations and objectives. This comparison assesses their relative performance with respect to the considered objectives, while the contribution of the search mechanism is assessed through the controlled comparison. The conclusions are specific to the evaluated classical NSGA-III configuration, and comparisons with tuned or structure-aware variants (e.g., DAG-aware crossover, adaptive operator rates) would further characterize the relative performance of the proposed operators.}

\subsection{Experiment Results}\label{sec:Experiment results}

\subsubsection{Data Age}\label{sec5.2.1}

\begin{figure*}[!t]
    \centering

    \begin{subfigure}[t]{0.5\linewidth}
        \centering
        \includegraphics[width=\linewidth]{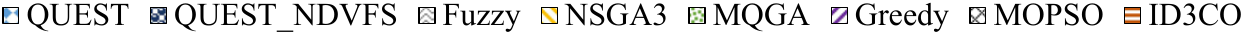}
    \end{subfigure}

    \vspace{0.3cm}

    \begin{subfigure}[t]{0.6\linewidth}
        \centering
        \includegraphics[width=\linewidth]{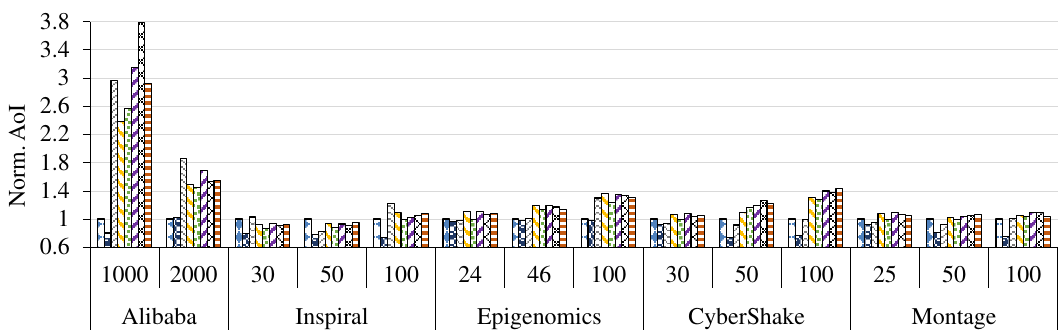}
        \vspace{-0.6cm}
        \caption{Small-scale infrastructure with 10 nodes}
        \label{fig:Data-small}
    \end{subfigure}

    \vspace{0.3cm}

    \begin{subfigure}[t]{0.6\linewidth}
        \centering
        \includegraphics[width=\linewidth]{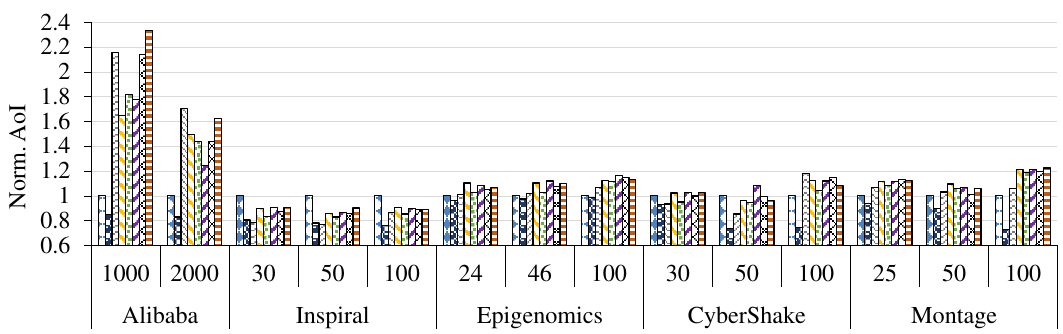}
        \vspace{-0.6cm}
        \caption{Medium-scale infrastructure with 30 nodes}
        \label{fig:Data-medium}
    \end{subfigure}

    \vspace{0.3cm}

    \begin{subfigure}[t]{0.6\linewidth}
        \centering
        \includegraphics[width=\linewidth]{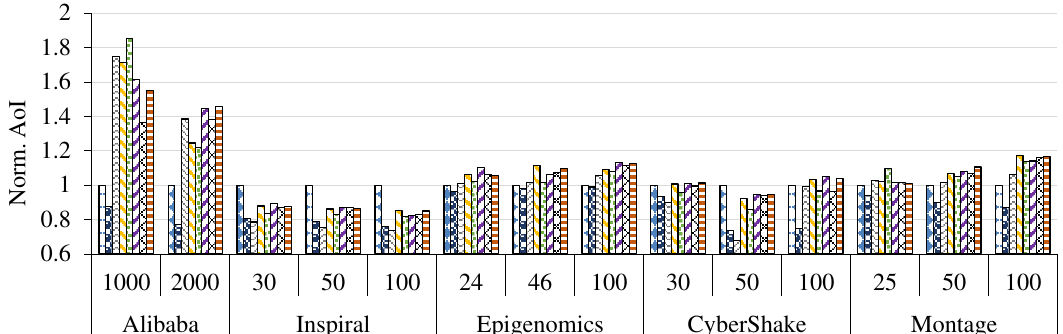}
        \vspace{-0.6cm}
        \caption{Large-scale infrastructure with 50 nodes}
        \label{fig:Data-large}
    \end{subfigure}

    \caption{AoI across different algorithms under increasing infrastructure scales.}
    \label{fig:Data-comparison}
\end{figure*}

\begin{figure}[!t]
    \centering

    \begin{subfigure}[t]{\columnwidth}
        \centering
        \includegraphics[width=\linewidth]{legends.pdf}
    \end{subfigure}

    \begin{subfigure}[t]{0.48\columnwidth}
        \centering
        \includegraphics[width=\linewidth]{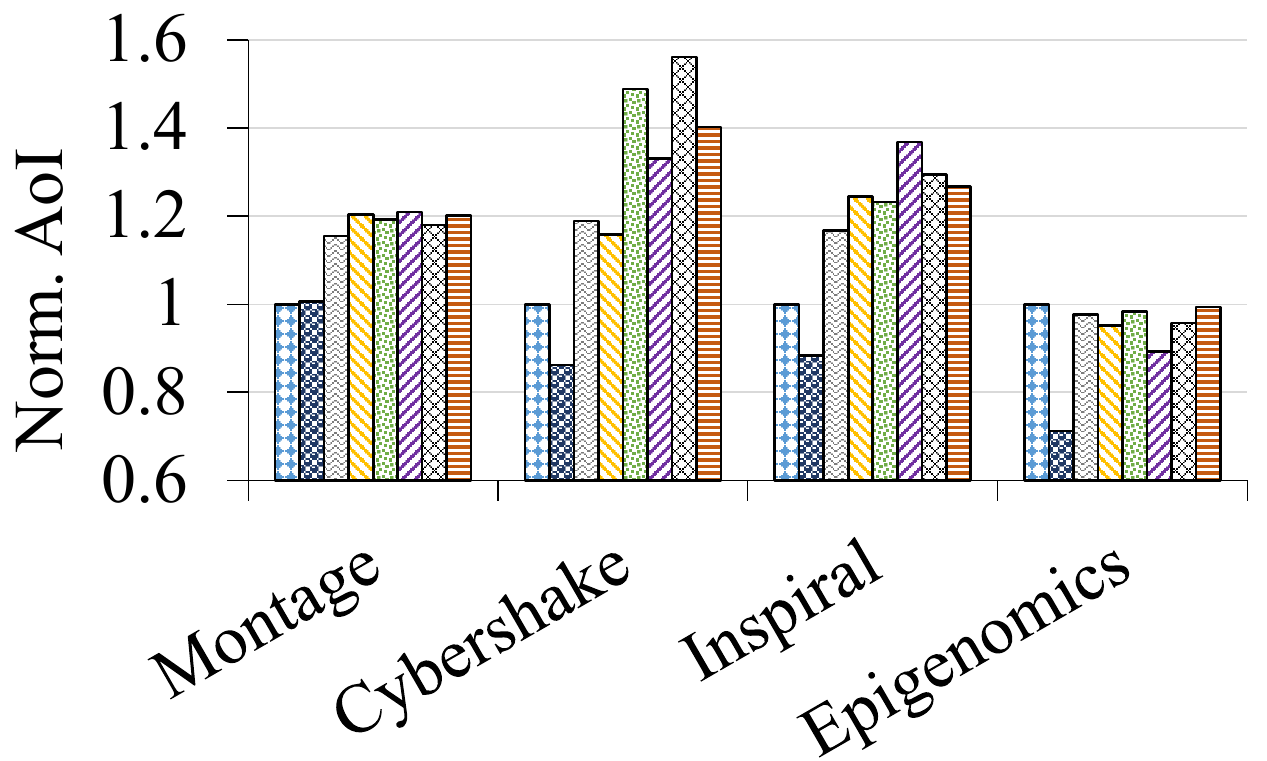}
        \vspace{-0.6cm}
        \caption{Execution on small scale}
        \label{fig:data-cyber-large}
    \end{subfigure}
    \hfill
    \begin{subfigure}[t]{0.48\columnwidth}
        \centering
        \includegraphics[width=\linewidth]{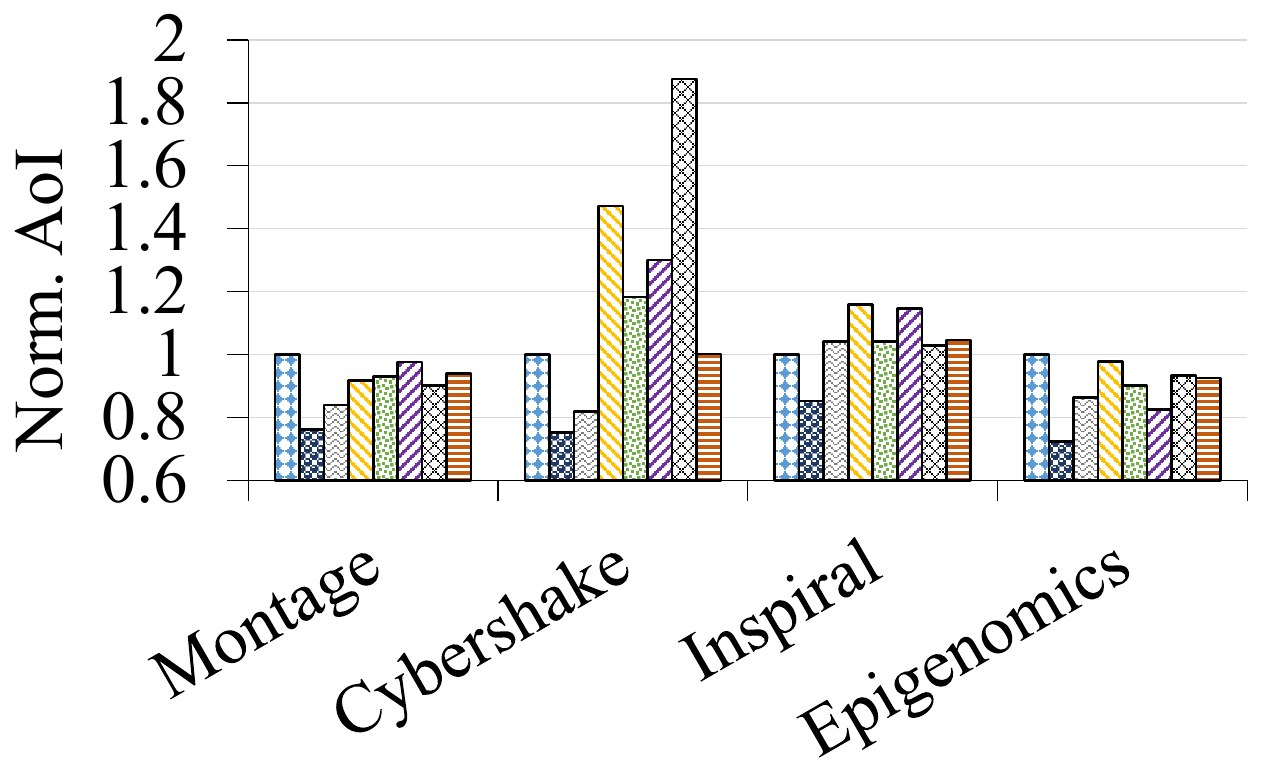}
        \vspace{-0.6cm}
        \caption{Execution on Med. scale}
        \label{fig:data-epi-large}
    \end{subfigure}

    \vspace{0.3cm}

    \makebox[\columnwidth][c]{%
    \begin{subfigure}[t]{0.48\columnwidth}
        \centering
        \includegraphics[width=\linewidth]{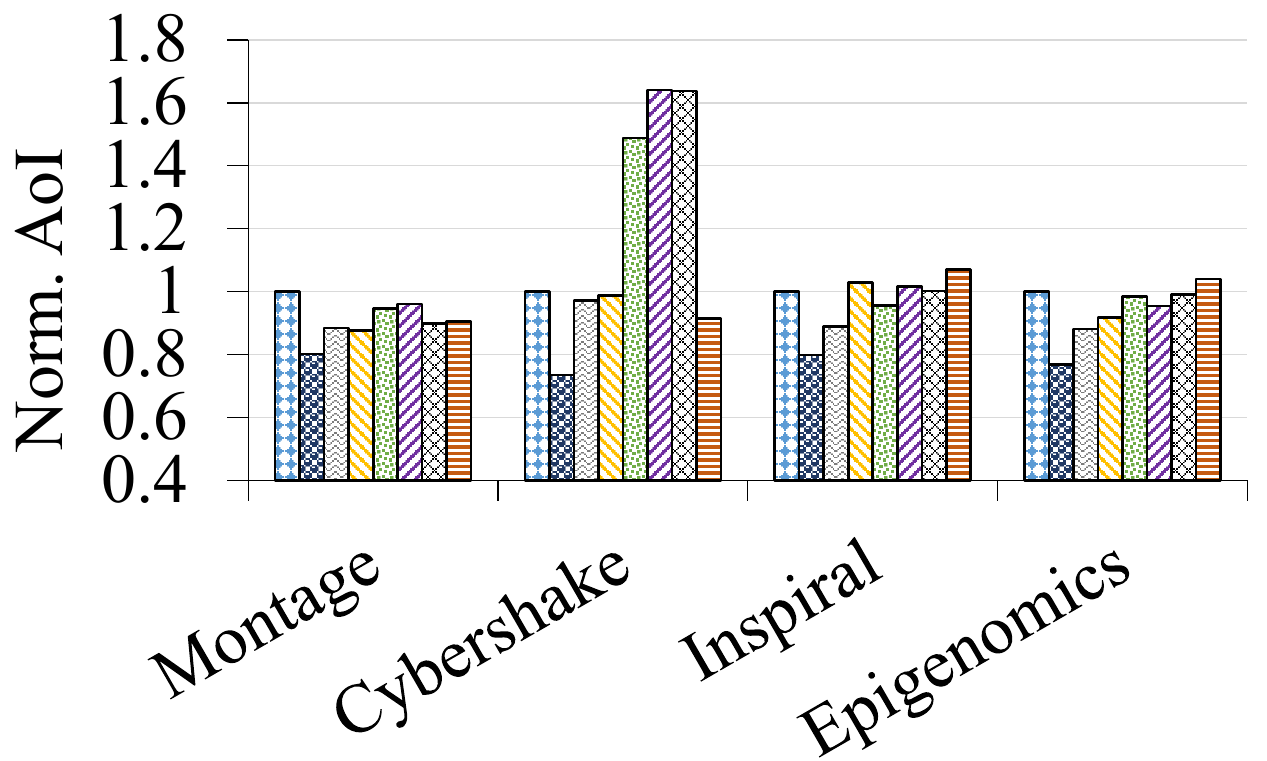}
        \vspace{-0.6cm}
        \caption{Execution on large scale}
        \label{fig:data-epi-large2}
    \end{subfigure}}

    \caption{AoI of large-scale application across multiple algorithms. The number of tasks for montage, inspiral, and cybershake is 1000, and for epigenomics is 997.}
    \label{fig:data-comparison-large}
\end{figure}
From an AoI perspective, Figures~\ref{fig:Data-comparison} and \ref{fig:data-comparison-large} show that \SYS outperforms other SOTA scheduling algorithms in scientific applications. Across the Alibaba workload in all modes, \SYS and \SYS{}\_{NDVFS} methods achieve about \texttimes 1.8 to \texttimes 3.7 lower AoI compared to the other six algorithms, thereby demonstrating \SYS’s effectiveness in managing substantial workloads on 10, 30, and 50 resources.

Figure~\ref{fig:Data-comparison} presents a comprehensive breakdown of normalized AoI for five distinct workflows: Alibaba (1000/2000 tasks), Inspiral (30/50/100 tasks), Epigenomics (24/46/100 tasks), CyberShake (30/50/100 tasks), and Montage (25/50/100 tasks) at three different infrastructure scales. In every subplot, QUEST with DVFS (first bar) achieves the lowest AoI, indicating the freshest end‑to‑end data delivery. For example, in the small‑scale Inspiral experiment, QUEST cuts AoI by nearly 50\% compared to MOPSO, and by over 60\% in the 100‑task run, even its non‑DVFS cousin (QUEST\_NDVFS) outperforms all classical baselines, underscoring the power of our quantum‑inspired search. As we move to larger scales, the absolute AoI of all algorithms grows. Yet, QUEST’s curve remains the flattest. Its AoI increase is less than half that of the nearest competitor, {indicating stable behavior under heavier loads within the tested range.}

To understand the performance gap, we analyze the structural limitations of the baselines in the context of AoI minimization. The Greedy approach relies on localized decisions, selecting the node with the lowest immediate energy or latency cost. While computationally cheap, this strategy fails to account for downstream queuing effects and future contention in the continuum DAG. Consequently, Greedy often saturates low-latency links early in the schedule, causing subsequent dependent tasks to suffer massive AoI penalties due to network congestion, a phenomenon \SYS {is designed to mitigate: QFT couples task--node choices across the whole topological order, which local operators do not do in a single step.} 
Conversely, ID3CO, a DRL-based method, struggles with the `curse of dimensionality' inherent in the edge-cloud continuum. The heterogeneity of 50 distinct edge nodes and variable network bandwidths creates a vast state space, slowing and destabilizing policy convergence. ID3CO tends to settle into a local optimum, prioritizing easily learned short-term rewards over the complex, long-horizon planning required to minimize end-to-end AoI. In contrast, \SYS{}’s QAA operator {increases the sampling probability of high-quality schedules while keeping non-zero probability on the others, which helps the search avoid local traps in this domain.}

Figure~\ref{fig:data-comparison-large} aggregates the large-scale scientific workflows (1,000 tasks) results across all four scientific pipelines, further reinforcing QUEST’s advantage: in every workflow, from CPU-heavy CyberShake to I/O‑intensive Montage, \SYS yields the lowest normalized AoI. This uniform outperformance is particularly striking, given the heterogeneity of task graphs (deep task chains in Epigenomics and wide pipelines in Inspiral) and the varied resource and communication patterns of a geodistributed testbed.

These results stem from {the joint effect of} three tightly integrated innovations. First, \SYS core encodes each task-to-node mapping in a superposed “population” of candidate schedules. It uses interference‑based crossover plus Grover‑style amplitude amplification to 1) explore a far richer set of Pareto‑optimal solutions in fewer generations, and 2) concentrate search effort on the most promising regions of the objective space. In prior small‑benchmark studies, this yielded up to a \texttimes3.5 improvement in diversity and a \texttimes2.3 speedup in convergence over classical NSGA‑III, directly translating into fresher schedules.
Second, our TODVFS mechanism tailors each node’s operating frequency to the exact required frequency to meet a task’s deadline.  Third, by distributing the scheduler across devices, each with independently throttled bandwidth and latency characteristics, we eliminate central queue bottlenecks and dynamically balance the load. Every scheduling decision is made locally yet informed by {per-round coordination of bounded size (Section~\ref{sec:algoExp})}, so tasks incur minimal queuing and transfer delays.

These elements allow QUEST not only to dominate all {six} state-of-the-art baselines across most of the fifteen sub-experiments, but also to maintain its margin as problem size and heterogeneity increase. This combination of quantum-inspired heuristics, energy awareness, and decentralized execution makes QUEST uniquely suited to edge-cloud workflows where both energy efficiency and information freshness are non-negotiable.

\begin{figure*}[!t]
    \centering

    \begin{subfigure}[t]{0.6\linewidth}
        \centering
        \includegraphics[width=\linewidth]{legends.pdf}
    \end{subfigure}

    \vspace{0.3cm}

    \begin{subfigure}[t]{0.6\linewidth}
        \centering
        \includegraphics[width=\linewidth]{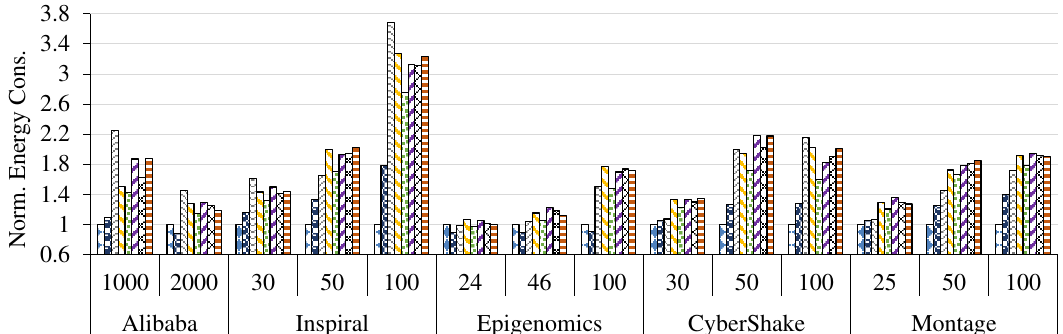}
        \vspace{-0.5cm}
        \caption{Small-scale infrastructure with 10 nodes}
        \label{fig:energy-small}
    \end{subfigure}

    \vspace{0.3cm}

    \begin{subfigure}[t]{0.6\linewidth}
        \centering
        \includegraphics[width=\linewidth]{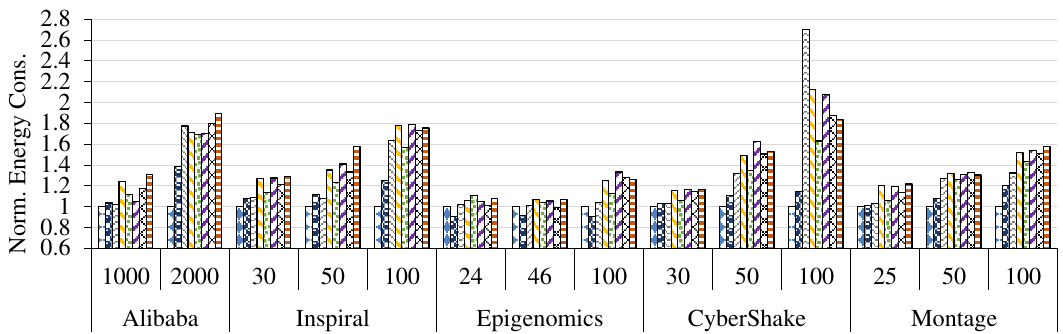}
        \vspace{-0.5cm}
        \caption{Medium-scale infrastructure with 30 nodes}
        \label{fig:energy-medium}
    \end{subfigure}

    \vspace{0.3cm}

    \begin{subfigure}[t]{0.6\linewidth}
        \centering
        \includegraphics[width=\linewidth]{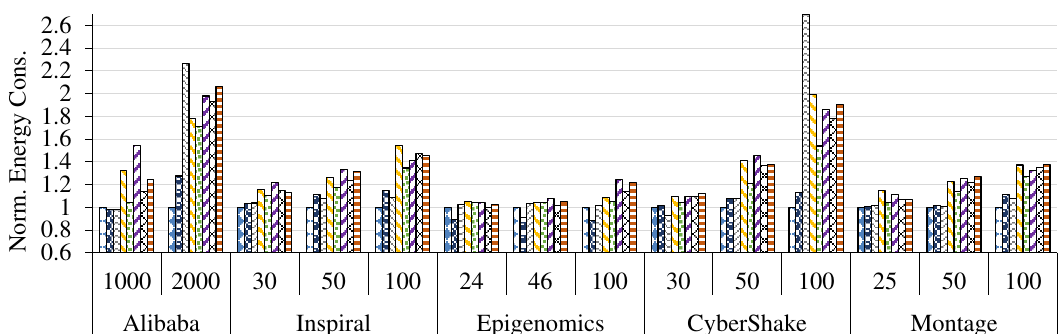}
        \vspace{-0.5cm}
        \caption{Large-scale infrastructure with 50 nodes}
        \label{fig:energy-large}
    \end{subfigure}

    \caption{Energy consumption across various applications and algorithms with varying infrastructure scales.}
    \label{fig:energy-comparison}
\end{figure*}
\subsubsection{Energy Consumption}

Figure~\ref{fig:energy-comparison} illustrates normalized energy consumption for each of the five application workloads under small, medium, and large‐scale infrastructure configurations. In almost every subfigure, \SYS{} (with DVFS) consistently achieves the lowest energy footprint, with its non‐DVFS variant ({\SYS{}\_NDVFS}) a close second. All other baselines incur significantly higher energy costs, often trailing QUEST by 20–40\%. For example, in the large‐scale CyberShake experiment, \SYS reduces energy consumption to approximately \texttimes0.7 the level of its nearest competitor, while the classical heuristics cluster between \texttimes1.1 and \texttimes1.6. The gap is even more pronounced in Montage, where QUEST’s fine‑grained frequency scaling slashes dynamic and idle power, yielding 30\%–40\% savings compared to the best non‑\SYS{} method. {The reported energy is measured with PowerAPI and therefore reflects the discrete operating points (P-states) applied by the hardware.}
Figure~\ref{fig:energy-comparison-large} aggregates these large‐scale results across all scientific workflows and further highlights \SYS’s robustness. \SYS{} maintains normalized energy values well below unity, while {\SYS{}\_NDVFS} hovers around \texttimes0.9, underscoring the additional benefit conferred by our TODVFS component. The classical baselines, by contrast, exhibit both higher average consumption and much greater variance, reflecting their susceptibility to local minima and overprovisioning of resources. In contrast, \SYS’s quantum-inspired genetic operators, superposition-based crossover, amplitude-amplification mutation, and phase–estimation–guided selection, enable far more efficient exploration of the Pareto front. By employing these quantum‑inspired mechanisms, we achieve a \texttimes2–3 reduction in the number of evaluations needed to converge {relative to classical NSGA-III (Table~3)}, thus avoiding wasted cycles on suboptimal schedules.

The key to QUEST’s superior performance lies in the synergy between its quantum‐inspired NSGA‑III backbone and Task‐Oriented DVFS. The former rapidly identifies diverse, high-quality trade-off solutions that balance energy, data freshness, and resource utilization. The latter then refines each candidate by right-sizing CPU frequencies to meet task deadlines with the minimal voltage and clock rate necessary. This combination ensures that every node runs only as fast as needed, thereby reducing both dynamic power (proportional to $SV^2f${, i.e., approximately $\propto f^{3}$ because $SV$ scales approximately linearly with $f$}) and idle overhead, while preserving the low AoI demonstrated in Section \ref{sec5.2.1}. Unlike monolithic greedy or purely heuristic methods, QUEST dynamically adapts to node heterogeneity and network latencies. As a result, across all workloads and scales tested, \SYS{} delivers markedly lower energy consumption, tighter performance variance, and fresher data than {the evaluated baselines}.
\begin{figure}[!t]
    \centering

    \begin{subfigure}[t]{\columnwidth}
        \centering
        \includegraphics[width=\linewidth]{legends.pdf}
    \end{subfigure}

    \begin{subfigure}[t]{0.48\columnwidth}
        \centering
        \includegraphics[width=\linewidth]{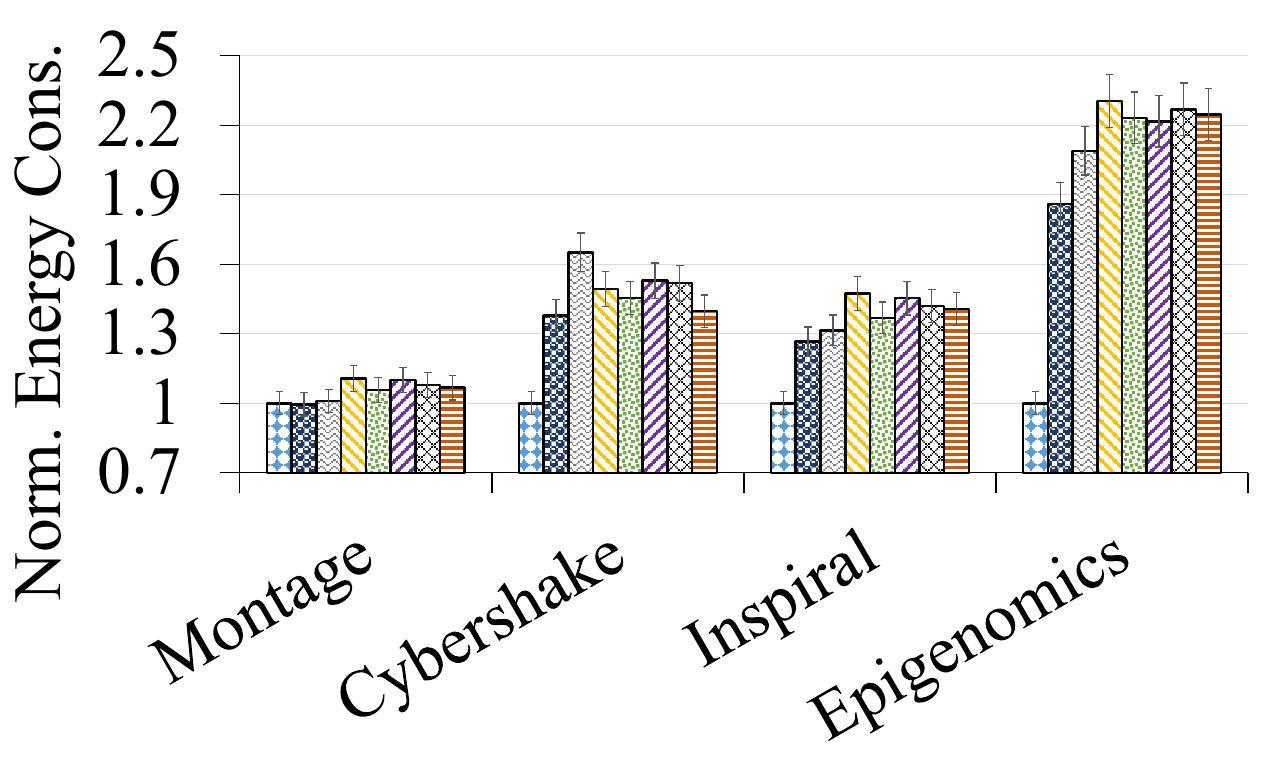}
        \vspace{-0.6cm}
        \caption{Execution on small scale}
        \label{fig:ec-cyber-large}
    \end{subfigure}
    \hfill
    \begin{subfigure}[t]{0.48\columnwidth}
        \centering
        \includegraphics[width=\linewidth]{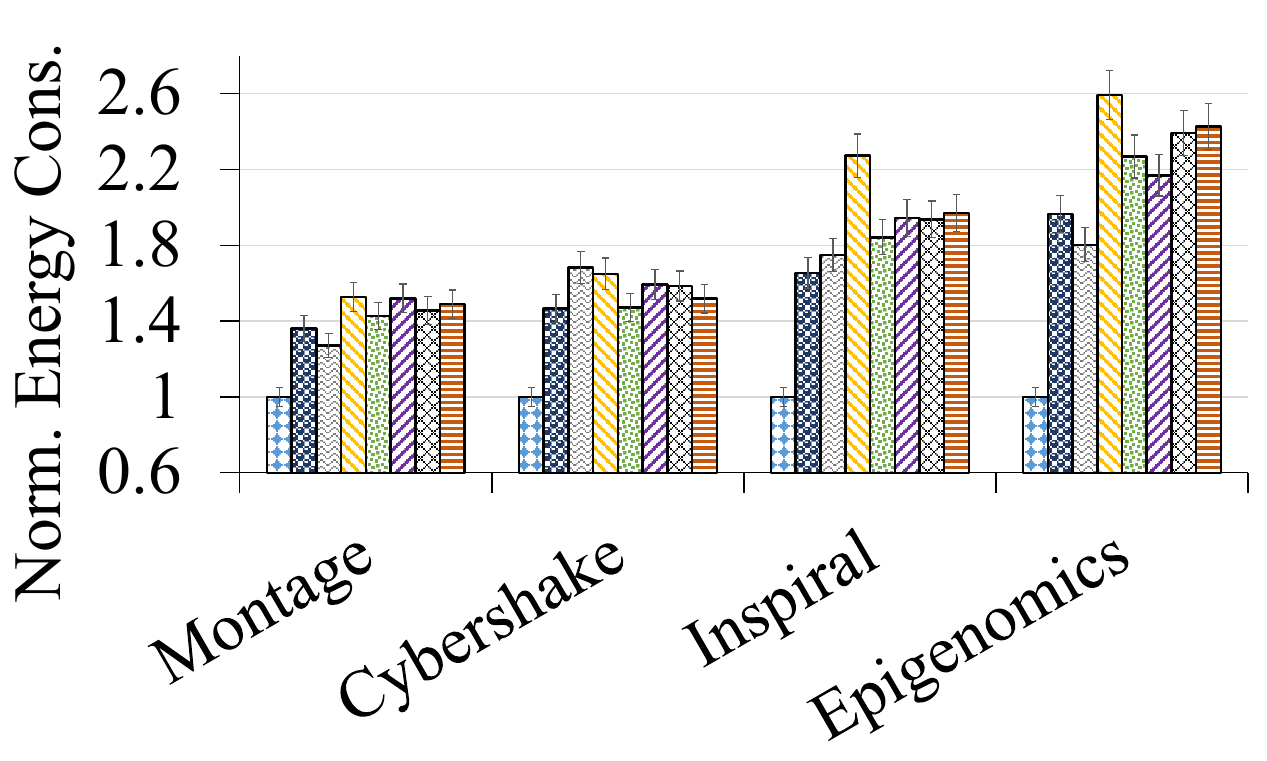}
        \vspace{-0.6cm}
        \caption{Execution on Med. scale}
        \label{fig:ec-epi-large}
    \end{subfigure}

    \vspace{0.3cm}

    \begin{subfigure}[t]{0.48\columnwidth}
        \centering
        \includegraphics[width=\linewidth]{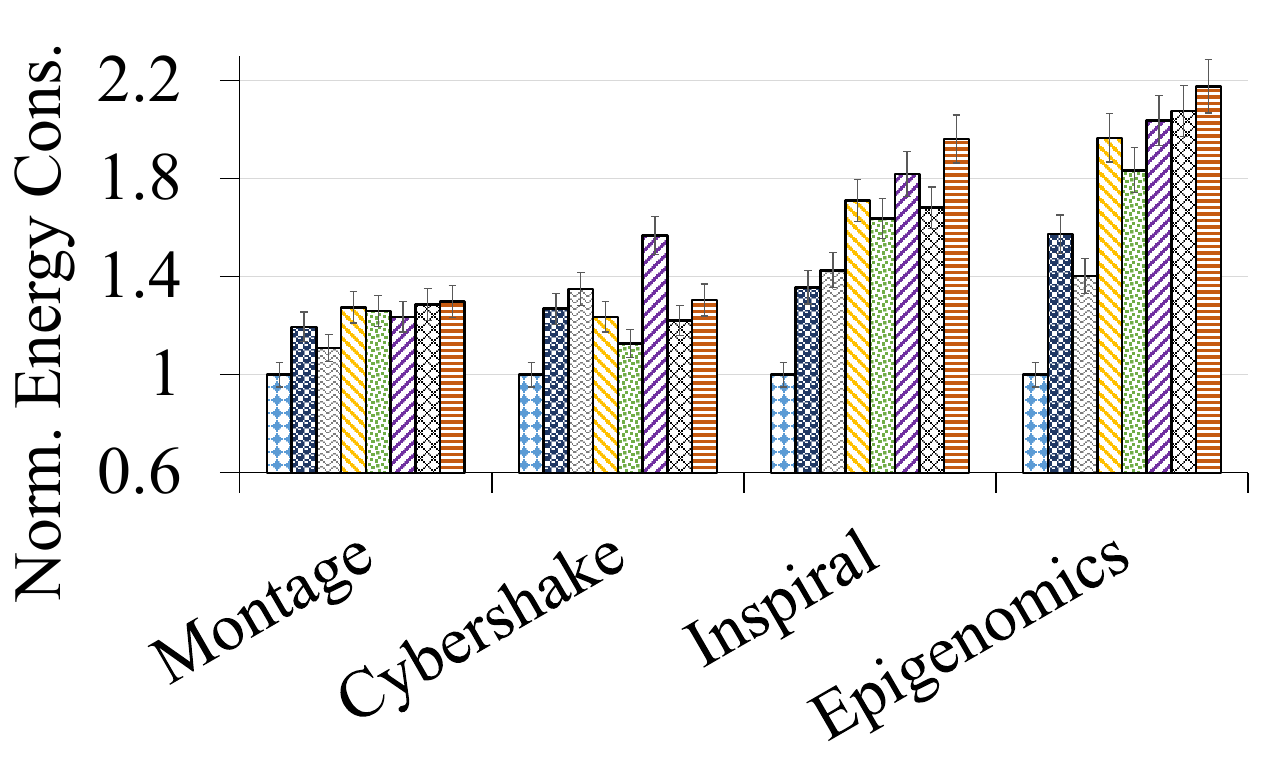}
        \vspace{-0.6cm}
        \caption{Execution on large scale}
        \label{fig:ec-epi-large2}
    \end{subfigure}

    \caption{Energy consumption of large-scale application across multiple algorithms. The number of tasks for montage, inspiral, and cybershake is 1000, and for epigenomics is 997.}
    \label{fig:energy-comparison-large}
\end{figure}
\subsubsection{Makespan}
\label{sec:makespan}
{Makespan is a secondary metric (it is not an explicit optimization objective; see Section~\ref{sec:SystemModel}) and is reported to verify that energy- and AoI-aware scheduling does not degrade completion time.}
Figure \ref{fig:ms-comparison} indicates the makespan evaluation of \SYS against the other SOTA research methods. Figures (\ref{fig:ms-small})- (\ref{fig:ms-large}) show that \SYS outperforms these alternative methods, particularly for larger problem sizes, {with its advantage remaining stable from 10 to 50 nodes.} 
Across all fifteen subplots in Figure~\ref{fig:ms-comparison}, our method variants consistently deliver the lowest normalized makespan,  whereas every competing algorithm shows a noticeable upward drift, often 20–50\% higher, especially as workload size or resource count increases. This pattern holds for both the per‑workload, per‑scale views in Figure~\ref{fig:ms-comparison} and the aggregated “large scale workload” plots in Figure~\ref{fig:ms-comparison-large}. The key factors enabling QUEST’s superior makespan performance are its quantum-inspired search operators, which find better assignments, and its focused convergence control, which avoids wasting generations on suboptimal schedules.
\begin{figure*}[!t]
    \centering

    \begin{subfigure}[t]{0.6\linewidth}
        \centering
        \includegraphics[width=\linewidth]{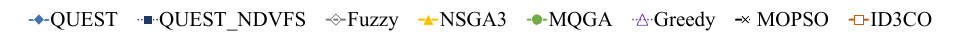}
    \end{subfigure}

    \vspace{0.3cm}

    \begin{subfigure}[t]{0.6\linewidth}
        \centering
        \includegraphics[width=\linewidth]{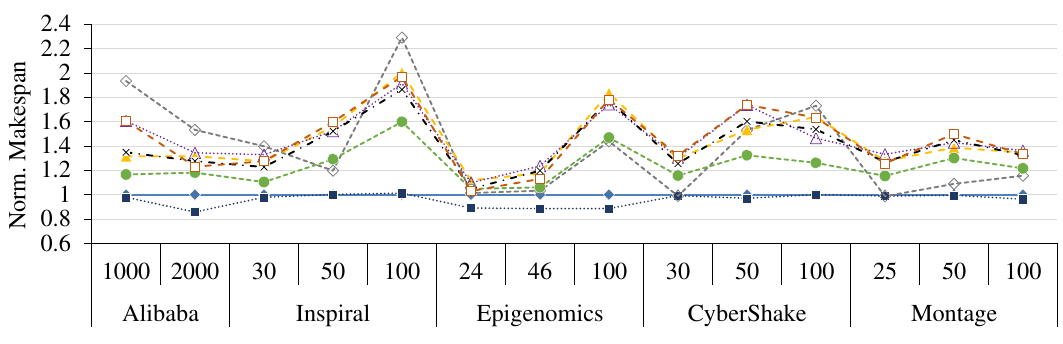}
        \vspace{-0.6cm}
        \caption{Small-scale infrastructure with 10 nodes}
        \label{fig:ms-small}
    \end{subfigure}

    \vspace{0.3cm}

    \begin{subfigure}[t]{0.6\linewidth}
        \centering
        \includegraphics[width=\linewidth]{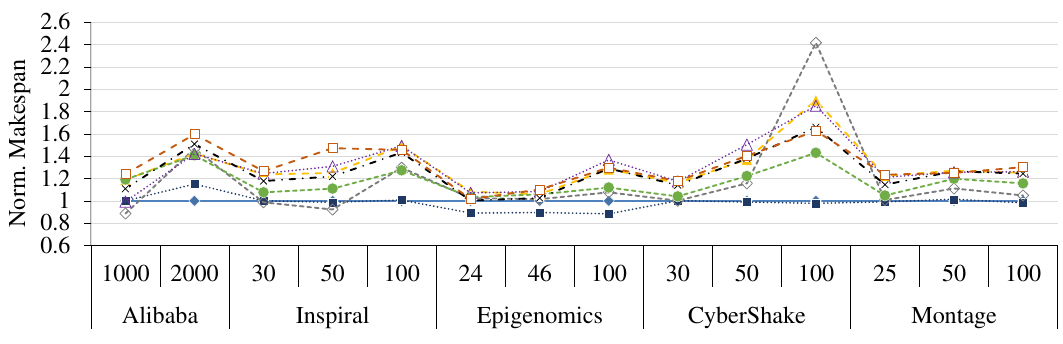}
        \vspace{-0.6cm}
        \caption{Medium-scale infrastructure with 30 nodes}
        \label{fig:ms-medium}
    \end{subfigure}

    \vspace{0.3cm}

    \begin{subfigure}[t]{0.6\linewidth}
        \centering
        \includegraphics[width=\linewidth]{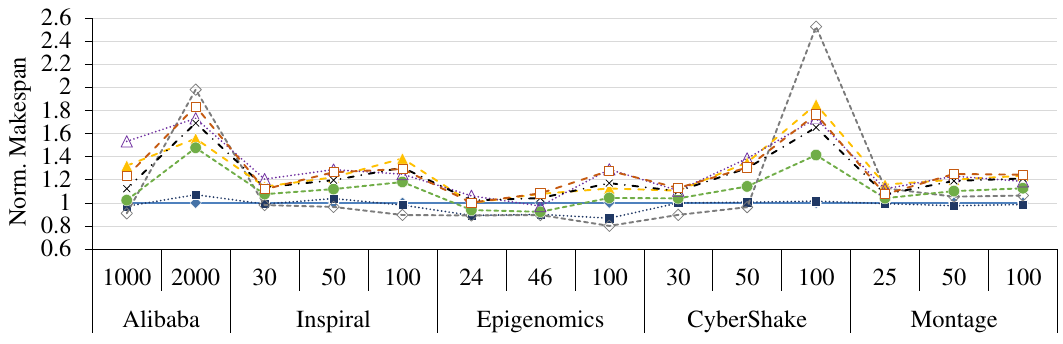}
        \vspace{-0.6cm}
        \caption{Large-scale infrastructure with 50 nodes}
        \label{fig:ms-large}
    \end{subfigure}

    \caption{Makespan across different algorithms under increasing resource scales.}
    \label{fig:ms-comparison}
\end{figure*}

In the Alibaba trace (Figures~\ref{fig:ms-small}-\ref{fig:ms-large}), QUEST maintains a makespan that is essentially equal to the {best-found makespan} (normalized to 1.0) for both 1000- and 2000-task workloads across 10, 30, and 50 nodes. All other methods climb: Fuzzy and NSGA-III hit \texttimes1.3–\texttimes1.5 the {best-found value}, MQGA and Greedy around \texttimes1.4–\texttimes1.6, and MOPSO/ID3CO even worse under heavy load. QUEST’s quantum crossover and Grover‑style mutation explore long‑range task‑to‑node mappings that classical heuristics miss, yielding {makespans close to the best-found values as demands scale}.

The CyberShake, Epigenomics, Inspiral, and Montage workflows show the same story: at small scale (10 devices), baselines range from \texttimes1.2 to nearly \texttimes2.0, depending on workflow complexity. As we move to medium (30 nodes) and large (50 nodes) deployments, the gap widens: Fuzzy and NSGA-III often exceed \texttimes1.5, and MQGA, Greedy, MOPSO, and ID3CO all climb above \texttimes1.2–\texttimes1.4. In workflows with deep task graphs (e.g., CyberShake) or heavy I/O patterns (Montage), classical algorithms struggle to expose parallelism and minimize idle time, whereas QUEST’s amplitude‑amplification‑inspired selection hones in on schedules that fully utilize available nodes.

Choosing QUEST\_{NDVFS} (no DVFS) over \SYS with the TODVFS variant yields a slight makespan improvement (typically 1–3\%) because running at peak frequency eliminates any slowdown from voltage scaling. Nonetheless, the TODVFS-enabled \SYS {operates close to the best-found makespan}, sacrificing only a small percentage in exchange for up to 20\% energy savings. This demonstrates that our DVFS heuristic successfully balances the competing goals of low latency and low power.

In summary, across all application domains and resource scales, QUEST achieves {a time/energy trade-off close to the best-found Pareto front. None of the other algorithms (Fuzzy, NSGA-III, MQGA, Greedy, MOPSO, or ID3CO) matches \SYS{}’s makespan across the tested workloads and scales.}

\begin{figure}[!t]
    \centering

    \begin{subfigure}[t]{\columnwidth}
        \centering
        \includegraphics[width=\linewidth]{legends.pdf}
    \end{subfigure}

    \begin{subfigure}[t]{0.48\columnwidth}
        \centering
        \includegraphics[width=\linewidth]{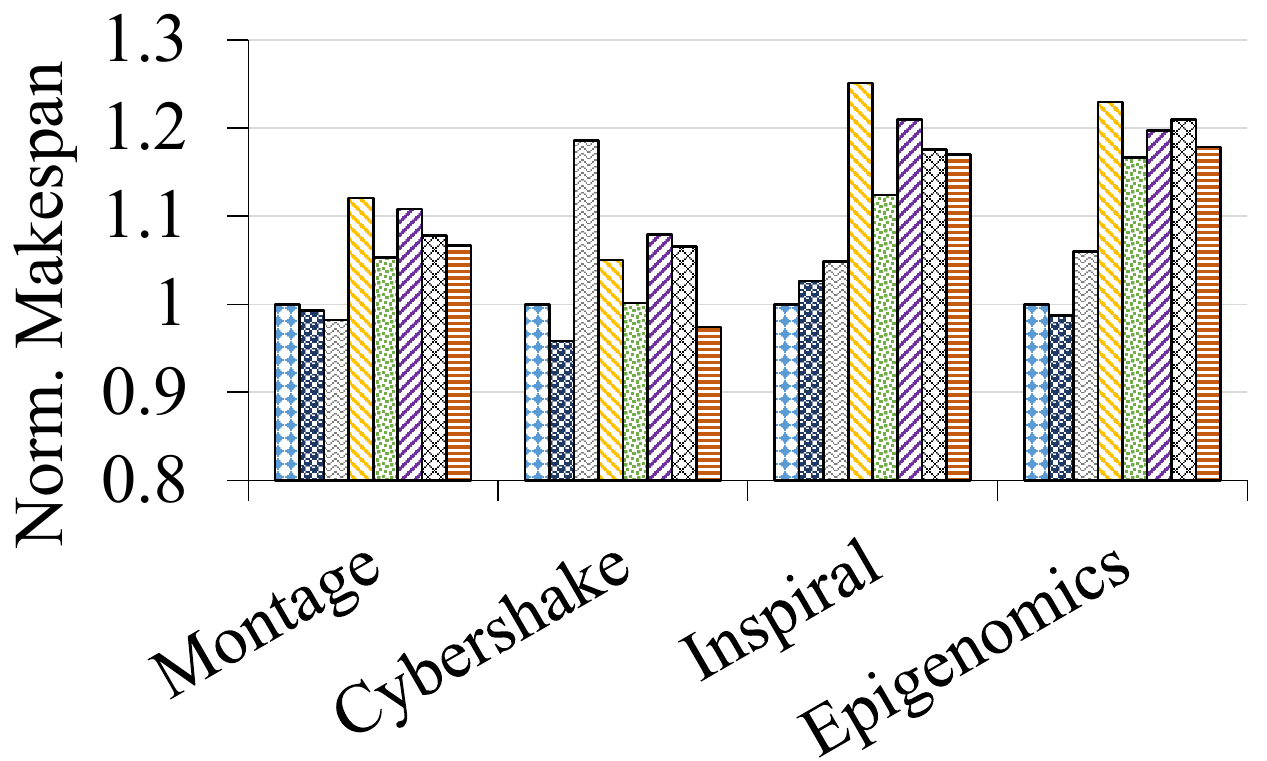}
        \vspace{-0.6cm}
        \caption{Execution on small scale}
        \label{fig:ms-cyber-large}
    \end{subfigure}
    \hfill
    \begin{subfigure}[t]{0.48\columnwidth}
        \centering
        \includegraphics[width=\linewidth]{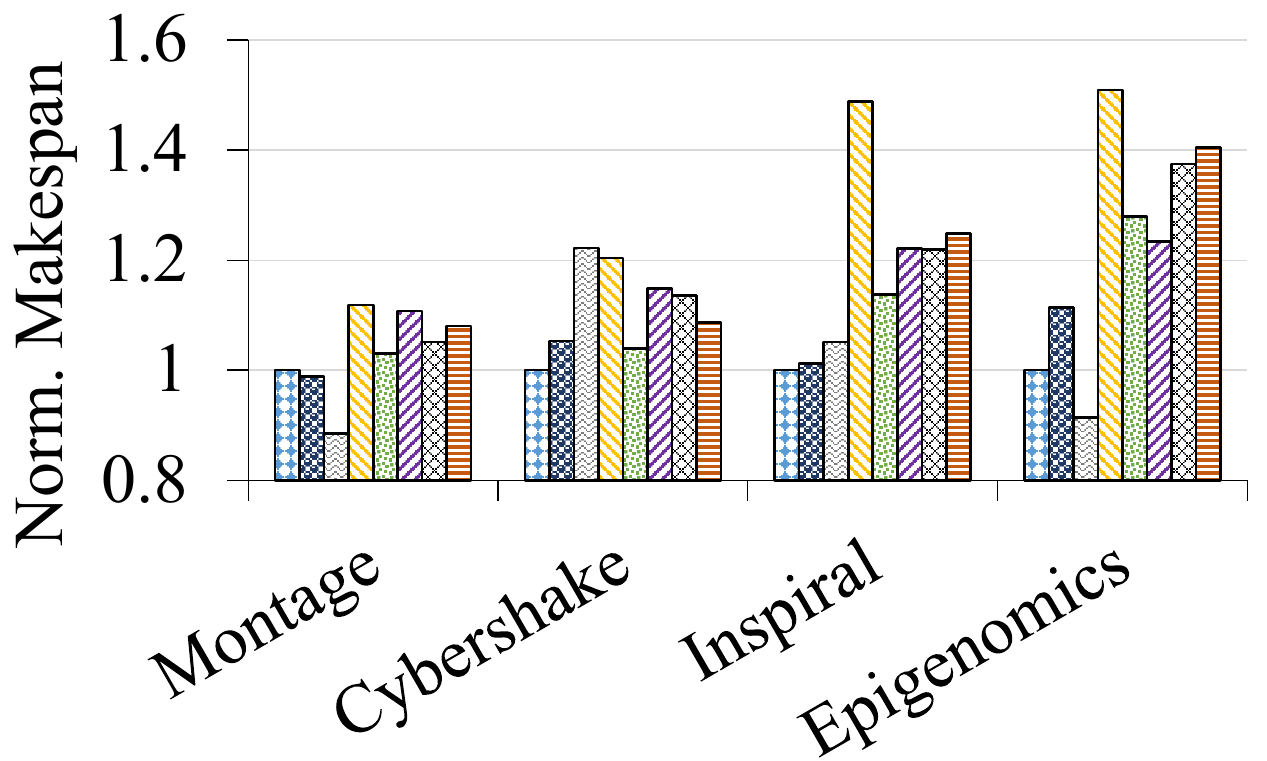}
        \vspace{-0.6cm}
        \caption{Execution on Med. scale}
        \label{fig:ms-epi-large}
    \end{subfigure}

    \vspace{0.3cm}

    \makebox[\columnwidth][c]{%
    \begin{subfigure}[t]{0.48\columnwidth}
        \centering
        \includegraphics[width=\linewidth]{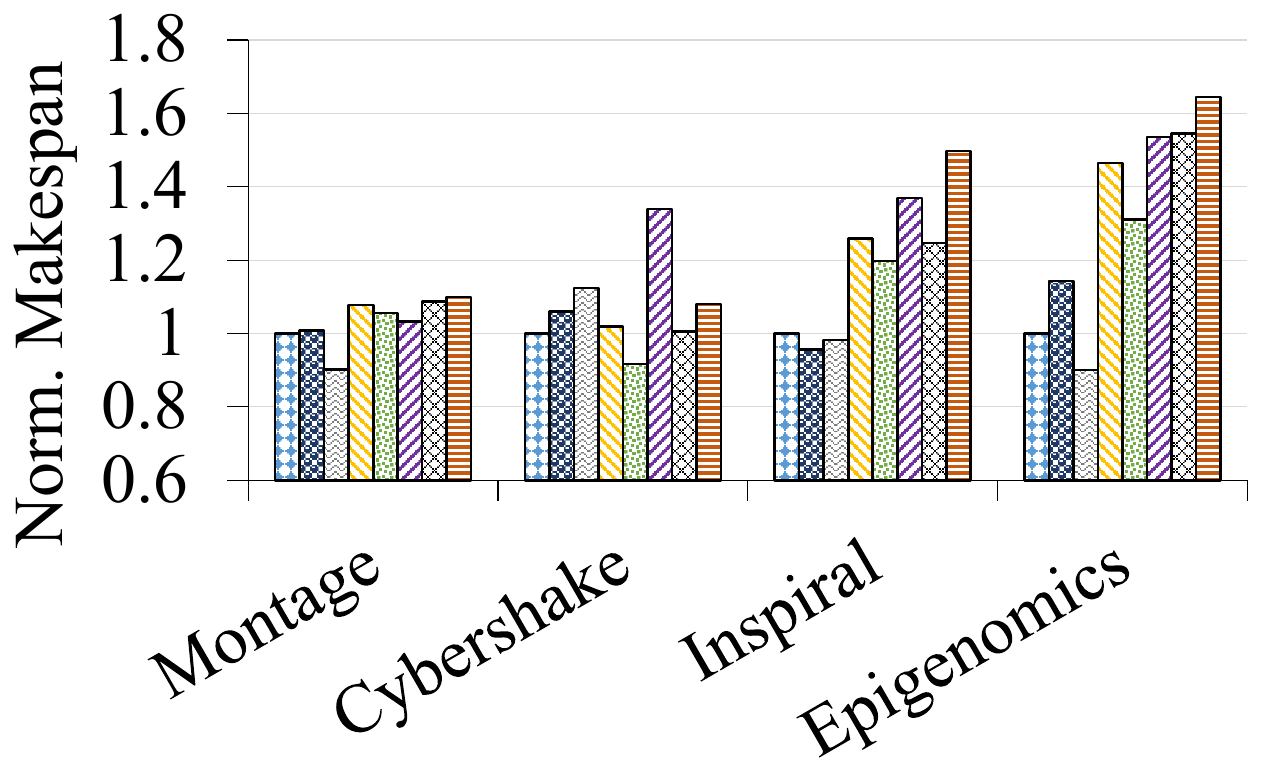}
        \vspace{-0.6cm}
        \caption{Execution on large scale}
        \label{fig:ms-epi-large2}
    \end{subfigure}}

    \caption{Makespan of large-scale application across multiple algorithms. The number of tasks for montage, inspiral, and cybershake is 1000, and for epigenomics is 997.}
    \label{fig:ms-comparison-large}
\end{figure}

\subsubsection{Deadline Satisfaction Rate}

We evaluate \SYS in terms of deadline satisfaction rate (SR) in \cref{tab:success_1,tab:success_2}, comparing it against {six} state-of-the-art scheduling algorithms and two variants of our approach: \SYS, which integrates TODVFS for energy-aware frequency scaling, and QUEST\_{NDVFS}, which disables TODVFS and executes all tasks at maximum CPU frequency. Boldface denotes the highest SR in each column, while underlining indicates the second-highest result. We conducted experiments at three resource scales: small (10 devices), medium (30 devices), and large (50 devices).

{Across the 54 configurations of Tables~\ref{tab:success_1} and~\ref{tab:success_2}, \SYS or QUEST\_NDVFS attains the highest or second-highest SR in 53; the exception is the medium-scale Alibaba workload with 1000 tasks, where Fuzzy (0.97) and Greedy (0.93) exceed both variants (0.92). For instance, in the large-scale CyberShake workflow (50 devices, 100 tasks), both \SYS and QUEST\_NDVFS achieve an SR of 0.95, compared to 0.90 for the best competing baseline (MQGA). On the large-scale Alibaba trace with 2000 tasks, both reach 0.96 versus 0.89 for the best baseline (MQGA), whereas with 1000 tasks Fuzzy attains 0.98 versus 0.95 (\SYS) and 0.97 (QUEST\_NDVFS). These results indicate that \SYS handles deadline-constrained workloads across the tested scales.}

\begin{table*}[h]
\centering
\color{black}
\setlength{\extrarowheight}{0pt}
\setlength{\aboverulesep}{0pt}
\setlength{\belowrulesep}{0pt}
\caption{\color{black}Comprehensive evaluation of deadline satisfaction rates for different scheduling algorithms across workflows. Cells are color-coded by performance: darker green indicates higher success rates, lighter green indicates lower rates. 
\colorbox{heat1}{0.67--0.73} 
\colorbox{heat2}{0.74--0.79} 
\colorbox{heat3}{0.80--0.85} 
\colorbox{heat4}{0.86--0.90} 
\colorbox{heat5}{0.91--0.95} 
\colorbox{heat6}{0.96--1.00}}
\label{tab:success_1}
\resizebox{\linewidth}{!}{%
\LARGE
\begin{tabular}{lcccccccccccccccccccccccccccccccccccc} 
\toprule
\rowcolor[rgb]{0.816,0.816,0.816} \multicolumn{1}{c}{{\cellcolor[rgb]{0.816,0.816,0.816}}} & \multicolumn{9}{c}{CyberShake} & \multicolumn{9}{c}{Epigenomics} & \multicolumn{9}{c}{Inspiral} & \multicolumn{9}{c}{Montage} \\ 
\noalign{\kern-\cmidrulewidth}\cmidrule(l){2-37}
\rowcolor[rgb]{0.816,0.816,0.816} \multicolumn{1}{c}{{\cellcolor[rgb]{0.816,0.816,0.816}}} & \multicolumn{3}{c}{Small scale} & \multicolumn{3}{c}{Med. scale} & \multicolumn{3}{c}{Large scale} & \multicolumn{3}{c}{Small scale} & \multicolumn{3}{c}{Med. scale} & \multicolumn{3}{c}{Large scale} & \multicolumn{3}{c}{Small scale} & \multicolumn{3}{c}{Med. scale} & \multicolumn{3}{c}{Large scale} & \multicolumn{3}{c}{Small scale} & \multicolumn{3}{c}{Med. scale} & \multicolumn{3}{c}{Large scale} \\ 
\noalign{\kern-\cmidrulewidth}\cmidrule(l){2-37}
\rowcolor[rgb]{0.816,0.816,0.816} \multicolumn{1}{c}{\multirow{-3}{*}{{\cellcolor[rgb]{0.816,0.816,0.816}}\cellcolor[rgb]{0.816,0.816,0.816}Algorithm}} & 35 & 50 & 100 & 35 & 50 & 100 & 35 & 50 & 100 & 30 & 50 & 100 & 30 & 50 & 100 & 30 & 50 & 100 & 30 & 50 & 100 & 30 & 50 & 100 & 30 & 50 & 100 & 25 & 50 & 100 & 25 & 50 & 100 & 25 & 50 & 100 \\ 
\midrule
Fuzzy & \hc{\textbf{0.94}} & \hc{0.77} & \hc{0.67} & \hc{\textbf{0.97}} & \hc{0.88} & \hc{0.72} & \hc{\textbf{1.00}} & \hc{\textbf{0.97}} & \hc{0.77} & \hc{\uline{0.89}} & \hc{\textbf{0.91}} & \hc{0.77} & \hc{\textbf{0.96}} & \hc{\textbf{0.93}} & \hc{\textbf{0.90}} & \hc{\textbf{1.00}} & \hc{\textbf{0.96}} & \hc{\textbf{0.94}} & \hc{0.76} & \hc{\uline{0.87}} & \hc{0.68} & \hc{\textbf{0.95}} & \hc{\textbf{0.93}} & \hc{0.79} & \hc{\textbf{0.99}} & \hc{\textbf{0.97}} & \hc{\textbf{0.93}} & \hc{\textbf{0.94}} & \hc{\uline{0.88}} & \hc{0.79} & \hc{0.95} & \hc{\uline{0.83}} & \hc{\textbf{0.91}} & \hc{\textbf{0.99}} & \hc{\textbf{0.96}} & \hc{\textbf{0.93}} \\
Greedy & \hc{0.77} & \hc{0.71} & \hc{0.75} & \hc{0.80} & \hc{0.76} & \hc{0.80} & \hc{0.85} & \hc{0.80} & \hc{0.87} & \hc{0.76} & \hc{0.72} & \hc{0.71} & \hc{0.79} & \hc{0.77} & \hc{0.72} & \hc{0.83} & \hc{0.89} & \hc{0.77} & \hc{0.79} & \hc{0.77} & \hc{0.74} & \hc{0.79} & \hc{0.80} & \hc{0.71} & \hc{0.82} & \hc{0.80} & \hc{0.81} & \hc{0.76} & \hc{0.76} & \hc{0.68} & \hc{0.81} & \hc{0.78} & \hc{0.74} & \hc{0.85} & \hc{0.80} & \hc{0.79} \\
ID3CO & \hc{0.76} & \hc{0.71} & \hc{0.70} & \hc{0.80} & \hc{0.80} & \hc{0.83} & \hc{0.83} & \hc{0.83} & \hc{0.86} & \hc{0.82} & \hc{0.78} & \hc{0.70} & \hc{0.85} & \hc{0.76} & \hc{0.74} & \hc{0.89} & \hc{0.79} & \hc{0.77} & \hc{0.82} & \hc{0.74} & \hc{0.74} & \hc{0.78} & \hc{0.75} & \hc{0.72} & \hc{0.89} & \hc{0.81} & \hc{0.79} & \hc{0.80} & \hc{0.73} & \hc{0.70} & \hc{0.79} & \hc{0.78} & \hc{0.72} & \hc{0.88} & \hc{0.79} & \hc{0.76} \\
MOPSO & \hc{0.80} & \hc{0.75} & \hc{0.73} & \hc{0.84} & \hc{0.81} & \hc{0.82} & \hc{0.85} & \hc{0.83} & \hc{0.88} & \hc{0.80} & \hc{0.75} & \hc{0.70} & \hc{0.86} & \hc{0.82} & \hc{0.74} & \hc{0.87} & \hc{0.83} & \hc{0.82} & \hc{0.84} & \hc{0.77} & \hc{0.75} & \hc{0.84} & \hc{0.83} & \hc{0.73} & \hc{0.88} & \hc{0.85} & \hc{0.78} & \hc{0.80} & \hc{0.75} & \hc{0.70} & \hc{0.86} & \hc{0.77} & \hc{0.75} & \hc{0.88} & \hc{0.83} & \hc{0.78} \\
MQGA & \hc{0.85} & \hc{0.82} & \hc{\uline{0.80}} & \hc{\uline{0.93}} & \hc{0.86} & \hc{\uline{0.85}} & \hc{0.90} & \hc{0.90} & \hc{\uline{0.90}} & \hc{\uline{0.89}} & \hc{0.84} & \hc{0.76} & \hc{\uline{0.92}} & \hc{0.90} & \hc{0.81} & \hc{\uline{0.95}} & \hc{\uline{0.94}} & \hc{0.86} & \hc{0.89} & \hc{0.84} & \hc{0.79} & \hc{0.90} & \hc{0.87} & \hc{\uline{0.80}} & \hc{0.92} & \hc{0.89} & \hc{0.83} & \hc{0.86} & \hc{0.81} & \hc{0.76} & \hc{0.92} & \hc{0.82} & \hc{0.78} & \hc{0.90} & \hc{0.88} & \hc{0.83} \\
NSGA3 & \hc{0.78} & \hc{0.77} & \hc{0.70} & \hc{0.81} & \hc{0.81} & \hc{0.79} & \hc{0.85} & \hc{0.81} & \hc{0.85} & \hc{0.74} & \hc{0.76} & \hc{0.68} & \hc{0.78} & \hc{0.79} & \hc{0.75} & \hc{0.89} & \hc{0.79} & \hc{0.83} & \hc{0.82} & \hc{0.75} & \hc{0.73} & \hc{0.80} & \hc{0.82} & \hc{0.71} & \hc{0.87} & \hc{0.84} & \hc{0.75} & \hc{0.79} & \hc{0.77} & \hc{0.69} & \hc{0.80} & \hc{0.77} & \hc{0.74} & \hc{0.82} & \hc{0.82} & \hc{0.76} \\ 
\hline\hline
\rowcolor[rgb]{0.863,0.957,0.898} \SYS & \hc{\uline{0.93}} & \hc{\uline{0.89}} & \hc{\textbf{0.87}} & \hc{\textbf{0.97}} & \hc{\uline{0.93}} & \hc{\textbf{0.90}} & \hc{\uline{0.93}} & \hc{\uline{0.95}} & \hc{\textbf{0.95}} & \hc{0.84} & \hc{0.85} & \hc{\uline{0.86}} & \hc{0.86} & \hc{0.84} & \hc{0.85} & \hc{0.89} & \hc{0.87} & \hc{0.88} & \hc{\uline{0.93}} & \hc{\textbf{0.92}} & \hc{0.87} & \hc{\uline{0.94}} & \hc{0.90} & \hc{\textbf{0.89}} & \hc{0.97} & \hc{0.93} & \hc{0.89} & \hc{\uline{0.93}} & \hc{\textbf{0.91}} & \hc{\uline{0.86}} & \hc{\uline{0.95}} & \hc{\textbf{0.94}} & \hc{0.84} & \hc{0.93} & \hc{\uline{0.94}} & \hc{0.90} \\
\rowcolor[rgb]{0.863,0.957,0.898} QUEST\_{NDVFS} & \hc{\textbf{0.94}} & \hc{\textbf{0.90}} & \hc{\textbf{0.87}} & \hc{\textbf{0.97}} & \hc{\textbf{0.94}} & \hc{\textbf{0.90}} & \hc{\uline{0.93}} & \hc{\uline{0.95}} & \hc{\textbf{0.95}} & \hc{\textbf{0.92}} & \hc{0.90} & \hc{\textbf{0.88}} & \hc{\textbf{0.96}} & \hc{\uline{0.92}} & \hc{\uline{0.88}} & \hc{\textbf{1.00}} & \hc{\textbf{0.96}} & \hc{\uline{0.92}} & \hc{\textbf{0.94}} & \hc{\textbf{0.92}} & \hc{\textbf{0.88}} & \hc{\uline{0.94}} & \hc{\uline{0.91}} & \hc{\textbf{0.89}} & \hc{\uline{0.98}} & \hc{\uline{0.95}} & \hc{\uline{0.90}} & \hc{\textbf{0.94}} & \hc{\textbf{0.91}} & \hc{\textbf{0.88}} & \hc{\textbf{0.96}} & \hc{\textbf{0.94}} & \hc{\uline{0.85}} & \hc{\uline{0.93}} & \hc{\textbf{0.96}} & \hc{\uline{0.91}} \\
\bottomrule
\end{tabular}
}
\end{table*}
\begin{table}[htbp]
\color{black}
\centering
\setlength{\extrarowheight}{0pt}
\setlength{\aboverulesep}{0pt}
\setlength{\belowrulesep}{0pt}
\caption{\color{black}Comprehensive evaluation of deadline satisfaction rates for different scheduling algorithms across workflows (Montage (Mon), CyberShake (Cyb), Inspiral (Insp), and Epigenomics (Epi)) (Continued)}

\label{tab:success_2}
\resizebox{\linewidth}{!}{%
\Large
\begin{tabular}{lcccccccccccccccccc} 
\toprule
\rowcolor[rgb]{0.816,0.816,0.816} \multicolumn{1}{c}{{\cellcolor[rgb]{0.816,0.816,0.816}}} & \multicolumn{6}{c}{Alibaba} & \multicolumn{12}{c}{Large scale scientific workload~} \\ 
\noalign{\kern-\cmidrulewidth}\cmidrule(l){2-19}
\rowcolor[rgb]{0.816,0.816,0.816} \multicolumn{1}{c}{{\cellcolor[rgb]{0.816,0.816,0.816}}} & \multicolumn{2}{c}{Small scale} & \multicolumn{2}{c}{Med. scale} & \multicolumn{2}{c}{Large scale} & \multicolumn{4}{c}{Small scale} & \multicolumn{4}{c}{Med. scale} & \multicolumn{4}{c}{Large scale} \\ 
\noalign{\kern-\cmidrulewidth}\cmidrule(l){2-19}
\rowcolor[rgb]{0.816,0.816,0.816} \multicolumn{1}{c}{\multirow{-3}{*}{{\cellcolor[rgb]{0.816,0.816,0.816}}\cellcolor[rgb]{0.816,0.816,0.816}Algorithm}} & 1000 & 2000 & 1000 & 2000 & 1000 & 2000 & Mon & Cyb & Insp & Epi & Mon & Cyb & Insp & Epi & Mon & Cyb & Insp & Epi \\ 
\midrule
Fuzzy & \hc{0.76} & \hc{0.72} & \hc{\textbf{0.97}} & \hc{0.79} & \hc{\textbf{0.98}} & \hc{0.80} & \hc{\textbf{0.95}} & \hc{0.76} & \hc{0.89} & \hc{0.89} & \hc{\textbf{0.96}} & \hc{0.78} & \hc{\uline{0.94}} & \hc{\textbf{0.97}} & \hc{\textbf{0.99}} & \hc{0.90} & \hc{\uline{0.98}} & \hc{\textbf{0.98}} \\
Greedy & \hc{0.82} & \hc{0.78} & \hc{\uline{0.93}} & \hc{0.81} & \hc{0.81} & \hc{0.85} & \hc{0.79} & \hc{0.84} & \hc{0.78} & \hc{0.79} & \hc{0.80} & \hc{0.84} & \hc{0.88} & \hc{0.88} & \hc{0.88} & \hc{0.81} & \hc{0.87} & \hc{0.84} \\
ID3CO & \hc{0.82} & \hc{0.81} & \hc{0.80} & \hc{0.75} & \hc{0.89} & \hc{0.83} & \hc{0.84} & \hc{\uline{0.92}} & \hc{0.81} & \hc{0.81} & \hc{0.82} & \hc{0.89} & \hc{0.87} & \hc{0.83} & \hc{0.82} & \hc{0.92} & \hc{0.83} & \hc{0.81} \\
MOPSO & \hc{0.87} & \hc{0.79} & \hc{0.87} & \hc{0.78} & \hc{0.92} & \hc{0.85} & \hc{0.83} & \hc{0.86} & \hc{0.81} & \hc{0.78} & \hc{0.84} & \hc{0.85} & \hc{0.88} & \hc{0.84} & \hc{0.83} & \hc{\uline{0.95}} & \hc{0.91} & \hc{0.83} \\
MQGA & \hc{\uline{0.90}} & \hc{0.82} & \hc{0.83} & \hc{0.81} & \hc{0.95} & \hc{\uline{0.89}} & \hc{0.86} & \hc{0.90} & \hc{0.84} & \hc{0.81} & \hc{0.86} & \hc{\uline{0.93}} & \hc{0.91} & \hc{0.87} & \hc{0.86} & \hc{\textbf{0.98}} & \hc{0.92} & \hc{0.89} \\
NSGA3 & \hc{0.87} & \hc{0.78} & \hc{0.83} & \hc{0.81} & \hc{0.87} & \hc{0.88} & \hc{0.77} & \hc{0.87} & \hc{0.75} & \hc{0.76} & \hc{0.79} & \hc{0.80} & \hc{0.78} & \hc{0.80} & \hc{0.84} & \hc{0.94} & \hc{0.90} & \hc{0.85} \\ 
\hline\hline
\rowcolor[rgb]{0.863,0.957,0.898} \SYS & \hc{\textbf{0.93}} & \hc{\uline{0.87}} & \hc{0.92} & \hc{\uline{0.89}} & \hc{0.95} & \hc{\textbf{0.96}} & \hc{\uline{0.93}} & \hc{0.90} & \hc{\uline{0.91}} & \hc{\uline{0.93}} & \hc{0.88} & \hc{0.92} & \hc{\textbf{0.95}} & \hc{0.91} & \hc{0.90} & \hc{0.93} & \hc{\uline{0.98}} & \hc{0.93} \\
\rowcolor[rgb]{0.863,0.957,0.898} QUEST\_{NDVFS} & \hc{\textbf{0.93}} & \hc{\textbf{0.90}} & \hc{0.92} & \hc{\textbf{0.93}} & \hc{\textbf{0.97}} & \hc{\textbf{0.96}} & \hc{\uline{0.93}} & \hc{\textbf{0.93}} & \hc{\textbf{\textbf{0.93}}} & \hc{\textbf{0.94}} & \hc{\textbf{0.93}} & \hc{\textbf{\textbf{0.96}}} & \hc{\textbf{0.95}} & \hc{\uline{0.94}} & \hc{\uline{0.91}} & \hc{\uline{0.95}} & \hc{\textbf{0.99}} & \hc{\uline{0.96}} \\
\bottomrule
\end{tabular}
}
\end{table}
{Comparing \SYS to QUEST\_NDVFS shows that omitting TODVFS raises SR by 2.1 percentage points on average, and by at most 2 points in 39 of the 54 configurations (e.g., small-scale CyberShake with 35 tasks: 0.94 vs. 0.93). The gap is larger for Epigenomics, where it ranges from 2 to 11 points (e.g., small scale with 30 tasks: 0.92 vs. 0.84; large scale with 30 tasks: 1.00 vs. 0.89). This advantage arises because operating at maximum frequency eliminates any risk of missing deadlines that might occur under lower frequencies. In contrast, TODVFS intentionally selects the required frequency that best meets each task’s deadline (as shown in \cref{sec:SystemModel}), trading a small average decrease in SR, and a larger one on Epigenomics, for the energy savings reported in Section~\ref{sec:Experiment results}.}

QUEST’s superior performance stems from three key innovations. First, its quantum-inspired genetic operators, entanglement-based crossover, and Grover-style mutation generate a more diverse Pareto front, uncovering high SR schedules that classical methods often miss. Second, the early-stopping criterion based on hypervolume stabilization concentrates computational effort on refining the most promising solutions, thereby avoiding the wasted exploration of inferior regions. Finally, the TODVFS module dynamically tunes each node’s operating frequency to the slack in task deadlines, ensuring minimal energy use without compromising deadline adherence. Together, these elements enable \SYS to deliver both exceptional deadline 
satisfaction and energy efficiency across 10‑, 30‑, and 50‑device deployments in the edge‑cloud.

{Overall, \SYS{} attains deadline satisfaction rates between 0.84 and 0.98 across the tested configurations (Tables~\ref{tab:success_1} and~\ref{tab:success_2}).}

\subsubsection{Resource Utilization}
{Resource utilization is analyzed through its normalized form $\bar U$ (metric 5 of Section~\ref{ssub:Experimental Setup}). Under TODVFS, Eq.~\eqref{eq:f_i_req} gives $t_k=\Delta_k-T_k^{\text{comm}}$ whenever $f_i^{\text{req}}\in[f_i^{\min},f_i^{\max}]$, so $\bar U_k=1-T_k^{\text{comm}}/\Delta_k$; at $f^{\max}$ (QUEST\_NDVFS and the baselines), $\bar U_k=I_k/(PC_i^{\max}\Delta_k)$, which is never larger. Hence, for a given placement, TODVFS cannot reduce utilization. This is consistent with the additional energy savings of \SYS{} over QUEST\_NDVFS (Section~\ref{sec:Experiment results}), because lowering the frequency toward $f_i^{\text{req}}$ improves both objectives (Section~\ref{sec:objectivefun}).}

\subsection{Discussion}
{The experimental results show that \SYS, particularly with DVFS, outperforms the baseline algorithms on AoI, energy consumption, and makespan, and that \SYS or QUEST\_NDVFS attains the highest or second-highest deadline satisfaction rate in 53 of the 54 configurations of Tables~\ref{tab:success_1} and~\ref{tab:success_2}.}
Regarding data freshness, \SYS achieves the lowest AoI by employing quantum-inspired mechanisms to efficiently explore the solution space. Furthermore, its decentralized, region-aware architecture minimizes communication delays, preserving freshness even under heavy loads.
In terms of efficiency, \SYS reduces energy consumption by 20--40\% compared to competing algorithms. This improvement stems from the rapid convergence of its quantum-inspired NSGA-III core and the TODVFS mechanism, which dynamically aligns CPU frequencies with task urgency to minimize idle power without compromising reliability.

{These mechanisms also contribute to makespan: by enabling parallel execution and decentralized task allocation, \SYS{} maintains makespans close to the best-found values within the tested range. Finally, \SYS{} attains deadline satisfaction rates between 0.84 and 0.98 across the tested configurations.} The integration of deadline-aware DVFS and quantum-guided search ensures feasible schedules are identified rapidly, preventing the propagation of localized delays.

{\textbf{Attribution of gains.} We distinguish between the end-to-end comparison against external baselines and the controlled comparisons that isolate individual components. Table~3 and \cref{fig:Motivaion} compare \SYS with classical NSGA-III under the same objectives, constraint handling, TODVFS evaluation, hypervolume-based early stopping, and evaluation budget, so the observed differences are attributable to the variation and selection operators (QFT, QPE, QAA, entanglement-based crossover, and Grover mutation). QUEST\_NDVFS shows that the quantum-inspired operators retain their AoI and diversity advantage without TODVFS, which mainly contributes to the additional energy savings.  Since the distributed execution layer was not independently ablated, the end-to-end improvements over external baselines reflect the performance of the integrated framework, while the contribution of the search mechanism is assessed through the controlled comparisons.} 

{\textbf{Scalability and cost.} Scalability is validated for 10--50 edge nodes and up to 2000 tasks (Alibaba) and 1000 tasks (scientific workflows). The QFT costs $O(nm\log m)$ per individual, and the similarity structure costs $O(mb)$, while the QPE emulation and the QAA weights are computed using closed-form expressions. These terms indicate at most quasi-linear growth in the number of tasks for a fixed population size and locality radius {(the QFT cost per generation is $O(N\,n\,m\log m)$, with $N$ the population size)}, while computational overhead at larger scales requires experimental characterization. For clusters with hundreds of nodes, we propose a two-level scheme in which regional scheduler instances bound the number of nodes per search and a global scheduler assigns tasks to regions. Future work will evaluate the performance of this hierarchical scheme and quantify the computational overhead of QFT and QPE at larger scales.} 
{The search runs once per round. Its planning latency is bounded by $G_{\max}c_{\text{gen}}(n,m)$ and is added equally to all tasks of the round (Section~\ref{sec:algoExp}). 
The search runs on a designated scheduling node, while quantifying its absolute wall-clock latency on single-core edge nodes requires platform-specific measurements. The evaluation covers batch submissions of 25--2000 tasks; online operation under time-varying arrival rates is formulated in Section~\ref{sec:algoExp} but not evaluated.} 

\section{Conclusion}
\label{sec:Conclusion}
This paper proposes \SYS, a quantum-inspired NSGA-III scheduler that mixes ideas from quantum computing with a task-oriented DVFS policy and a fully distributed design. {The quantum-inspired elements (superposition, entanglement, and amplitude amplification) are designed to let the search explore the solution space more quickly, and in our controlled comparison with classical NSGA-III they do so (Table~3, \cref{fig:Motivaion}),} while DVFS lowers the CPU speed just enough to meet each task’s deadline.
Experiments show that across Alibaba traces and four scientific workflows, the new scheduler reduces total energy consumption by 20–40\% (average 21.5\%) while almost halving the mean AoI, resulting in a 43.7\% improvement. At the same time, it lowers deadline-violation rates by roughly four percentage points and shortens overall makespan by up to 1.5$\times$, {while its performance remains stable from 10 to 50 heterogeneous nodes.}
{These gains hold for the tested workloads, from Alibaba traces to four different scientific workflows, indicating that \SYS{} adapts well within this range. Further evaluation at larger scales will characterize its scalability beyond 50 edge nodes.} {Our conclusions are limited to 10--50 edge nodes and to the classical NSGA-III configuration used in the controlled comparison. The gains over external baselines reflect the joint effect of the search operators, TODVFS, and distributed execution.} \SYS bridges theoretical advancements with practical applications.
Despite these promising results, \SYS currently incurs some computational overhead due to its quantum-inspired operators, such as QFT and QPE. While this overhead remains acceptable for the tested configurations, scaling to significantly larger clusters with hundreds of nodes may require additional optimization and hierarchical coordination to maintain low latency. {We envisage a two-level scheme in which regional scheduler instances bound the number of nodes per search and a coarse global level assigns work to regions.} {The search runs once per round, and its planning latency is bounded by $G_{\max}c_{\text{gen}}(n,m)$. 
The analysis is expressed in terms of computational cost, while quantifying wall-clock latency on resource-constrained edge nodes requires platform-specific measurements.}
In future work, we plan to: (i) add support for GPUs and AI accelerators, (ii) couple the scheduler with workload prediction to act before congestion builds up, (iii) test hybrid runs on upcoming quantum co-processors, (iv) implement lightweight variants of quantum operators to further reduce complexity, (v) implement on real quantum hardware{,} { (vi) compare against tuned, structure-aware classical NSGA-III variants and other classical operators under identical budgets}{, (vii) evaluate online operation under time-varying arrival rates, (viii) evaluate the contention-aware transfer-delay estimate under heavy shared-link loads}. 
\section*{Acknowledgment}
This work was supported in part by the NYUAD Center for Quantum and Topological Systems (CQTS), funded by Tamkeen under the NYUAD Research Institute grant CG008.

\section*{Generative AI Use Disclosure}

During the preparation of this work, the authors used generative AI tools (specifically ChatGPT and Grammarly) for language editing, text refinement, and improving readability. The authors did not use generative AI tools for conceptualization, algorithm design, experimental evaluation, or data analysis. The authors reviewed and edited all generated or refined content as needed and take full responsibility for the publication's content.
\bibliographystyle{elsarticle-num}
\bibliography{paperbib}

\end{document}


\begin{frontmatter}

\title{QUEST: Quantum-Inspired Energy- and AoI-Aware Task Scheduling in the Edge--Cloud Continuum: Supplementary Material}

\end{frontmatter}

\section*{S1. Statistical Analysis via Two-Way ANOVA}

\subsection*{S1.1 Experimental Configuration}

To validate the performance differences among the scheduling algorithms, we conducted a two-way Analysis of Variance (ANOVA) on three metrics: \emph{Age of Information} (AoI), \emph{Makespan}, and \emph{Energy Consumption}. We selected three representative configurations from the 18 total experiments:
\begin{table*}[h] \centering \setlength{\extrarowheight}{0pt} \setlength{\aboverulesep}{0pt} \setlength{\belowrulesep}{0pt} \caption{Two-way ANOVA test results for AoI across different workload scales} \label{tab:Anova-test-aoi} \resizebox{\linewidth}{!}{%
\begin{tabular}{lllllllllllllllllll} \toprule \rowcolor[rgb]{0.816,0.816,0.816} \textbf{AoI} & \multicolumn{6}{c}{\textbf{Alibaba - large scale}} & \multicolumn{6}{c}{\textbf{Epigenomics Workload - medium scale}} & \multicolumn{6}{c}{\textbf{Scientific Workload - small scale}} \\ \hline \rowcolor[rgb]{0.816,0.816,0.816} \multicolumn{1}{c}{\textit{\textbf{SoV}}} & \multicolumn{1}{c}{\textit{\textbf{SS}}} & \multicolumn{1}{c}{\textit{\textbf{df}}} & \multicolumn{1}{c}{\textit{\textbf{MS}}} & \multicolumn{1}{c}{\textit{\textbf{F}}} & \multicolumn{1}{c}{\textit{\textbf{P-value}}} & \multicolumn{1}{c}{\textit{\textbf{F crit}}} & \multicolumn{1}{c}{\textit{\textbf{SS}}} & \multicolumn{1}{c}{\textit{\textbf{df}}} & \multicolumn{1}{c}{\textit{\textbf{MS}}} & \multicolumn{1}{c}{\textit{\textbf{F}}} & \multicolumn{1}{c}{\textit{\textbf{P-value}}} & \multicolumn{1}{c}{\textit{\textbf{F crit}}} & \multicolumn{1}{c}{\textit{\textbf{SS}}} & \multicolumn{1}{c}{\textit{\textbf{df}}} & \multicolumn{1}{c}{\textit{\textbf{MS}}} & \multicolumn{1}{c}{\textit{\textbf{F}}} & \multicolumn{1}{c}{\textit{\textbf{P-value}}} & \multicolumn{1}{c}{\textit{\textbf{F crit}}} \\ \hline Sample & 2.55E+12 & 7 & 3.64E+11 & 8.714804 & 0.000185 & 2.657197 & 6.85E+12 & 7 & 9.78E+11 & 71.10376 & 4.12E-69 & 2.029657 & 2.89E+13 & 7 & 4.13E+12 & 10.40156 & 9.75E-07 & 2.312741 \\ Columns & 4.73E+13 & 1 & 4.73E+13 & 1131.016 & 2.83E-16 & 4.493998 & 1.16E+15 & 2 & 5.79E+14 & 42107.5 & 0 & 3.015499 & 7.66E+15 & 3 & 2.55E+15 & 6428.282 & 1.48E-44 & 2.90112 \\ Interaction & 1.61E+12 & 7 & 2.3E+11 & 5.508146 & 0.002291 & 2.657197 & 6.8E+12 & 14 & 4.85E+11 & 35.27477 & 9.44E-64 & 1.713506 & 7.25E+13 & 21 & 3.45E+12 & 8.686847 & 4.79E-08 & 1.895706 \\ Within & 6.69E+11 & 16 & 4.18E+10 & & & & 6.27E+12 & 456 & 1.38E+10 & & & & 1.27E+13 & 32 & 3.97E+11 & & & \\ \bottomrule \end{tabular} } \end{table*}

\begin{table*} \centering \setlength{\extrarowheight}{0pt} \setlength{\aboverulesep}{0pt} \setlength{\belowrulesep}{0pt} \caption{ Two-way ANOVA test results for Energy consumption across different workload scales} \label{tab:Anova-test-energy} \resizebox{\linewidth}{!}{%
\begin{tabular}{ccccccccccccccccccc} \toprule \rowcolor[rgb]{0.816,0.816,0.816} \textbf{Energy} & \multicolumn{6}{c}{\textbf{Alibaba - large scale}} & \multicolumn{6}{c}{\textbf{Epigenomics Workload - medium scale}} & \multicolumn{6}{c}{\textbf{Scientific Workload - small scale}} \\ \hline \rowcolor[rgb]{0.816,0.816,0.816} \textit{\textbf{SoV}} & \textit{\textbf{SS}} & \textit{\textbf{df}} & \textit{\textbf{MS}} & \textit{\textbf{F}} & \textit{\textbf{P-value}} & \textit{\textbf{F crit}} & \textit{\textbf{SS}} & \textit{\textbf{df}} & \textit{\textbf{MS}} & \textit{\textbf{F}} & \textit{\textbf{P-value}} & \textit{\textbf{F crit}} & \textit{\textbf{SS}} & \textit{\textbf{df}} & \textit{\textbf{MS}} & \textit{\textbf{F}} & \textit{\textbf{P-value}} & \textit{\textbf{F crit}} \\ \hline Sample & 2.14E+20 & 7 & 3.05E+19 & 9.862912 & 8.83E-05 & 2.657 & 9.56E+20 & 7 & 1.37E+20 & 28.9499 & 5.05E-33 & 2.029 & 2.94E+21 & 7 & 4.19E+20 & 16.0075 & 7.8E-09 & 2.312 \\ Columns & 2.01E+21 & 1 & 2.01E+21 & 650.4232 & 2.19E-14 & 4.493 & 5.44E+22 & 2 & 2.72E+22 & 5766.561 & 0 & 3.015 & 1.9E+23 & 3 & 6.35E+22 & 2423.779 & 8.5E-38 & 2.901 \\ Interaction & 1.62E+20 & 7 & 2.32E+19 & 7.4812 & 0.000447 & 2.657 & 1.41E+21 & 14 & 1.01E+20 & 21.34 & 1.07E-41 & 1.713 & 7.99E+21 & 21 & 3.8E+20 & 14.51647 & 6.01E-11 & 1.895 \\ Within & 4.95E+19 & 16 & 3.1E+18 & & & & 2.15E+21 & 456 & 4.72E+18 & & & & 8.38E+20 & 32 & 2.62E+19 & & & \\ \bottomrule \end{tabular} } \end{table*}

\begin{table*} \centering \setlength{\extrarowheight}{0pt} \setlength{\aboverulesep}{0pt} \setlength{\belowrulesep}{0pt} \caption{Two-way ANOVA test results for Makespan across different workload scales} \label{tab:Anova-test-makespan} \resizebox{\linewidth}{!}{%
\begin{tabular}{ccccccccccccccccccc} \toprule \rowcolor[rgb]{0.816,0.816,0.816} \textbf{Makespan} & \multicolumn{6}{c}{\textbf{Alibaba - large scale}} & \multicolumn{6}{c}{\textbf{Epigenomics Workload - medium scale}} & \multicolumn{6}{c}{\textbf{Scientific Workload - small scale}} \\ \hline \rowcolor[rgb]{0.816,0.816,0.816} \textit{\textbf{SoV}} & \textit{\textbf{SS}} & \textit{\textbf{df}} & \textit{\textbf{MS}} & \textit{\textbf{F}} & \textit{\textbf{P-value}} & \textit{\textbf{F crit}} & \textit{\textbf{SS}} & \textit{\textbf{df}} & \textit{\textbf{MS}} & \textit{\textbf{F}} & \textit{\textbf{P-value}} & \textit{\textbf{F crit}} & \textit{\textbf{SS}} & \textit{\textbf{df}} & \textit{\textbf{MS}} & \textit{\textbf{F}} & \textit{\textbf{P-value}} & \textit{\textbf{F crit}} \\ \hline Sample & 1.89E+14 & 7 & 2.7E+13 & 7.412 & 0.00047 & 2.657 & 2.63E+15 & 7 & 3.75E+14 & 35.855 & 6.99E-40 & 2.029 & 4.61E+15 & 7 & 6.59E+14 & 1.536128 & 0.190768 & 2.312 \\ Columns & 1.92E+15 & 1 & 1.92E+15 & 526.045 & 1.15E-13 & 4.493 & 9.31E+16 & 2 & 4.66E+16 & 4451.533 & 6.4E-300 & 3.015 & 1.8E+18 & 3 & 5.99E+17 & 1397.211 & 5.42E-34 & 2.901 \\ Interaction & 1.46E+14 & 7 & 2.08E+13 & 5.700 & 0.001924 & 2.657 & 3.51E+15 & 14 & 2.51E+14 & 23.989 & 2.91E-46 & 1.713 & 1.19E+16 & 21 & 5.66E+14 & 1.320785 & 0.233588 & 1.895 \\ Within & 5.84E+13 & 16 & 3.65E+12 & & & & 4.77E+15 & 456 & 1.05E+13 & & & & 1.37E+16 & 32 & 4.29E+14 & & & \\ \bottomrule \end{tabular} } \end{table*}

\begin{itemize}
    \item \textbf{Alibaba (large scale):} 3000-task workload from the Alibaba trace.
    \item \textbf{Epigenomics (medium scale):} 100-task workflow with complex task dependencies.
    \item \textbf{Scientific (small scale):} a combined workload including Montage, Inspiral, CyberShake, and Epigenomics, as listed in the main paper.
\end{itemize}

This selection captures a broad range of scale, structural complexity, and workload types. All tests used a significance level of $\alpha = 0.05$.

\subsection*{S1.2 Summary of Findings}

As summarized in Tables~\ref{tab:Anova-test-aoi}–\ref{tab:Anova-test-makespan}, the F-statistics for all metrics substantially exceed their corresponding critical F-values, with P-values far below $0.05$, confirming statistically significant performance differences among the algorithms.
For AoI, large F-values across Alibaba ($F=8.71$, $p=0.000185$), Epigenomics ($F=71.10$, $p=4.12\times10^{-69}$), and Scientific ($F=10.40$, $p=9.75\times10^{-7}$) indicate that the choice of scheduling algorithm strongly influences information freshness. Similar patterns are evident for Energy and Makespan, where QUEST and its variants consistently achieve lower values with strong statistical support. The interaction effects (e.g., Alibaba AoI: $F=5.51$, $p=0.0023$) further show that algorithm performance depends on workload scale and structure.
The consistent critical F-values for each scale are: Alibaba at $F_{\text{crit}}=2.657$, Epigenomics at $F_{\text{crit}}=2.030$, and Scientific at $F_{\text{crit}}=2.313$. These stem from shared degrees of freedom ($df_{\text{between}} = 7$). Overall, the ANOVA results show that QUEST and its variants achieve significantly better performance across all metrics, confirming their robustness and scalability.
Collectively, these findings demonstrate that \SYS’s use of quantum-inspired optimization with TODVFS-based frequency scaling yields statistically significant and practically meaningful performance improvements across all examined workloads and metrics.

\section*{S2. Practical Deployment and Reproducibility Details}

To facilitate the adoption of QUEST, this section expands on the experimental setup described in Section V-A of the main manuscript. We provide specific details on the open-source software stack\footnote{\url{https://github.com/Anonymous0-0paper/QUEST}}, hardware interfaces, and configuration requirements necessary to reproduce the results or deploy the scheduler in a production environment.

\subsection*{S2.1 TODVFS System Interface}
The Task-Oriented Dynamic Voltage and Frequency Scaling (TODVFS) module requires direct interaction with the underlying OS kernel to adjust CPU frequencies.
\begin{itemize}
    \item \textbf{Governor Configuration:} The system requires the Linux \texttt{cpufreq} subsystem. Practitioners must set the CPU scaling governor to \texttt{userspace} to allow QUEST to write specific frequencies.
    \item \textbf{Energy Monitoring:} As noted in the main text, energy consumption is validated using PowerAPI. For deployment, the \texttt{hwmon} kernel module must be active to read RAPL (Running Average Power Limit) counters from Intel/AMD processors.
\end{itemize}

\subsection*{S2.2 Network Emulation}
For practitioners who want to use the geodistributed conditions, the Linux Traffic Control (\texttt{tc}) utility is used with the Hierarchical Token Bucket (HTB) queuing discipline. The scripts in our public repository enable precise injection of latency and bandwidth throttling to match the values reported in Table V of the manuscript.

\section*{S3. Theoretical Analysis and Convergence Rate} \label{sec:Theoretical Analysis}

\textcolor{black}{To address the theoretical foundations of QUEST, we model the evolutionary process as a finite homogeneous Markov chain and derive the explicit convergence rate to the Pareto front.}

\subsubsection{Preliminaries and Definitions}
\textcolor{black}{Let $\mathcal{S}$ be the finite solution space of all possible schedules. Let $P^* \subset \mathcal{S}$ denote the true Pareto-optimal set. We quantify the convergence gap using the Hausdorff distance $d_H(\cdot)$, which measures the maximum distance from any point in the population set $PP_t$ to the nearest point in the optimal set $P^*$:}
\textcolor{black}{
\begin{equation}
    d_H(PP_t, P^*) = \max_{x \in P^*} \min_{y \in PP_t} \|F(x) - F(y)\|
\end{equation}
\begin{definition}[$\epsilon$-Pareto Front]
A population $PP_t$ is considered an $\epsilon$-Pareto front if $d_H(PP_t, P^*) < \epsilon$.
\end{definition}}

\subsubsection{Global Convergence}
\textcolor{black}{The population sequence $\{PP_t\}$ is a Markov chain on the finite space of populations.} \textcolor{blue}{We assume: (A1) \emph{elitist environmental selection}: $PP_{t+1}$ is chosen by non-dominated sorting and reference-point niching from $PP_t\cup Q_t$ ($Q_t$ the offspring), so no non-dominated member of $PP_t$ is lost; (A2) \emph{positive reachability}: every task $k$ is mutated with probability $\mu>0$ and, by the uniform resampling fallback of $Q_m$ (Section~4.3), moves to any compatible node $j\in S_k$ with probability at least $\mu/|S_k|$, and QAA never gives zero weight to an unmarked schedule ($\sin^2((2t+1)\theta)<1$). Hence any schedule is generated from any parent with probability at least $p=\prod_k \mu/|S_k|>0$. The QFT, QPE and QAA operators only re-weight (not exclude) schedules and therefore leave (A1)--(A2) intact.}

\textcolor{black}{
\begin{theorem}[Global Convergence]
\label{thm:convergence}
The sequence of populations generated by \SYS converges to the Pareto optimal set $P^*$ with probability 1:
\begin{equation}
    \lim_{t \to \infty} \Pr(d_H(PP_t, P^*) < \epsilon) = 1
\end{equation}
\end{theorem}
\begin{proof}
Let $\mathcal{S}_{opt} \subset \mathcal{S}$ be the set of populations containing at least one $\epsilon$-Pareto solution. \textcolor{blue}{By (A1), once the process enters a state $s \in \mathcal{S}_{opt}$ it cannot revert to a state with strictly worse non-domination rank. By (A2) any solution is reached from any other with probability $p > 0$, so the probability}  of remaining outside $\mathcal{S}_{opt}$ for $t$ consecutive generations is bounded by $(1 - p)^t$. As $t \to \infty$, $(1 - p)^t \to 0$, ensuring convergence.
\end{proof}}

\subsubsection{Convergence Rate and Speedup Analysis}
\textcolor{black}{We now derive the explicit convergence rate to demonstrate the speedup offered by the quantum-inspired operators.
\begin{theorem}[Convergence Rate]
\label{thm:rate}
Let $\delta \in (0,1)$ be a confidence level. The expected number of generations $\mathbb{E}[T]$ required for QUEST to reach the $\epsilon$-Pareto front is bounded by:
\begin{equation}
    \mathbb{E}[T] \leq \mathcal{O}\left( \frac{1}{\gamma \cdot p_{min}} \ln \left(\frac{1}{\delta}\right) \right)
\end{equation}
where $p_{min}$ is the minimum probability of a classical operator generating a non-dominated solution, \textcolor{blue}{and $\gamma=\sin^2((2t+1)\theta)/\sin^2\theta\ge 1$ is the amplification of the marked fraction $a=\sin^2\theta$ by $t$ Grover iterations of the QAA operator (Section~4.1.3), with $\gamma\approx(2t+1)^2$ for small $a$.}
\end{theorem}}

\textcolor{black}{
\begin{proof}
In a standard evolutionary algorithm, the probability of finding an improved solution in the neighborhood of the current best is $p_{classical} \approx p_{min}$. QUEST modifies this search using the QAA operator. \textcolor{blue}{The QAA oracle marks the offspring that are feasible and have QPE phase below $\tau$; $t$ Grover iterations raise their sampling probability from $a$ to $\sin^2((2t+1)\theta)=\gamma a$. If the parent pool drawn from the amplified distribution produces a non-dominated offspring with probability $p_{classical}$ per marked-parent draw, the per-generation success probability becomes $p_{QUEST}\ge\gamma\,p_{classical}$ (assuming marked offspring are at least as likely to yield improvements as unmarked ones).}
The expected hitting time for the Markov chain is $\mathbb{E}[T] \approx 1/p_{success}$. Substituting $p_{QUEST}$, the convergence time scales as $1/(\gamma \cdot p_{min})$. Thus, QUEST reduces the expected generations by a factor of $\gamma$ compared to the classical baseline ($\gamma=1$).
\end{proof}}

\textcolor{black}{\textcolor{blue}{The bound is an upper bound and the amplification factor is only attained when the marking assumption holds; we therefore treat it as a qualitative explanation. The observed reduction in generations ($\times 2.33$ to $\times 3.57$) is consistent in magnitude with $\gamma\in[2,4]$ but does not by itself validate the model.}}
\color{black}
\subsubsection{Complexity Analysis}
To justify the computational efficiency of QUEST, we analyze its time complexity relative to the classical NSGA-III baseline. Let $N$ be the population size, $M$ the number of objectives, $D$ the number of decision variables (tasks), and $G$ the number of generations.

\paragraph{Time Complexity}
The non-dominated sorting and reference point association steps dominate the time complexity of classical NSGA-III. As established by Deb and Jain \cite{6600851}, this process scales as $\mathcal{O}(M N^2)$ per generation in the worst case.
\SYS integrates three quantum-inspired operators, whose classical simulation costs are analyzed below:
\begin{itemize}[wide]
    \item \textbf{QFT:} \textcolor{blue}{The QFT is an FFT along the task axis of each node profile (Eq. 13): $\mathcal{O}(N\cdot n\cdot D\log D)$ for $n$ nodes.}
    \item \textbf{QPE:} \textcolor{blue}{The diagonal unitary $U$ has eigenphase $f(s)$, so the emulation evaluates each schedule once and quantises it to $t$ bits: $\mathcal{O}(N)$ operations beyond objective evaluation.}
    \item \textbf{QAA:} \textcolor{blue}{Marking is $\mathcal{O}(N)$ and each of the $t\le\frac{\pi}{4}\sqrt{N}$ Grover iterations updates $N$ amplitudes, giving $\mathcal{O}(N\sqrt{N})$ (closed form $\sin^2((2t+1)\theta)$ would give $\mathcal{O}(N)$).}
\end{itemize}
Consequently, the total per-generation time complexity of QUEST is:
\begin{equation}
    T_{gen}^{QUEST} = \mathcal{O}(M N^2) + \mathcal{O}(N n D \log D) + \mathcal{O}(N \sqrt{N}) \approx \mathcal{O}(M N^2)
\end{equation}
\textcolor{blue}{Since $n D\log D\lesssim M N$ and $\sqrt N\le N$ for the instance sizes used ($n\le 50$, $D\le 200$, $N\ge 100$, $M=3$) QUEST preserves the complexity class of standard NSGA-III. The observed speedup (in Section I) is therefore derived from the reduction in the total number of generations $G$ required to reach the Pareto front ($G_{QUEST} \ll G_{Classical}$), minimizing the total execution time $T_{total} = G \times T_{gen}$.}
\color{black}
\begin{table}
\centering
\setlength{\extrarowheight}{0pt}
\setlength{\aboverulesep}{0pt}
\setlength{\belowrulesep}{0pt}
\caption{Sensitivity Analysis of Key Parameters on QUEST Performance}
\label{tab:sensitivity}
\resizebox{\linewidth}{!}{%
\begin{tabular}{lcccccc} 
\toprule
\rowcolor[rgb]{0.816,0.816,0.816} \textbf{Parameter} & \textbf{Value} & \textbf{AoI}$\downarrow$ & \textbf{Energy}$\downarrow$ & \textbf{Makespan}$\downarrow$ & \textbf{D-Sat.}$\uparrow$ & \textbf{Conv.}$\downarrow$ \\ 
\midrule
\multirow{5}{*}{Mut. Rate} & 0.01 & 1.12 & 1.02 & 1.03 & 0.91 & 1.12 \\
 & 0.03 & 1.02 & 1.01 & 1.01 & 0.92 & 1.05 \\
 & \bf{0.05} & \bf{1.00} & \bf{1.00} & \bf{1.00} & \bf{0.93} & \bf{1.00} \\
 & 0.07 & 0.98 & 1.02 & 0.99 & 0.91 & 1.07 \\
 & 0.10 & 1.05 & 1.13 & 1.02 & 0.88 & 1.09 \\ 
\midrule
\multirow{4}{*}{Cross. Prob.} & 0.70 & 1.06 & 1.03 & 1.04 & 0.90 & 1.10 \\
 & 0.80 & 1.02 & 1.01 & 1.01 & 0.90 & 1.04 \\
 & \bf{0.90} & \bf{1.00} & \bf{1.00} & \bf{1.00} & \bf{0.93} & \bf{1.00} \\
 & 0.95 & 0.99 & 0.99 & 0.99 & 0.89 & 1.08 \\ 
\midrule
\multirow{4}{*}{Conv. Thres.} & 0.005 & 1.08 & 0.99 & 0.98 & 0.77 & 0.89 \\
 & \bf{0.010} & \bf{1.00} & \bf{1.00} & \bf{1.00} & \bf{0.93} & \bf{1.00} \\
 & 0.020 & 1.03 & 1.02 & 1.02 & 0.92 & 1.15 \\
 & 0.050 & 1.07 & 1.04 & 1.05 & 0.90 & 1.28 \\
\bottomrule
\end{tabular}
}
\end{table}

\subsection*{S3. Algorithm Sensitivity Analysis}
To evaluate the robustness of \SYS, we conducted a sensitivity analysis and ablation study on three key parameters: mutation rate, crossover probability, and convergence threshold using the Alibaba-3000 and 1200-task scientific workloads (\cref{tab:sensitivity}).
For the mutation rate, performance remains consistent between 0.03 and 0.07, with metric deviations below $\pm2\%$. However, extreme values degrade performance; a low rate (0.01) increases AoI and convergence time by $\approx12\%$, while a high rate (0.10) raises energy consumption by $13\%$. The selected rate of 0.05 optimally balances exploration and exploitation.
A similar trend is observed for crossover probability. Values in the range of 0.80--0.95 yield stable results. The optimal setting of 0.90 minimizes AoI and Makespan while maximizing deadline satisfaction (0.93). Lower probabilities (0.70) increase AoI by $6\%$, while excessive crossover (0.95) disrupts valid task-node pairings, slightly reducing deadline satisfaction.
The algorithm is most sensitive to the convergence threshold. Stricter thresholds (0.005) marginally improve AoI ($8\%$) but extend convergence time by $11\%$. Conversely, relaxed thresholds ($\geq0.020$) reduce computation time significantly ($15\%$) but compromise solution quality, increasing AoI and energy by 3--5\%. The baseline threshold of 0.010 provides the most effective trade-off between scheduling accuracy and computational efficiency.

Overall, QUEST shows low sensitivity to parameter changes, with performance variations usually staying below $3\%$. The selected configuration (mutation rate = 0.05, crossover probability = 0.90, convergence threshold = 0.010) provides a balanced, reliable setup for practical use across various edge–cloud environments. 

\bibliographystyle{elsarticle-num}
\bibliography{paperbib}